%% file: main.tex
\pdfoutput=1
\RequirePackage{fix-cm}
\documentclass[5p,twocolumn,authoryear]{elsarticle}
\usepackage{amsmath,amssymb,amsthm}
\allowdisplaybreaks[1]%
\usepackage{bbm}%
\usepackage{anyfontsize}
\usepackage{booktabs,array,tabularx,longtable}
\usepackage{graphicx}
\usepackage{algorithm,algpseudocode}%
\usepackage{tikz}\usetikzlibrary{arrows.meta,shapes.symbols}%
\definecolor{oiblue}{HTML}{0072B2}\definecolor{oiverm}{HTML}{D55E00}\definecolor{oigreen}{HTML}{009E73}%
\usepackage{enumitem}
\usepackage{caption}%
\usepackage{pdfpages}
\usepackage[hidelinks]{hyperref}

\usepackage[nameinlink]{cleveref}
\newcounter{eqE}\newcommand{\etag}{\stepcounter{eqE}\tag{E\arabic{eqE}}}%
\input{thmstyle_en}

\makeatletter
\let\ENF@pprintTitle\ps@pprintTitle
\def\ps@pprintTitle{\ENF@pprintTitle\let\@oddfoot\@empty\let\@evenfoot\@empty}
\makeatother

\begin{document}

\begin{frontmatter}

\title{Solvable-by-Construction Hybrid Models of Multi-Mode Batch Processes:\texorpdfstring{\\}{ } From Rebuilding to Reconfiguration}

\author[inst1]{Yohei Kono\corref{cor1}}
\ead{yohei.kono.un@hitachi.com}
\cortext[cor1]{Corresponding author.}
\affiliation[inst1]{organization={Hitachi, Ltd.},
  addressline={292 Yoshida-cho, Totsuka-ku},
  city={Yokohama},
  state={Kanagawa},
  country={Japan}}

\input{abstract}

\end{frontmatter}

\input{sec1}

\input{sec2}

\input{sec3}

\input{sec4}

\input{sec5}

\input{sec7}

\section*{CRediT authorship contribution statement}
Yohei Kono: Conceptualization, Methodology, Formal analysis, Software, Investigation, Visualization, Writing -- original draft, Writing -- review \& editing.

\section*{Declaration of competing interest}
The author declares no known competing financial interests or personal relationships that could have appeared to influence the work reported in this paper.

\section*{Funding}
This research did not receive any specific grant from funding agencies in the public, commercial, or not-for-profit sectors.

\section*{Data availability}
All process data are synthetic and were generated by the virtual plants described in the Supplementary Material. The simulation code is proprietary to the author's organization and is not publicly available. The paper and Supplementary Material give the model equations, solver settings and solvability-range test settings (Section~S2, Section~S4 and Section~S16), and the distillation property constants and oxidation parameters (Section~S17 and Table~S4), but not, for confidentiality, the polycondensation parameters.

\section*{Declaration of generative AI and AI-assisted technologies in the manuscript preparation process}
During the preparation of this work the author used Claude (Anthropic) to assist with drafting, translation and language editing. After using this tool, the author reviewed and edited the content as needed and takes full responsibility for the content of the published article.

\section*{Acknowledgments}
The author thanks Mr.~Tomohiro Otsu of Hitachi, Ltd.\ for discussions on the architecture, and Mr.~Akihiro Kondo, Mr.~Masashi Tanto, and Mr.~Naoya Aoyama of the same company for discussions on the operating structure of batch processes.

\appendix
\input{appendix_a}
\nocite{seavey2008,chilton1944,metzner1957}

\bibliographystyle{elsarticle-harv}
\bibliography{refs}%

\clearpage


\section*{Supplementary material}

# Supplementary Material: Solvable-by-Construction Hybrid Models of Multi-Mode Batch Processes


Yohei Kono


This material gives, in S1, the batch polycondensation Example 2 and an example that learns a heat-transfer correction from training targets back-calculated from operating data; in S2, the equations of that model, the choice of composition for the training targets, and the sensitivity to how the liquid-temperature derivative is computed; in S3, the equations added in its virtual plant; in S4, the equations of the gas–bubble–liquid semi-batch oxidation model of Section 5.3 of the main paper, with comparisons of the formulations of the absorption equation and of the solution methods; in S5, the fit and the drift of the amounts for the seven forms of the additive term on the balance equations in Section 5.2 of the main paper; in S6, the comparison of equilibria in batch distillation in situations absent from training; in S7, the verification that Table 3 of the main paper satisfies (C1)–(C3); in S8, the procedure for allocating equations to roles and the table of allocation tests; in S9, the Jacobian of the algebraic equations of Example 1 and its BLT decomposition; in S10, the rewriting of the conservation-law right-hand sides; in S11, a minimal example of two phases, the formal statement of the rate-based form with its limit by Tikhonov's theorem, and its difference from the merged model in Example 2; in S12, the temperature, vapor fraction, and step size at the onset of boiling in Section 5.1 of the main paper; in S13, the structural index and numerical rank of each operating step of the case studies; in S14, the time of the procedures of Section 5.3 of the main paper, how its curve of missed detections is computed, the factors at which integration stops, and the scope of the guarantee of the test; in S15, the rewriting of formulations that break the dependency rules; in S16, the settings for reproducing the solvability-range test; and in S17, the property constants of batch distillation. Equations, definitions, theorems, and references of the main paper are cited by its numbers; numbers in this material carry the prefix S.

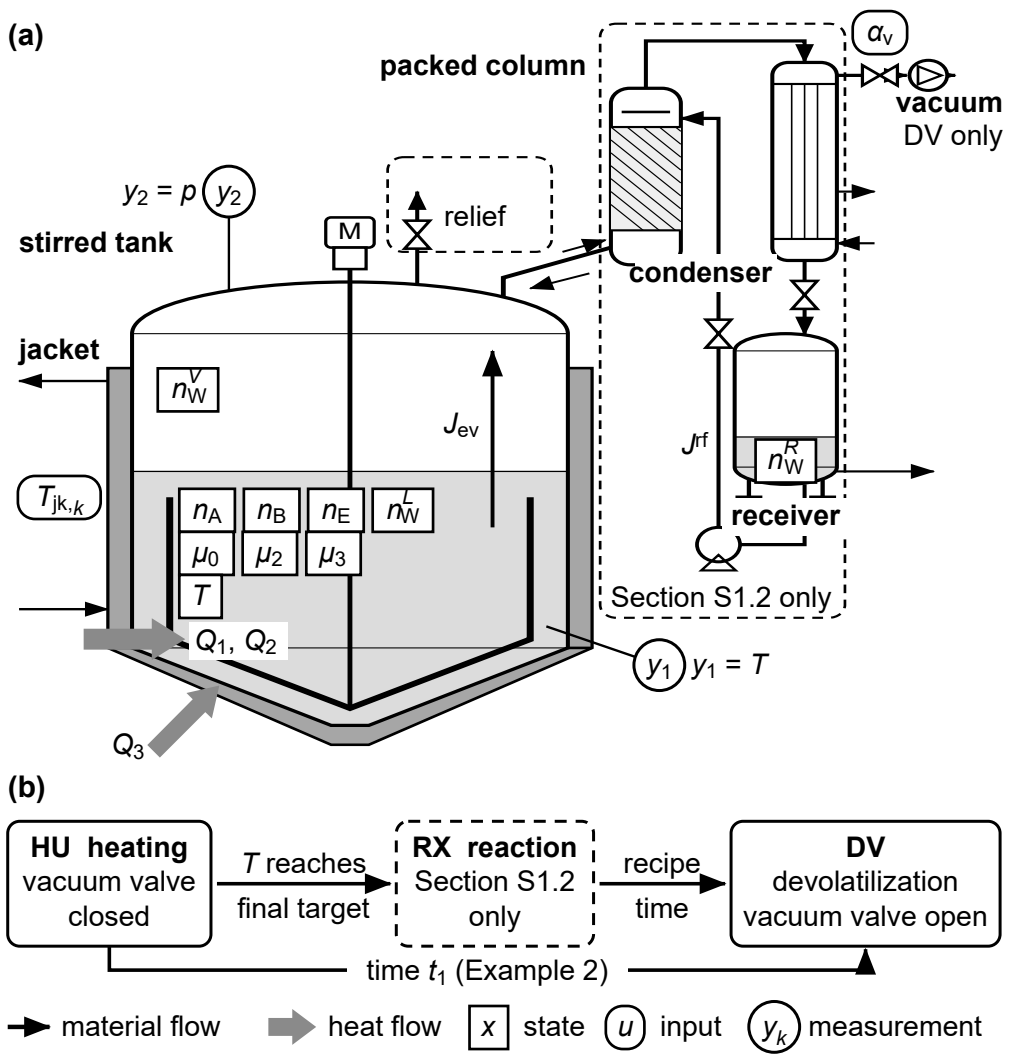



Fig. S1 Polycondensation batch of Example 2 and Section S1.2: (a) equipment and variables (symbols as in Example 2 and Section S2; $Q_1$, $Q_2$, $Q_3$: heat flows from the two jacket zones at $T_{\mathrm{jk},k}$ and from the cone branch; dashed boxes: Section S1.2 only); (b) operating steps and switching conditions.

## S1 Polycondensation batch: Example 2 and learning a heat-transfer correction from training targets back-calculated from operating data

The polycondensation batch is shown as a real-process type, with species as symbols and time normalized (basis stated in each figure and table). Raw materials, species names, actual parameter values, and operating data are withheld.

### S1.1 Example 2 (batch polycondensation)

Consider reversible polycondensation in a stirred tank: functional groups A and B form bond E, releasing byproduct W. Example 2 covers the equipment of Fig. S1 outside the dashed boxes. The liquid holds A, B, E, and W; the headspace holds W vapor and inert gas I. Rates

take the textbook form under Flory's equal-reactivity assumption. Variables are dimensionless: time, temperature, and amounts are normalized by batch length, devolatilization temperature, and the charged amount of functional group A; the gas constant is 1. At time $t_1$, the sequencer switches the reactor from heating (HU, vacuum valve closed) to vacuum devolatilization (DV, valve open). W evaporation is written in two ways: the first gives the evaporation rate through a finite volumetric mass-transfer coefficient $k_L a$; the second combines liquid and gas W and balances the total.

$$
\begin{aligned}
&\mu_0 = \tfrac{1}{2}(n_{\mathrm{A}} + n_{\mathrm{B}}), \quad \mu_1 = \mu_0 + n_{\mathrm{E}}, \\
&V_{\mathrm{L}} = \bar{V}_{\mathrm{m}} \mu_1 + \bar{V}_{\mathrm{W}} n_{\mathrm{W}}^{L}, \\
&c_{\mathrm{A}} = \frac{n_{\mathrm{A}}}{V_{\mathrm{L}}},\ c_{\mathrm{B}} = \frac{n_{\mathrm{B}}}{V_{\mathrm{L}}},\ c_{\mathrm{E}} = \frac{n_{\mathrm{E}}}{V_{\mathrm{L}}},\ c_{\mathrm{W}} = \frac{n_{\mathrm{W}}^{L}}{V_{\mathrm{L}}},
\end{aligned}
\tag{S1.1}
$$

$$
\begin{aligned}
&p = \frac{(n_{\mathrm{W}}^{V} + n_{\mathrm{I}})\, T}{V_{\mathrm{G}}}, \qquad \xi_{\mathrm{W}}^{V} = \frac{n_{\mathrm{W}}^{V}}{n_{\mathrm{W}}^{V} + n_{\mathrm{I}}}, \\
&p_{\mathrm{W}} = \xi_{\mathrm{W}}^{V}\, p,
\end{aligned}
\tag{S1.2}
$$

$$
\begin{aligned}
&K_{\mathrm{W}}(T) = K_{\mathrm{W0}} \exp\bigl(\gamma_{\mathrm{v}}(1 - 1/T)\bigr), \\
&c_{\mathrm{W}}^{*} = p_{\mathrm{W}}/K_{\mathrm{W}},
\end{aligned}
\tag{S1.3}
$$

$$
\begin{aligned}
&k_{\mathrm{f}} = k_0 \exp\bigl(\gamma_{\mathrm{r}}(1 - 1/T)\bigr), \\
&r_{\mathrm{f}} = V_{\mathrm{L}} k_{\mathrm{f}} c_{\mathrm{A}} c_{\mathrm{B}}, \quad r_{\mathrm{b}} = V_{\mathrm{L}} \frac{k_{\mathrm{f}}}{K_{\mathrm{eq}}} c_{\mathrm{E}} c_{\mathrm{W}}, \\
&r = r_{\mathrm{f}} - r_{\mathrm{b}}, \quad q_{\mathrm{r}} = \Delta H_{\mathrm{r}}\, r, \quad s_{\mathrm{b}} = \frac{k_{\mathrm{f}}}{K_{\mathrm{eq}}} c_{\mathrm{W}},
\end{aligned}
\tag{S1.4}
$$

$$
\begin{aligned}
&\dot{\mu}_2 = 2 r_{\mathrm{f}} \Bigl(\frac{\mu_1}{\mu_0}\Bigr)^2 - \frac{s_{\mathrm{b}}}{3}(\mu_3 - \mu_1), \\
&\mu_3 = \frac{\mu_2\,(2\mu_2\mu_0 - \mu_1^2)}{\mu_1\mu_0},
\end{aligned}
\tag{S1.5}
$$

$$
\begin{aligned}
&X_{\mathrm{w}} = \mu_2/\mu_1, \\
&\eta = \eta_0 X_{\mathrm{w}} \bigl(1 + (X_{\mathrm{w}}/X_{\mathrm{c}})^{2.4}\bigr) \exp\bigl(\gamma_\eta (1/T - 1)\bigr),
\end{aligned}
\tag{S1.6}
$$

$$
\begin{aligned}
&k_L a = k_L a_0\, (\eta/\eta_0)^{-1/2}, \quad J_{\mathrm{vt}} = \alpha_{\mathrm{v}} k_{\mathrm{v}} (p - p_{\mathrm{vac}}), \\
&J_{\mathrm{vt,W}} = \xi_{\mathrm{W}}^{V} J_{\mathrm{vt}}, \quad J_{\mathrm{vt,I}} = (1 - \xi_{\mathrm{W}}^{V}) J_{\mathrm{vt}}; \\
&\quad \text{first formulation only } J_{\mathrm{ev}} = k_L a\, V_{\mathrm{L}} (c_{\mathrm{W}} - c_{\mathrm{W}}^{*}), \\
&\quad q_{\mathrm{ev}} = \Delta H_{\mathrm{W}} J_{\mathrm{ev}},
\end{aligned}
\tag{S1.7}
$$

$$
Q = U A_{\mathrm{jk}}\, (T_{\mathrm{jk}} - T), \tag{S1.8}
$$

$$
\begin{aligned}
&\dot{n}_{\mathrm{A}} = \dot{n}_{\mathrm{B}} = -r, \quad \dot{n}_{\mathrm{E}} = r, \quad \dot{n}_{\mathrm{W}}^{L} = r - J_{\mathrm{ev}}, \\
&\dot{n}_{\mathrm{W}}^{V} = J_{\mathrm{ev}} - J_{\mathrm{vt,W}}, \quad \dot{n}_{\mathrm{I}} = -J_{\mathrm{vt,I}}, \\
&\mathcal{C}\dot{T} = Q + q_{\mathrm{r}} - q_{\mathrm{ev}},
\end{aligned}
\tag{S1.9}
$$

$$
\begin{aligned}
&\dot{n}_{\mathrm{A}} = \dot{n}_{\mathrm{B}} = -r, \quad \dot{n}_{\mathrm{E}} = r, \quad \dot{n}_{\mathrm{W}} = r - J_{\mathrm{vt,W}}, \\
&\dot{n}_{\mathrm{I}} = -J_{\mathrm{vt,I}}, \quad \dot{H} = Q + q_{\mathrm{r}} - \Delta H_{\mathrm{W}} J_{\mathrm{vt,W}},
\end{aligned}
\tag{S1.10}
$$

$$
\begin{aligned}
&(n_{\mathrm{W}}^{L}, n_{\mathrm{W}}^{V}, T) \\
&\quad = \Theta(n_{\mathrm{W}}, H, n_{\mathrm{A}}, n_{\mathrm{B}}, n_{\mathrm{E}}, n_{\mathrm{I}}): \\
&\quad n_{\mathrm{W}}^{L} + n_{\mathrm{W}}^{V} = n_{\mathrm{W}}, \quad \mathcal{C}T + \Delta H_{\mathrm{W}} n_{\mathrm{W}}^{V} = H, \\
&\quad c_{\mathrm{W}} = c_{\mathrm{W}}^{*}, \quad \beta = \frac{n_{\mathrm{W}}^{V}}{n_{\mathrm{W}}},
\end{aligned}
\tag{S1.11}
$$

$$
y = (T,\, p), \tag{S1.12}
$$

$$
\mathcal{T}_1 = \mathbb{1}. \tag{S1.13}
$$

In Eq. (S1.1), the component amounts fix the zeroth and first chain-length moments $\mu_0$, $\mu_1$, since each linear chain has two ends, where $V_{\mathrm{L}}$ is the liquid volume, $\bar{V}_{\mathrm{m}}$ and $\bar{V}_{\mathrm{W}}$ the molar volumes of the repeating unit and W, and $c$ a concentration. Eq. (S1.2) gives the headspace pressure $p$ (volume $V_{\mathrm{G}}$) and W partial pressure $p_{\mathrm{W}}$. In Eq. (S1.3), $K_{\mathrm{W}}$ is the Henry coefficient of W, defined as partial pressure over liquid concentration, with reference-temperature value $K_{\mathrm{W0}}$ and temperature coefficient $\gamma_{\mathrm{v}}$, and $c_{\mathrm{W}}^{*}$ is the equilibrium liquid concentration of W. Eq. (S1.4) gives the forward, backward, and net reaction rates, the heat generation rate of reaction $q_{\mathrm{r}}$, and the scission frequency per bond $s_{\mathrm{b}}$. Here $k_{\mathrm{f}}$ is the forward rate constant, with reference-temperature value $k_0$ and temperature coefficient $\gamma_{\mathrm{r}}$, $K_{\mathrm{eq}}$ the reaction equilibrium constant, and $\Delta H_{\mathrm{r}}$ the heat of reaction, positive when exothermic. Eq. (S1.5) is the ODE of the second moment $\mu_2$; the third moment $\mu_3$ follows from a lower-moment truncation equation, exact for the Schulz–Zimm distribution. Eq. (S1.6) gives the melt viscosity $\eta$ from the weight-average chain length $X_{\mathrm{w}}$, and Eq. (S1.7) lowers $k_L a$ with it. Here $\eta_0$ is the reference viscosity, $X_{\mathrm{c}}$ the critical chain length for entanglement, $\gamma_\eta$ a temperature coefficient, and $k_L a_0$ the value of $k_L a$ at the reference viscosity. In Eq. (S1.7), $J_{\mathrm{vt}}$ is the vent flow rate through the vacuum valve of opening $\alpha_{\mathrm{v}}$ and flow coefficient $k_{\mathrm{v}}$. $J_{\mathrm{ev}}$ and $\Delta H_{\mathrm{W}}$ are the evaporation rate and latent heat of vaporization of W, $J_{\mathrm{vt,W}}$ and $J_{\mathrm{vt,I}}$ the vented flows of W and I, and $q_{\mathrm{ev}}$ the latent-heat flow of evaporation. (S1.8) is the heat-transfer equation (E4) of Example 1 in the main paper. Eq. (S1.9) holds the first formulation's balances, where $\mathcal{C}$ is the heat capacity of the liquid and vessel. Eqs. (S1.10) and (S1.11) hold the second's and give each phase's W amount and the temperature from total W amount $n_{\mathrm{W}}$ and total enthalpy $H$. Differentiating $H := \mathcal{C}T + \Delta H_{\mathrm{W}} n_{\mathrm{W}}^{V}$ in time with Eq. (S1.9) yields the $\dot{H}$ equation of Eq. (S1.10): the two formulations write the same conservation laws in different coordinates. The input is $u = (T_{\mathrm{jk}}, \alpha_{\mathrm{v}}, p_{\mathrm{vac}})$, where $T_{\mathrm{jk}}$ is the jacket temperature and $p_{\mathrm{vac}}$ the vacuum-side pressure. Only $\alpha_{\mathrm{v}}$ changes at the switch and the state carries over, and therefore $\mathcal{T}_1$ in Eq. (S1.13) is the identity matrix $\mathbb{1}$.

Example 2's first formulation has $x_M = (n_{\mathrm{A}}, n_{\mathrm{B}}, n_{\mathrm{E}}, n_{\mathrm{W}}^{L}, n_{\mathrm{W}}^{V}, n_{\mathrm{I}})$, $x_H = T$, and $x_D = \mu_2$; $\mu_0$ and $\mu_1$, fixed from component amounts by Eq. (S1.1), are not state variables. With $T$ in Eq. (S1.9) replaced by $H$, it is the rate-based form (Section 2.3.6 of the main paper) with $g_{\mathrm{eq}} = V_{\mathrm{L}}(c_{\mathrm{W}} - c_{\mathrm{W}}^{*})$ and $k = k_L a$. The second formulation is the merging (Definition 9 of the main paper) of W's liquid–gas set. Its totals are the component amounts and total enthalpy $H$ of Eq. (S1.10), W summed over both phases; Eq. (S1.11) returns $(n_{\mathrm{W}}^{L}, n_{\mathrm{W}}^{V}, T)$ and $\beta$ as a phase-split calculation. The merged balance volume keeps the liquid-phase second moment $\mu_2$. $\mathcal{O}_m$ of the second formulation consists of points with positive component amounts and total gas-phase amount and vapor

fraction $\beta$ (W's gas-phase share) in $(0, 1)$. In Example 2's $\Gamma = (\mathrm{HU}, t_1, \mathrm{DV})$, both modes have the same state variables with the same volume–class assignment, and therefore the transition map is the identity in Eq. (S1.13).

## S1.2 Learning a heat-transfer correction from training targets back-calculated from operating data

The reference model's predicted liquid temperature of the polycondensation batch deviates from the real plant, differently in each batch. The heat-transfer coefficient and its dependence on liquid temperature and viscosity differ from the model's, and fouling of heat-transfer surfaces and reaction progress also vary between batches. On virtual batches with known true values, this subsection examines whether, for a correction of the heat-transfer equation alone, regression on training targets computed at each time from operating data reduces this deviation as much as trajectory fitting. Back-calculating training targets from balances and measurements before learning is the principle of incremental identification (Brendel et al., 2006); this example applies it to a heat-transfer correction at real-plant scale. Here the reaction-rate and devolatilization equations also differ from the true ones and enter the training targets, and therefore some of the flux-estimation equations differ from the true model.

The model extends Example 2's model to the real equipment: reaction and devolatilization follow a standard melt-polycondensation reactor model (Seavey and Liu, 2008), and jacket heat transfer and agitation heat follow stirred-tank heat-transfer coefficients (Chilton et al., 1944) and high-viscosity agitation power (Metzner and Otto, 1957). Fig. S1 shows the equipment, variables, and differences between operating steps; Section S2 and Section S3 give all equations by role. The correction involves the liquid energy balance:

$$\mathcal{C}(T)\,\dot{T} = Q + q_{\mathrm{r}} + Q_{\mathrm{ag}} - q_{\mathrm{ev}} - q_{\mathrm{rf}} - Q_{\mathrm{ls}} \tag{S1.14}$$

On the right are jacket heat duty $Q$, heat of reaction $q_{\mathrm{r}}$, agitation heat $Q_{\mathrm{ag}}$, latent heats $q_{\mathrm{ev}}$, $q_{\mathrm{rf}}$ of by-product W accompanying distillation and reflux, and heat loss $Q_{\mathrm{ls}}$; $\mathcal{C}(T)$ is the heat capacity of liquid and vessel. Heat enters through two jacket zones and the lower cone branch, and therefore the three paths are combined into a driving temperature $T_{\mathrm{dr}}$ (zone and supply temperatures weighted by each path's heat-transfer coefficient times area) and the sum $(UA)_0$ of these products:

$$Q = (UA)_0\,(T_{\mathrm{dr}} - T) \tag{S1.15}$$

The correction-comparison model predicts the liquid temperature from linearly interpolated 1-min measurements of these heating-medium temperatures, vessel pressure, agitator speed, and agitator power.

Verification needs true values, and therefore 15 virtual batches with batch-to-batch varied reference-model coefficients replace the real plant. The coefficients were fitted to the liquid temperatures of 15 consecutive real batches of the same product, one each. For the heat-transfer coefficient, the true factor over the reference model (the true **correction ratio**) has the form

$$\lambda^{\mathrm{true}} = \exp\bigl(b_0 + b_T\,T_{\mathrm{n}}\bigr)\Bigl(\frac{\eta}{\eta_{\mathrm{piv}}}\Bigr)^{-b_\eta}, \qquad T_{\mathrm{n}} = \frac{T - T_{\mathrm{lo}}}{T_{\mathrm{hi}} - T_{\mathrm{lo}}} \tag{S1.16}$$

$T_{\mathrm{n}}$ is the liquid temperature scaled to 0–1 from the recipe's charging temperature $T_{\mathrm{lo}}$ to its final target temperature $T_{\mathrm{hi}}$, $\eta$ is the viscosity, and $\eta_{\mathrm{piv}}$ its reference value. Six coefficients were varied: in *heat transfer*, the magnitude $e^{b_0}$ of the heat-transfer coefficient, its dependences $b_T$, $b_\eta$ on liquid temperature and viscosity, and heat loss; in *conversion*, the reaction rate; and in *transport*, the devolatilization volumetric mass-transfer coefficient. Over the 15 batches, their factors over the reference model were 0.7–0.9 for the heat-transfer magnitude, 1.0–3.6 for the ratio $e^{b_T}$ of the correction ratios at $T_{\mathrm{n}} = 1$ and 0, 1.0–1.5 for heat loss, 0.8–1.1 for reaction rate, and 0.8–1.2 for the devolatilization coefficient ($b_\eta$ was $-0.07$ to 0.31). Balance, volume, and vapor–liquid equilibrium equations are the reference model's, and therefore each virtual batch differs from it only in coefficients of constitutive equations (a true model of Section 4.4 of the main paper). Each virtual batch was operated with the real plant's recipe and process control system (commands passed by a 1-min zero-order hold), and its measurements with added noise formed the operating data. The noise standard deviations were 0.2 K for liquid temperature, 0.5 K for heating-medium temperatures, and relative 1%, 2%, 5%, and 1% for vessel pressure, agitator power, viscosity, and cumulative distillate. Fig. S2 overlays these data for the 15 batches; the configuration and switching conditions of the process control system are given in Section S3 and Section S2.

The correction multiplies $(UA)_0$ in Eq. (S1.15) by a correction ratio $\hat{\lambda}$ (a correction on the heat-transfer output):

$$\begin{gathered} Q = \hat{\lambda}\bigl(T_{\mathrm{n}}, \ell_S, \ell_\eta\bigr)\,(UA)_0\,(T_{\mathrm{dr}} - T), \\ \ell_S = \ln\frac{S}{S_{\mathrm{max}}}, \qquad \ell_\eta = \ln\frac{\eta}{\eta_{\mathrm{piv}}} \end{gathered} \tag{S1.17}$$

$\hat{\lambda}$ depends on liquid temperature, agitator speed $S$, and viscosity, where $S_{\mathrm{max}}$ is the high-side speed. Liquid temperature (state variable), agitator speed (input), and viscosity (*characterization* output) are all received quantities of Definition 4 (R3) of the main paper. Training targets are computed at each time from measurements by solving the energy balance in Eq. (S1.14) for $Q$ (flux-estimation equations without the heat-transfer equation):

$$\lambda^*(t) = \frac{\mathcal{C}(T)\,\dot{T} - Q_{\mathrm{ag}} - q_{\mathrm{r}} + q_{\mathrm{ev}} + q_{\mathrm{rf}} + Q_{\mathrm{ls}}}{(UA)_0\,\bigl(T_{\mathrm{dr}} - T\bigr)} \tag{S1.18}$$

$\dot{T}$ is the first derivative of a Savitzky–Golay filter (second order, 15-min window) that smooths the measured liquid temperature; Section S2.2 gives its sensitivity to noise and sampling interval. The denominator of Eq. (S1.18) is the sensitivity of the heat duty to the correction ratio; where it is small, the targets amplify measurement noise, and therefore they are used only at driving temperature differences of at least 20 K (identification window).

**Verification: reduction of the deviation by the heat-transfer correction** For the training targets, the flux-estimation equations are the energy balance in Eq. (S1.14) and the following:

$$
\begin{gathered}
q_{\mathrm{r}} = \Delta H_{\mathrm{r}}\, r, \qquad q_{\mathrm{ev}} = \Delta H_{\mathrm{W}}\, J_{\mathrm{ev}}, \\
q_{\mathrm{rf}} = \mathcal{C}_{\mathrm{W}}^{L} J^{\mathrm{rf}} (T - T_{\mathrm{rf}}), \qquad Q_{\mathrm{ls}} = (UA)_{\mathrm{ls}} (T - T_{\mathrm{amb}})
\end{gathered}
\tag{S1.19}
$$

The reaction rate $r$ and the evaporation and reflux flows $J_{\mathrm{ev}}$, $J^{\mathrm{rf}}$ can only be computed from unmeasured compositions with the reference-model equations of Section S2; the agitation heat $Q_{\mathrm{ag}}$ is the measured agitator power. The energy balance is the true model's, but Eq. (S1.19) may differ from it through the coefficients varied in the virtual batches and the compositions; that error enters the training targets. The compositions for the training targets were therefore computed with a model whose factor on the heat-transfer coefficient alone was adjusted to that batch's liquid temperature. In the identification window, the relative RMS error of the training targets against the true correction ratio had a median of 6.5% over the 15 batches (range 3.5–12%); Section S2.1 compares it with using reference-model compositions. Since the training targets subtract the heat loss with the reference-model equation, they underestimate the heat duty by its difference from the true heat loss (3.4% of the heat duty in the identification window, median), and their mean was 3.4% below the true correction ratio (+0.4% with the difference restored). Regressing these targets with the polynomial and small neural network of Table S1 gave $\hat{\lambda}$; each batch's correction was learned only from the other 14 batches. Fig. S3 plots the liquid-temperature residuals of the 15 batches before and after correction; after correction, the residuals were smaller in all 15. The relative RMS error of the learned polynomial's correction ratio against the true one had a median over the 15 batches of 6.4% inside the identification window and 12% outside. The fraction of the sum of squared liquid-temperature residuals over the 15 batches removed by the correction (the reduction) was 90% for the learned correction, polynomial and neural network alike (RMS residual from 6.6 K to 2.1 K), and 79–85% for a constant factor on the heat-transfer coefficient. Fitting the same polynomial to the 15 batches' liquid temperatures solved with the corrected model gave a reduction of 92%, almost the same as the 91% of regression on training targets (both learned from and evaluated on the 15 batches). In regression, the model is integrated only to fit the constant factors that build the training-target compositions (182 in total for the 15 batches); within learning, no model is integrated with learner values inserted. Trajectory fitting of the same polynomial took 255 integrations to reach the reduction of regression. As Table S2 shows, the reduction stayed at 90% or more both with a step of the agitation flow regime (the heat-transfer coefficient drops by 26% as viscosity rises) multiplied into the true correction ratio and with learning only from earlier-operated batches.

Hence, where liquid temperature, agitator speed, and viscosity set the heat-transfer coefficient's change, engineers can predict the liquid temperature as accurately as trajectory fitting, without breaking the balances, by regressing the correction once on training targets computed at each time from past batches' operating data.

Table S1 Regression settings for the correction ratio.

| | |
| --- | --- |
| Training targets | $\ln \lambda^*$ in the identification window (heating to start of pressure reduction, driving temperature difference $\geq 20$ K), about 175 points per batch |
| Inputs | $T_{\mathrm{n}}$, $\ell_S$, $\ell_\eta$ (training: measured values; corrected model: its own liquid temperature and viscosity; extended smoothly outside the training range) |
| Training and evaluation | Leave one batch out (trained on the other 14 batches, about 2500 points) |
| Polynomial | $\ln \hat{\lambda} = \alpha_0 + \alpha_1 T_{\mathrm{n}} + \alpha_2 T_{\mathrm{n}}^2 + \alpha_3 \ell_\eta + \alpha_4 \ell_\eta^2 + \alpha_5 T_{\mathrm{n}} \ell_\eta + \alpha_6 \ell_S$; penalty $10^{-6}$ times the sum of squared coefficients added to the mean squared error |
| Neural network | Fully connected 3–8–1 (tanh), standardized inputs and output, weight penalty $10^{-3}$, L-BFGS-B; mean of three random initializations |
| Output range | $\hat{\lambda}$ in [0.2, 3]; outside the training range of the inputs and outside this interval of the output, a tanh saturation with a margin of 5% of the range, so that $\hat{\lambda}$ is $C^1$ |

Table S2 Reduction of the squared residual of the liquid temperature by each correction, pooled over the 15 batches (%), for two forms of the true correction ratio. Brackets: paired 95% interval of the difference from the learned polynomial (points; batches resampled).

| Correction | In-family form (paper) | Flow-regime step |
| --- | --- | --- |
| Constant fitted to the other 14 batches | 79 [−15.7, −6.9] | 91 [−5.9, −2.4] |
| Own-batch constant (refitting) | 85 [−10.2, 0.2] | 93 [−3.7, 1.4] |
| Learned (polynomial) | 90 | 95 |
| Learned from earlier batches only (batches 4–15, polynomial) | 90 | 97 |

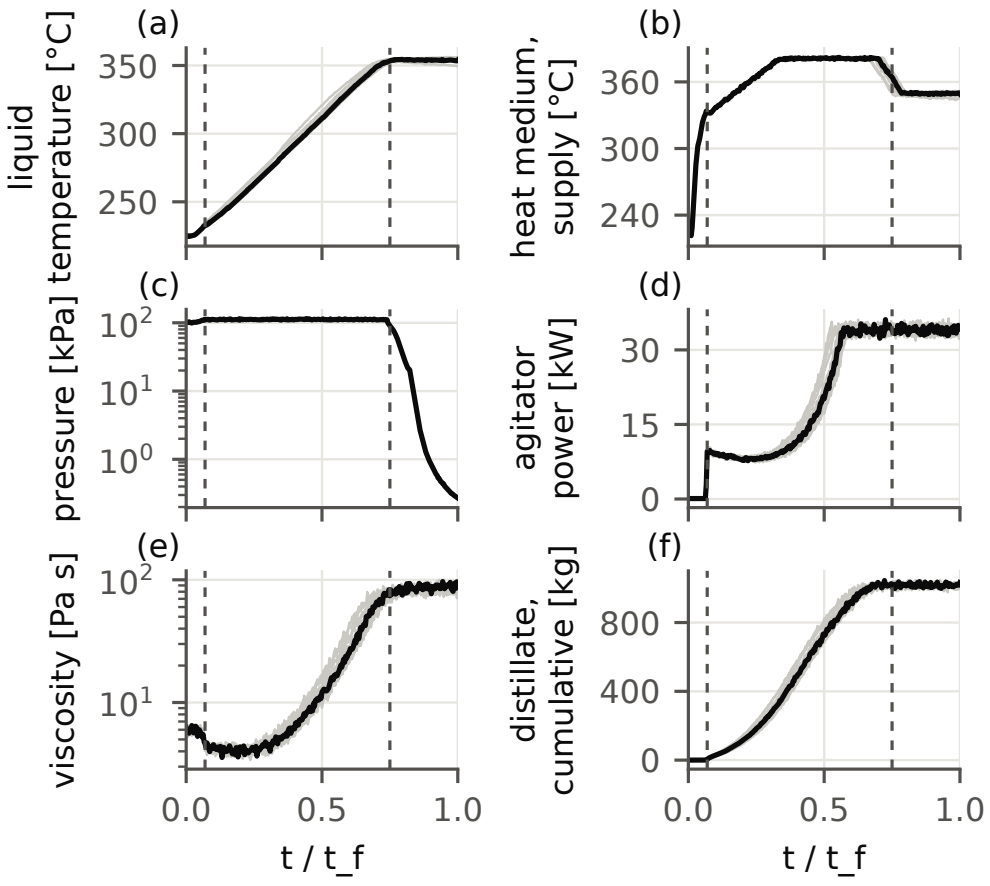


Fig. S2 Operating data of the 15 virtual batches used to train and evaluate the correction. The thick line is virtual batch 13; the dashed vertical lines mark its start of distillation and of pressure reduction. Time is normalized by the batch length.

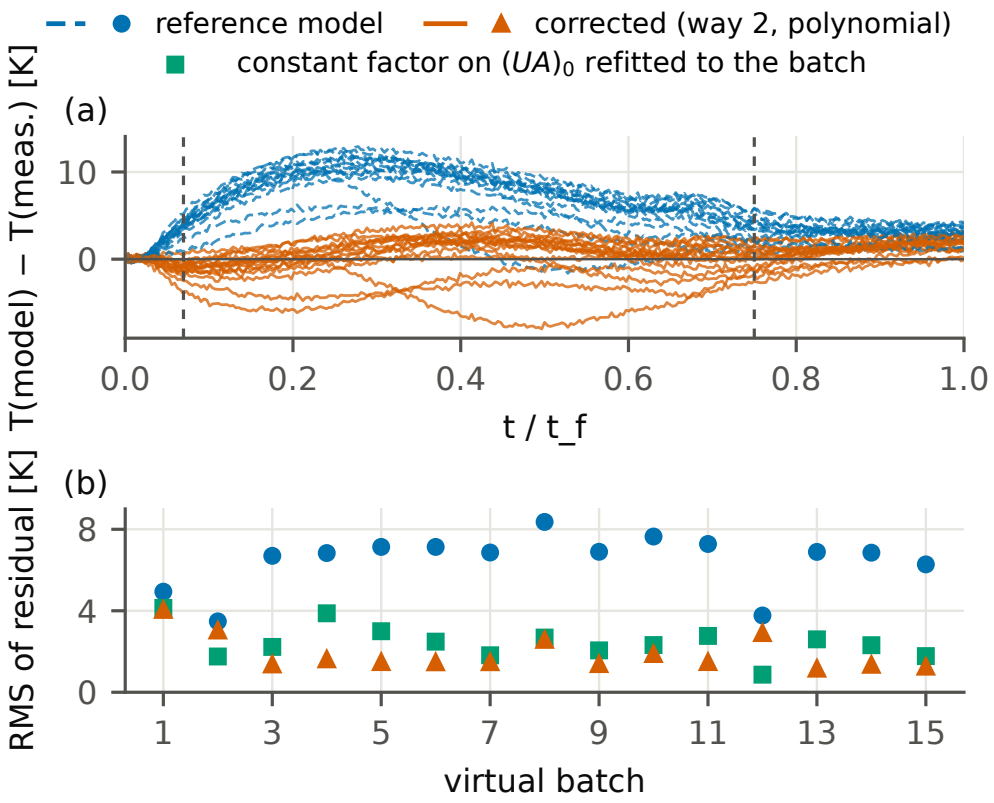


Fig. S3 Effect of the correction on the 15 virtual batches: (a) residual of the liquid temperature (model minus measurement) of the reference model (dashed) and of the model corrected with the learned polynomial (solid), with the start of distillation and of pressure reduction of virtual batch 13 (dashed vertical lines; the identification window ends at the latter); (b) RMS of the residual per batch, with the constant factor on $(UA)_0$ refitted to each batch.

# S2 Equations of the polycondensation batch model

All equations of the correction-comparison model of Section S1 (with measurements as inputs) are given by role. Section S3 gives the equations the virtual plant adds (W in the gas phase and the receiver vessel; jacket and condenser energy balances) and the control laws and valve characteristics of the process control system. Species are symbols: A and B are functional groups, E a bond, W a volatile byproduct, and D a deactivated end. The first moment $\mu_1$ is constant, the number of charged units: $\mu_1 = n_{\mathrm{A}}(0) = n_{\mathrm{B}}(0)$. Initially, $n_{\mathrm{A}} = n_{\mathrm{B}} = \mu_0 = \mu_2 = \mu_3 = \mu_1$ and $n_{\mathrm{E}} = n_{\mathrm{W}}^L = n_{\mathrm{D}} = 0$. $\min_{\mathrm{s}}$ and $\max_{\mathrm{s}}(\cdot, 0)$ are the log-sum-smoothed minimum and positive part, with width about one thousandth of the flow and heat-flow values. The nine state variables are $n_{\mathrm{A}}, n_{\mathrm{B}}, n_{\mathrm{E}}, n_{\mathrm{W}}^L, n_{\mathrm{D}}, T, \mu_0, \mu_2, \mu_3$.

*Mapping* gives the liquid volume, the concentration of W, the Henry coefficient, the equilibrium liquid concentration of W, the temperature of the returning liquid, and the fraction of W that remains vapor at the condenser outlet.

$$
\begin{aligned}
&V_{\mathrm{L}} = \frac{V_{\mathrm{L0}}}{1 - b_V\,(T - T_V)}, \quad c_{\mathrm{W}} = \frac{n_{\mathrm{W}}^L}{V_{\mathrm{L}}}, \\
&K_{\mathrm{W}}(T) = K_{\mathrm{W0}} \exp\bigl(\gamma_{\mathrm{v}}(1 - T_{\mathrm{ref}}/T)\bigr), \quad c_{\mathrm{W}}^* = \frac{p}{K_{\mathrm{W}}(T)},
\end{aligned}
\tag{S2.1}
$$

$$
T_{\mathrm{rf}} = T_{\mathrm{W}}^{\mathrm{sat}}(p), \qquad 1 - \xi_{\mathrm{W}}^{V*} = \frac{\max_{\mathrm{s}}\bigl(p - p_{\mathrm{W}}^{\mathrm{sat}}(T_{\mathrm{cw}}),\, 0\bigr)}{p}
\tag{S2.2}
$$

The liquid volume is the charge divided by a density linear in temperature and depends on neither composition nor pressure. The equilibrium liquid concentration is written with the measured total pressure $p$. Since the condenser cannot condense W at partial pressures below the vapor pressure of W at the cooling-water temperature $T_{\mathrm{cw}}$, the condensed fraction approaches zero under deep vacuum.

*Conversion* gives the rate constants, reaction rates, and reaction heat.

$$
k_j(T) = k_{j0} \exp\bigl(\gamma_j(1 - T_{\mathrm{ref}}/T)\bigr), \quad j \in \{\mathrm{f, b, d, sc, cr}\},
\tag{S2.3}
$$

$$
\begin{aligned}
&r_{\mathrm{f}} = k_{\mathrm{f}} \frac{n_{\mathrm{A}} n_{\mathrm{B}}}{V_{\mathrm{L}}}, \quad r_{\mathrm{b}} = k_{\mathrm{b}}\, n_{\mathrm{E}}\, c_{\mathrm{W}}, \quad r = r_{\mathrm{f}} - r_{\mathrm{b}}, \\
&r_{\mathrm{d}} = k_{\mathrm{d}}\, n_{\mathrm{B}}, \quad r_{\mathrm{sc}} = k_{\mathrm{sc}}\, \mu_1, \quad r_{\mathrm{cr}} = k_{\mathrm{cr}} \frac{\mu_1^2}{V_{\mathrm{L}}}, \quad q_{\mathrm{r}} = \Delta H_{\mathrm{r}}\, r
\end{aligned}
\tag{S2.4}
$$

The subscripts denote the forward reaction, the backward reaction, end deactivation, thermal main-chain scission, and thermal crosslinking. The forward and backward reactions have equal temperature coefficients, and therefore the equilibrium constant does not depend on temperature. The crosslinking rate constant $k_{\mathrm{cr}}$ is zero.

*Characterization* gives the average chain lengths, the truncation coefficients, and two viscosities.

$$X_{\mathrm{n}} = \frac{\mu_1}{\mu_0}, \quad X_{\mathrm{w}} = \frac{\mu_2}{\mu_1}, \quad X_{\mathrm{z}} = \frac{\mu_3}{\mu_2},$$

$$\Psi_3 = \frac{6X_{\mathrm{n}}^2 - 6X_{\mathrm{n}} + 1}{(2X_{\mathrm{n}} - 1)^2}, \quad \Psi_4 = \frac{12X_{\mathrm{n}}^2 - 12X_{\mathrm{n}} + 1}{6X_{\mathrm{n}}^2 - 6X_{\mathrm{n}} + 1}, \tag{S2.5}$$

$$\begin{aligned}
\eta = {} & \eta_{\mathrm{a}} \left(\frac{X_{\mathrm{w}}}{X_{\mathrm{w,a}}}\right)^{b_{\mathrm{lo}}} \\
& \times \left(\frac{1 + (X_{\mathrm{w}}/X_{\mathrm{c}})^{b_s}}{1 + (X_{\mathrm{w,a}}/X_{\mathrm{c}})^{b_s}}\right)^{(b_{\mathrm{hi}} - b_{\mathrm{lo}})/b_s} \\
& \times \left(\frac{X_{\mathrm{z}}}{X_{\mathrm{w}}}\right)^{b_z} e^{\gamma_\eta (T_{\mathrm{a}}/T - 1)} \left(1 + (S/S_{\mathrm{c}})^2\right)^{-b_{\mathrm{sh}}/2} \\
& \times \frac{1 - b_{\mathrm{or}}\, \Xi(X_{\mathrm{w}})}{1 - b_{\mathrm{or}}\, \Xi(X_{\mathrm{w,a}})},
\end{aligned} \tag{S2.6}$$

$$\Xi(X_{\mathrm{w}}) = \left(1 + \exp\left(-b_{\mathrm{tr}}(X_{\mathrm{w}} - X_{\mathrm{tr}})/X_{\mathrm{w,a}}\right)\right)^{-1},$$

$$\eta_{\mathrm{mt}} = \eta \big|_{X_{\mathrm{z}} = X_{\mathrm{w}},\ S = 0} \tag{S2.7}$$

When the chain lengths follow the most probable distribution, the truncation coefficients give $\mu_3 = \Psi_3 \mu_2^2/\mu_1$ and $\mu_4 = \Psi_4 \mu_3 \mu_2/\mu_1$. The reported viscosity $\eta$ is written relative to the viscosity $\eta_{\mathrm{a}}$, temperature $T_{\mathrm{a}}$, and chain length $X_{\mathrm{w,a}}$ at the reference point at the batch end. In order, its factors are the molecular weight (the exponent changes from $b_{\mathrm{lo}}$ to $b_{\mathrm{hi}}$ across the entanglement chain length $X_{\mathrm{c}}$), the distribution tail, temperature, shear thinning, and a correction that switches with molecular weight. The viscosity for mass transport, $\eta_{\mathrm{mt}}$, omits the tail and shear factors.

*Transport* gives the volumetric mass-transfer coefficient, the evaporation rate, the flows of condensed W returned to the vessel and accumulated in the receiver vessel, and the accompanying enthalpy flows. The equations differ among three modes: the no-evaporation, total-reflux, and distillate-withdrawal modes.

$$\begin{aligned}
& k_L a = k_L a_0\, S^{b_1}\, \eta_{\mathrm{mt}}^{-b_2} \exp\left(-(\eta/\eta_{\mathrm{c}})^{b_3}\right), \\
& \eta_{\mathrm{c}} = b_{\mathrm{c}}\, \eta_{\mathrm{a}},
\end{aligned} \tag{S2.8}$$

$$J_{\mathrm{ev}} = \begin{cases} 0 & \text{no-evaporation mode} \\ \min_{\mathrm{s}}\left(k_L a\, (c_{\mathrm{W}} - c_{\mathrm{W}}^*)\, V_{\mathrm{L}},\ \dfrac{Q_{\mathrm{sp}}}{\Delta H_{\mathrm{W}}}\right) & \text{other modes} \end{cases},$$

$$J_{\mathrm{cd}} = J_{\mathrm{ev}}\left(1 - \xi_{\mathrm{W}}^{V*}\right),$$

$$\left(J^{\mathrm{rf}},\, J^{\mathrm{ds}}\right) = \begin{cases} \left(J_{\mathrm{cd}},\, 0\right) & \text{other modes} \\ \left(\bar{J}^{\mathrm{rf}}(t),\ J_{\mathrm{cd}} - \bar{J}^{\mathrm{rf}}(t)\right) & \text{distillate-withdrawal mode} \end{cases} \tag{S2.9}$$

$$\begin{aligned}
& q_{\mathrm{ev}} = \Delta H_{\mathrm{W}}\, J_{\mathrm{ev}}, \\
& q_{\mathrm{rf}} = \mathcal{C}_{\mathrm{W}}^L\, J^{\mathrm{rf}}\, (T - T_{\mathrm{rf}})
\end{aligned} \tag{S2.10}$$

The last factor of the coefficient represents its sharp drop at high viscosity. W does not evaporate until the dissolved W concentration reaches the equilibrium liquid concentration, and the evaporation rate is the smaller of the mass-transport and heat-supply limits. Condensed W returns to the vessel up to the upper limit $\bar{J}^{\mathrm{rf}}(t)$ set by the reflux valve, and the excess accumulates in the receiver vessel. The liquid pays the latent heat $q_{\mathrm{ev}}$ of all the evaporated W and the sensible heat $q_{\mathrm{rf}}$ that warms the liquid returning at $T_{\mathrm{rf}}$ to the liquid temperature ($\mathcal{C}_{\mathrm{W}}^L$ is the molar heat capacity of liquid W).

*Heat transfer* gives the liquid's heat fluxes from the two jacket zones and the cone branch, agitation heat, heat loss, and heat available for evaporation (I7).

$$\begin{aligned}
& Q_1 = (UA)_1\, (T_{\mathrm{jk},1} - T), \quad Q_2 = (UA)_2\, (T_{\mathrm{jk},2} - T), \\
& Q_3 = (UA)_{\mathrm{cn}}\, (T_{\mathrm{sup}} - T), \quad Q = Q_1 + Q_2 + Q_3,
\end{aligned} \tag{S2.11}$$

$$\begin{aligned}
& Q_{\mathrm{ag}} = Q_{\mathrm{ag}}^{\mathrm{m}}, \quad Q_{\mathrm{ls}} = (UA)_{\mathrm{ls}}\, (T - T_{\mathrm{amb}}), \\
& Q_{\mathrm{sp}} = \max_{\mathrm{s}}\left(\max_{\mathrm{s}}(Q, 0) + \max_{\mathrm{s}}(q_{\mathrm{r}}, 0) + Q_{\mathrm{ag}} - Q_{\mathrm{ls}},\, 0\right)
\end{aligned} \tag{S2.12}$$

$Q$ is that of Eq. (S1.15); the correction $\hat{\lambda}$ scales $(UA)_1, (UA)_2, (UA)_{\mathrm{cn}}$ equally. Zone and heating-medium supply temperatures are measured; agitation heat is measured agitator power $Q_{\mathrm{ag}}^{\mathrm{m}}$. Heat loss uses the heat-transfer coefficient times area $(UA)_{\mathrm{ls}}$ and ambient temperature $T_{\mathrm{amb}}$. Heat available for evaporation includes reaction heat, since boiling liquid spends that on evaporation too; the dependency is the heat-transfer counterpart of I5 in Table 3 of the main paper.

*Material accumulation* and *energy accumulation* are the conservation laws for the liquid-phase components and for the liquid energy written in the liquid temperature.

$$\begin{aligned}
& \dot{n}_{\mathrm{A}} = -r, \quad \dot{n}_{\mathrm{B}} = -r - r_{\mathrm{d}}, \quad \dot{n}_{\mathrm{E}} = r, \\
& \dot{n}_{\mathrm{W}}^L = r - J_{\mathrm{ev}} + J^{\mathrm{rf}}, \quad \dot{n}_{\mathrm{D}} = r_{\mathrm{d}},
\end{aligned} \tag{S2.13}$$

$$\begin{aligned}
& \mathcal{C}(T)\, \dot{T} = Q + q_{\mathrm{r}} + Q_{\mathrm{ag}} - q_{\mathrm{ev}} - q_{\mathrm{rf}} - Q_{\mathrm{ls}}, \\
& \mathcal{C}(T) = \mathcal{C}_{\mathrm{L}0}\left(1 + b_C\, (T - T_V)\right) + \mathcal{C}_{\mathrm{w}}
\end{aligned} \tag{S2.14}$$

In the liquid-phase balance of W, all the evaporated W leaves and the returned W enters. The heat capacity is the sum of a melt term and a term $\mathcal{C}_{\mathrm{w}}$ for the vessel wall and other parts.

*Characterization* also has the differential equations of the distribution moments.

$$\dot{\mu}_0 = -r_{\mathrm{f}} + r_{\mathrm{b}} + r_{\mathrm{sc}} - r_{\mathrm{cr}}, \tag{S2.15}$$

$$\dot{\mu}_2 = 2r_{\mathrm{f}} \left(\frac{\mu_1}{\mu_0}\right)^2 + 2r_{\mathrm{cr}} \left(\frac{\mu_2}{\mu_1}\right)^2 - \frac{1}{3} \Psi_3\, (r_{\mathrm{b}} + r_{\mathrm{sc}}) \left(\frac{\mu_2}{\mu_1}\right)^2, \tag{S2.16}$$

$$\dot{\mu}_3 = 6r_{\mathrm{f}} \frac{\mu_1 \mu_2}{\mu_0^2} + 6r_{\mathrm{cr}} \frac{\mu_2 \mu_3}{\mu_1^2} - \frac{1}{2} \Psi_4\, (r_{\mathrm{b}} + r_{\mathrm{sc}}) \frac{\mu_3 \mu_2}{\mu_1^2} \tag{S2.17}$$

The forward reaction is end-weighted random coupling, crosslinking is weight-weighted coupling, and the backward reaction and thermal scission are random scission.

Higher moments in the scission terms take truncation-equation values. The measurement equation is $y = T$; corrections are fitted and evaluated on the liquid temperature alone.

The process control system switches modes without delay on the following event indicators (likewise in the virtual plant).

$$e_{\mathrm{ev}} = c_{\mathrm{W}} - c_{\mathrm{W}}^{*}, \qquad e_{\mathrm{ds}} = J_{\mathrm{cd}} - \bar{J}^{\mathrm{rf}}(t), \qquad e = \eta - \eta_{\mathrm{end}} \tag{S2.18}$$

A positive crossing of $e_{\mathrm{ev}}$ switches from the no-evaporation to the total-reflux mode, a positive crossing of $e_{\mathrm{ds}}$ from the total-reflux to the distillate-withdrawal mode, and negative crossings switch back. States carry over continuously, and each mode's equations are smooth. The batch ends when the event indicator $e$ crosses zero upward; in this work's calculations, all batches had a common batch length and were stopped without this test.

## S2.1 Composition used in the training targets

The flux-estimation equations in Eq. (S1.19) of the training targets in Section S1 compute the unmeasured compositions with the reference-model equations, and therefore the choice of compositions changes the training-target error. Two choices were compared: compositions computed by the reference model (way 1), and by a model whose factor on the heat-transfer coefficient alone is adjusted to the liquid temperature of that batch (way 2). In the identification window, the relative RMS error of the training targets against the true correction ratio had a median over the 15 batches of 11% for way 1 (range 6.0–12%) and 6.5% for way 2 (range 3.5–12%). The reduction, the fraction by which the correction cut the sum of squared liquid-temperature residuals over the 15 batches, was 90% for the correction learned from way-2 targets and 77–78% for way 1. Training-target compositions should therefore be taken from the model whose factor on the heat-transfer coefficient is fitted to the batch.

## S2.2 Sensitivity to how the liquid-temperature derivative is computed

For the computation of $\dot{T}$ in Section S1 (Savitzky–Golay filter, second order, 15-min window), Table S3 gives the training-target error and the reduction under varied liquid-temperature measurement noise, sampling interval, and window width. Even as the training-target error grows to 10%, the reduction stays nearly unchanged at 89–90%: in this example the training-target error is set not by the noise in $\dot{T}$ but by the error of the compositions used in the flux-estimation equations.

# S3 Equations of the virtual plant of the polycondensation batch

The virtual plant of Section S1 is a process-model part plus a process control system outside it. The process-model part adds to the correction-comparison model (Section S2) the W amounts in the gas phase and receiver vessel and the jacket-zone and condenser energy balances. Its fifteen state variables are the nine of Section S2 plus $n_{\mathrm{W}}^{R}, n_{\mathrm{W}}^{V}, n_{\mathrm{I}}, T_{\mathrm{jk},1}, T_{\mathrm{jk},2}, T_{\mathrm{cn}}$; pressure, not a state variable, is computed from the gas-phase amounts. I is the gas-phase non-condensable gas. Control laws and valve characteristics on the process-control-system side pass openings, flows, and temperatures to the process model as inputs.

The equations of the **gas phase and receiver vessel** (*mapping*, *transport*, *material accumulation*) are as follows.

$$\begin{aligned} V_{\mathrm{G}} &= V_{\mathrm{tk}} - V_{\mathrm{L}}, \qquad p = \frac{(n_{\mathrm{W}}^{V} + n_{\mathrm{I}})\, R_{\mathrm{g}} T}{V_{\mathrm{G}}}, \\ \xi_{\mathrm{W}}^{V} &= \frac{n_{\mathrm{W}}^{V}}{n_{\mathrm{W}}^{V} + n_{\mathrm{I}}}, \end{aligned} \tag{S3.1}$$

$$\begin{aligned} J_{\mathrm{vt}} &= \alpha_{\mathrm{v}}\, k_{\mathrm{v}} \bigl(1 - e^{-p/p_{\mathrm{pm}}}\bigr) \frac{p}{R_{\mathrm{g}} T}, \\ J_{\mathrm{vn}} &= k_{\mathrm{vn}}\, \frac{\max(p - p_{\mathrm{vn}},\, 0)}{R_{\mathrm{g}} T}, \end{aligned} \tag{S3.2}$$

$$\begin{aligned} \dot{n}_{\mathrm{W}}^{V} &= J_{\mathrm{ev}} - J_{\mathrm{cd}} - \xi_{\mathrm{W}}^{V} \bigl(J_{\mathrm{vt}} + J_{\mathrm{vn}}\bigr), \\ \dot{n}_{\mathrm{I}} &= J_{\mathrm{lk}} - \bigl(1 - \xi_{\mathrm{W}}^{V}\bigr)\bigl(J_{\mathrm{vt}} + J_{\mathrm{vn}}\bigr), \\ \dot{n}_{\mathrm{W}}^{R} &= J^{\mathrm{ds}} \end{aligned} \tag{S3.3}$$

$V_{\mathrm{tk}}$ is the vessel volume, $R_{\mathrm{g}}$ the gas constant, and $n_{\mathrm{W}}^{R}$ the amount of W in the receiver vessel. The gas phase is at the liquid temperature and initially consists of non-condensable gas at atmospheric pressure. Eqs. (S2.1) and (S2.2) use this $p$. $J_{\mathrm{vt}}$ is the venting through the vacuum valve (opening $\alpha_{\mathrm{v}}$), and $p_{\mathrm{pm}}$ is the pressure that sets how much the pumping speed of the vacuum pump falls at low pressure. $J_{\mathrm{vn}}$ is the flow of the self-acting pressure-relief valve (flow coefficient $k_{\mathrm{vn}}$) that releases the excess over the set pressure $p_{\mathrm{vn}}$, and $J_{\mathrm{lk}}$ is the leakage; venting and pressure relief carry W and non-condensable gas in the proportions of the gas-phase composition. Since the relief valve combines its control law and valve characteristic in one device, the process control system sets its flow from the vessel pressure and passes it to the process model as an input. The distillate $J^{\mathrm{ds}}$ accumulates in the receiver vessel, and the measured cumulative distillate is the amount of W in it.

The **jacket** (*heat transfer*, *energy accumulation*) mixes the heat-source and returning heating medium in a three-way valve to a common supply temperature $T_{\mathrm{sup}}$ and sends

Table S3 Sensitivity of the training targets to the computation of $\dot{T}$: relative RMS error of the targets against the true correction ratio in the identification window (median over the 15 batches), and pooled reduction of the squared residual of the liquid temperature by the learned polynomial (Section S1: 90%). Only the listed setting differs from Section S1 (noise 0.2 K, sampling every 1 min, window 15 min). True heats: targets back-calculated with the true heat of reaction and latent heat, which isolates the error from $\dot{T}$. —: not computed.

| Setting | Targets (way 2) | Targets (true heats) | Reduction |
|---|---|---|---|
| Section S1 | 6.5% (bias −3.4%) | 3.3% | 90.2% |
| Temperature noise 0.05 K | 6.1% | 2.9% | — |
| Temperature noise 0.5 K | 7.6% | 5.0% | 90.3% |
| Temperature noise 1 K | 10.2% | 9.0% | 89.9% |
| Temperature noise 1 K, window 31 min | 8.7% | 7.1% | 90.1% |
| Sampling every 2 min (window 18 min) | 6.8% | 3.4% | — |
| Sampling every 5 min (window 25 min) | 7.8% | 5.4% | 89.5% |
| Sampling every 10 min (window 50 min) | 11.3% (bias −5.6%) | 9.1% | 88.9% |
| Window 7 min | 7.8% | 5.4% | — |
| Window 31 min | 8.2% | 6.5% | — |
| Central difference without smoothing | 21.2% | 20.2% | — |
| Noise-free temperature and viscosity as regression inputs | — | — | 90.2% |

it to the two zones and the cone branch.

$$T_{\mathrm{sup}} = x_{\mathrm{hv}} T_{\mathrm{hs}} + (1 - x_{\mathrm{hv}}) \, \frac{\mathcal{F}_1 T_{\mathrm{jk},1} + \mathcal{F}_2 T_{\mathrm{jk},2} + \mathcal{F}_3 T_{\mathrm{ret},3}}{\mathcal{F}_1 + \mathcal{F}_2 + \mathcal{F}_3},$$

$$T_{\mathrm{ret},3} = \frac{\mathcal{F}_3 T_{\mathrm{sup}} + (UA)_{\mathrm{c3}} \, T}{\mathcal{F}_3 + (UA)_{\mathrm{c3}}}, \tag{S3.4}$$

$$\mathcal{F}_2 = \mathrm{clip}\Big( \frac{(UA)_2 \, (T_2^{\mathrm{tgt}} - T)}{T_{\mathrm{sup}} - T_2^{\mathrm{tgt}}} \Big),$$

$$T_2^{\mathrm{tgt}} = T_{\mathrm{jsv}} - \Delta T_2, \tag{S3.5}$$

$$\begin{aligned} \mathcal{C}_{\mathrm{jk},k} \, \dot{T}_{\mathrm{jk},k} &= \mathcal{F}_k \big( T_{\mathrm{sup}} - T_{\mathrm{jk},k} \big) - Q_k \\ &\quad - (UA)_{\mathrm{ol},k} \big( T_{\mathrm{jk},k} - T_{\mathrm{amb}} \big), \quad k = 1, 2 \end{aligned} \tag{S3.6}$$

$\mathcal{F}_k$ is the heat-capacity flow of the heating medium, $x_{\mathrm{hv}}$ the mixing ratio of the three-way valve, $T_{\mathrm{hs}}$ the heat-source temperature, and $T_{\mathrm{ret},3}$ the temperature of the heating medium returning from the cone branch. $\mathcal{C}_{\mathrm{jk},k}$ is the heat capacity of zone $k$, $(UA)_{\mathrm{ol},k}$ the product of the heat-transfer coefficient and area for heat loss from zone $k$ to the ambient air, and $T_{\mathrm{amb}}$ the ambient temperature. $(UA)_{\mathrm{c3}}$ is the heat-transfer value that, in series with the cone-branch flow, gives $(UA)_{\mathrm{cn}}$, and the heat lost by the heating medium in the cone branch, $\mathcal{F}_3(T_{\mathrm{sup}} - T_{\mathrm{ret},3})$, equals the heat $Q_3$ passed to the liquid (Eq. (S2.11)). The heat $Q_k$ passed to the liquid (Eq. (S2.11)) enters the energy balance in Eq. (S3.6) of zone $k$ with the opposite sign. The zone-2 flow in Eq. (S3.5) is the quasi-static control law of a control valve that holds the zone-2 temperature a fixed margin below the jacket-temperature setpoint $T_{\mathrm{jsv}}$ (clip denotes the upper and lower flow limits); it is set by the process control system and passed to the process model as an input. Here $T_{\mathrm{sup}}$ is the value estimated at the full-open flow, and $(UA)_2$ is the value of the virtual plant. Instead of a measured value, the agitation heat is given by $Q_{\mathrm{ag}} = \mathrm{min_s}\big( b_{\mathrm{ag}} \, \eta_{\mathrm{mt}} \, S^2 \, V_{\mathrm{L}}, \, Q_{\mathrm{ag}}^{\mathrm{max}} \big)$, where $b_{\mathrm{ag}}$ is the agitation-heat coefficient and $Q_{\mathrm{ag}}^{\mathrm{max}}$ its upper limit.

The energy balance of the **condenser** (*energy accumulation*) is as follows.

$$\mathcal{C}_{\mathrm{cn}} \, \dot{T}_{\mathrm{cn}} = J_{\mathrm{cd}} \big( \Delta H_{\mathrm{W}} + \mathcal{C}_{\mathrm{W}}^{L} (T - T_{\mathrm{rf}}) \big) - (UA)_{\mathrm{cw}} \big( T_{\mathrm{cn}} - T_{\mathrm{cw}} \big) \tag{S3.7}$$

$T_{\mathrm{cn}}$ is the condenser temperature, $\mathcal{C}_{\mathrm{cn}}$ its heat capacity, $(UA)_{\mathrm{cw}}$ the product of the heat-transfer coefficient and area to the cooling water (temperature $T_{\mathrm{cw}}$), and $\mathcal{C}_{\mathrm{W}}^{L}$ the molar heat capacity of liquid W. The condenser temperature does not feed back into any other equation. Modes are switched by the event indicators of Eq. (S2.18), as in the correction-comparison model.

Every 1-min control period, the **process control system**, outside the process model, sets the jacket-temperature setpoint $T_{\mathrm{jsv}}$ and the three-way and vacuum valve openings from measured liquid temperature, heating-medium supply temperature, and vessel pressure. Liquid-temperature control is cascaded: the outer controller sets the jacket-temperature setpoint from the liquid-temperature error, and the inner one the three-way-valve opening that brings the supply temperature to it. The three-way-valve opening is given a first-order lag and converted by the valve characteristic to the mixing ratio $x_{\mathrm{hv}}$; the vacuum-valve opening, set from the vessel-pressure error and clipped to between zero and one, is $\alpha_{\mathrm{v}}$. The recipe gives the liquid-temperature setpoint as multi-stage ramps and holds, the pressure setpoint as a stepwise reduction from a set time, and the agitator speed as a low-to-high step. The operating step switches from heating to reaction when the liquid temperature reaches the final target temperature and from reaction to devolatilization at a recipe time. The upper reflux return-flow limit $\bar{J}^{\mathrm{rf}}(t)$ is a time-specified trajectory shared by the correction-comparison model and the virtual plant.

# S4 Equations of the exothermic gas–bubble–liquid semi-batch oxidation model

All equations of the model of Section 5.3 of the main paper are given by role. The species are A (substrate), O (oxidant), P (product), and B (by-product), and the subscript $i$ runs over these four. L denotes the liquid, V the headspace, and jk the jacket. Bubble terms appear only in the feed step.

$$\dot{n}_i^L = R_i + J_i^L, \qquad \dot{n}_i^V = J_i^V, \tag{S4.1}$$

$$\mathcal{C}_{\mathrm{L}}\,\dot{T}_{\mathrm{L}} = q_{\mathrm{r}} + q_{\mathrm{st}} + q_{\mathrm{tr}}^L - Q_{\mathrm{jk}} - Q_{\mathrm{LV}} - Q_{\mathrm{ls}}, \tag{S4.2}$$

$$\begin{aligned}
&\mathcal{C}_{\mathrm{V}}\,\dot{T}_{\mathrm{V}} = Q_{\mathrm{LV}} + q_{\mathrm{tr}}^V - Q_{\mathrm{Vw}}, \\
&\mathcal{C}_{\mathrm{jk}}\,\dot{T}_{\mathrm{jk}} = \dot{m}_{\mathrm{jk}} c_{p,\mathrm{jk}}\bigl(T_{\mathrm{jk,in}} - T_{\mathrm{jk}}\bigr) + Q_{\mathrm{jk}}
\end{aligned} \tag{S4.3}$$

$\mathcal{C}_{\mathrm{L}}$, $\mathcal{C}_{\mathrm{V}}$, and $\mathcal{C}_{\mathrm{jk}}$ are the heat capacities of the liquid, the headspace, and the jacket, and the inlet temperature $T_{\mathrm{jk,in}}$ of the heat-transfer medium is an input.

*Conversion* gives the rates of the two lumped reactions $\mathrm{A} + \nu_{\mathrm{OP}}\mathrm{O} \to \mathrm{P}$ and $\mathrm{A} + \nu_{\mathrm{OB}}\mathrm{O} \to \nu_{\mathrm{B}}\mathrm{B}$, the reaction source terms, and the heats of reaction.

$$\begin{aligned}
&r_{\mathrm{P}} = k_{\mathrm{P}}(T_{\mathrm{L}})\,c_{\mathrm{A}}c_{\mathrm{O}}, \qquad r_{\mathrm{B}} = k_{\mathrm{B}}(T_{\mathrm{L}})\,c_{\mathrm{A}}c_{\mathrm{O}}, \\
&k_j(T) = k_{j,\mathrm{ref}}\exp\bigl(\gamma_j(1 - T_{\mathrm{ref}}/T)\bigr),
\end{aligned} \tag{S4.4}$$

$$\begin{aligned}
&R_{\mathrm{A}} = -V_{\mathrm{L}}(r_{\mathrm{P}} + r_{\mathrm{B}}), \\
&R_{\mathrm{O}} = -V_{\mathrm{L}}(\nu_{\mathrm{OP}}r_{\mathrm{P}} + \nu_{\mathrm{OB}}r_{\mathrm{B}}), \\
&R_{\mathrm{P}} = V_{\mathrm{L}}r_{\mathrm{P}}, \quad R_{\mathrm{B}} = V_{\mathrm{L}}\nu_{\mathrm{B}}r_{\mathrm{B}}, \\
&q_{\mathrm{r}} = V_{\mathrm{L}}\bigl(\Delta H_{\mathrm{P}}r_{\mathrm{P}} + \Delta H_{\mathrm{B}}r_{\mathrm{B}}\bigr)
\end{aligned} \tag{S4.5}$$

$R_i$ is the reaction source term in Eq. (S4.1) (the net production rate of component $i$ by reaction), and the heats of reaction $\Delta H_j$ are positive for exothermic reactions. *Characterization* is empty.

*Transport* gives the absorption from bubbles ((E14) of the main paper), the transport across the free surface, venting, the net flow across each boundary, and the accompanying enthalpy flows.

$$\begin{aligned}
&J_i^{\mathrm{s}} = k_L a_{\mathrm{s},i}\,V_{\mathrm{L}}\bigl(c_i^* - c_i\bigr), \\
&F_{\mathrm{ex}} = c_{\mathrm{v}}\,s\,\ln\bigl(1 + \exp((p - p_{\mathrm{d}})/s)\bigr),
\end{aligned} \tag{S4.6}$$

$$\begin{aligned}
&J_i^L = J_i^{\mathrm{s}} + \sum_{k=1}^{N} J_{k,i}, \\
&J_i^V = F_{N,i}^{\mathrm{b}} - J_i^{\mathrm{s}} - \xi_i^V F_{\mathrm{ex}},
\end{aligned} \tag{S4.7}$$

$$\begin{aligned}
&q_{\mathrm{tr}}^L = F_{\mathrm{feed}}\,c_{p,\mathrm{G}}\bigl(T_{\mathrm{feed}} - T_{\mathrm{L}}\bigr) + \sum_i J_i^L\bigl(-\Delta H_{\mathrm{sol},i}\bigr), \\
&q_{\mathrm{tr}}^V = F_N^{\mathrm{b}}\,c_{p,\mathrm{G}}\bigl(T_{\mathrm{L}} - T_{\mathrm{V}}\bigr)
\end{aligned} \tag{S4.8}$$

$F_{\mathrm{ex}}$ is the vent-valve flow (the flow above the back pressure $p_{\mathrm{d}}$, smoothed over a width $s$), and $F_{\mathrm{feed}}$ is the oxidant sparging flow rate (an input). The factor on $k_L a_i$ in (E14) of the main paper, which represents the stirring speed and equals 1 at the set-point stirring speed, is also an input. The seven absorption formulations are the $N$-cell model (E14) of the main paper with $N = 1, 2, 3, 5, 10, 20$ (here $N$ compartments; 1 compartment for $N = 1$) and complete absorption. One compartment treats all bubbles in the liquid as one well-mixed gas, underestimating absorption; larger $N$ approaches real bubbles, which are diluted continuously with height. Complete absorption replaces (E14) of the main paper by setting the oxidant absorption to $F_{\mathrm{feed}}$ and the other absorptions and the bubble-outlet flow to zero; it has no unknowns but cannot represent oxidant escaping from bubbles to the headspace.

*Heat transfer* gives the heat flows from the jacket, between the liquid and the gas, through the headspace wall, and to the surroundings, and the agitation heat, but not the heat-supply limit (I7).

$$\begin{aligned}
&Q_{\mathrm{jk}} = UA_{\mathrm{jk}}\,a_{\mathrm{w}}\bigl(T_{\mathrm{L}} - T_{\mathrm{jk}}\bigr), & Q_{\mathrm{LV}} = UA_{\mathrm{LV}}\bigl(T_{\mathrm{L}} - T_{\mathrm{V}}\bigr), \\
&Q_{\mathrm{Vw}} = UA_{\mathrm{Vw}}\bigl(T_{\mathrm{V}} - T_{\mathrm{amb}}\bigr), & Q_{\mathrm{ls}} = UA_{\mathrm{ls}}\bigl(T_{\mathrm{L}} - T_{\mathrm{amb}}\bigr)
\end{aligned} \tag{S4.9}$$

The agitation heat $q_{\mathrm{st}}$ is taken to be constant.

*Mapping* gives the volumes, the pressure, the concentrations, the bubble pressure, and the wetted-area ratio, and the Henry coefficients and the equilibrium concentrations at the free surface.

$$\begin{aligned}
&V_{\mathrm{L}} = V_{\mathrm{L0}}\bigl(1 + b_V(T_{\mathrm{L}} - T_V)\bigr), \\
&V_{\mathrm{G}} = V_{\mathrm{tk}} - V_{\mathrm{L}}, \quad p = \frac{Z_{\mathrm{g}}\,n^V R_{\mathrm{g}} T_{\mathrm{V}}}{V_{\mathrm{G}}}, \\
&\xi_i^V = \frac{n_i^V}{n^V}, \quad c_i = \frac{n_i^L}{V_{\mathrm{L}}},
\end{aligned} \tag{S4.10}$$

$$\begin{aligned}
&p_{\mathrm{b}} = p + \Delta p_{\mathrm{h}}, \qquad a_{\mathrm{w}} = V_{\mathrm{L}}/V_{\mathrm{L0}}, \\
&K_i(T_{\mathrm{L}}) = K_{i,\mathrm{ref}}\exp\bigl(\gamma_{\mathrm{v},i}(T_{\mathrm{ref}}/T_{\mathrm{L}} - 1)\bigr), \\
&c_i^* = \frac{\xi_i^V p}{K_i}
\end{aligned} \tag{S4.11}$$

$n^V = \sum_i n_i^V$ is the total amount in the headspace, $Z_{\mathrm{g}}$ the compressibility factor, and $\Delta p_{\mathrm{h}}$ the hydrostatic head down to the middle of the liquid depth.

The admissible region of the feed step requires positive component amounts and headspace volume, nonnegative bubble flows, and a liquid below its boiling point.

$$e_{\mathrm{b}} = \sum_i \frac{K_i\,c_i}{p_{\mathrm{b}}} < 1 \tag{S4.12}$$

$e_{\mathrm{b}}$ (boiling-point indicator) is the sum of liquid-component equilibrium partial pressures over the bubble pressure; its maximum on the trajectories was 0.983 over all formulations and operations. The measurements are liquid, headspace, and jacket temperatures, pressure, and headspace composition. The operating step switches from heating to feed when the liquid temperature reaches the

start temperature, and from feed to post-reaction when the headspace oxidant mole fraction reaches a threshold (or at the feed-time limit). Since the three steps share one set of state variables (bubbles hold no conserved quantity), the transition map is the identity, and algebraic variables are recomputed in the new step. Table S4 gives the parameter values used in the computations (altered values that keep only the orders of magnitude).

## S4.1 Formulations of the absorption equation and the feed stop

The seven absorption formulations defined after the *transport* equations above ($N$ compartments and complete absorption) were compared in the standard operation and with the volumetric mass-transfer coefficient at 0.03 times standard (rate-limited). Their feed-stop times, substrate conversions at the stop, and absorption ratios are in Table S5; the conversion and stop time against the coefficient are in Fig. S4. In the rate-limited operation, a compartment formulation loses conversion sharply below a threshold coefficient, which is larger for fewer compartments.

## S4.2 Solving in the order of the BLT decomposition versus solving all at once

The same equations of the seven formulations defined in S4 were solved in two ways. The role-ordered solution (Seq.) solves the algebraic equations in the role order fixed by the SbC allocation, solving the implicit system of the bubble cells cell by cell from the bottom by the damped Newton method. The simultaneous solution (Simul.) gathers all algebraic variables into one system and solves it by the damped Newton method, using neither role order nor cell order. Both took the previous-time solution as the estimate, the same integrator and tolerances, and initial states given by holdups only, over 39 runs covering the two operations and the coefficient scan. The algebraic variables, failed runs, and CPU times of the two solutions are in Table S6. The role-ordered solution solved all 39 runs to the end with unchanged settings. The simultaneous solution failed on the algebraic equations at the start of the feed step in five fast-absorption runs of 5, 10, and 20 compartments, even with consistent initialization. Hence the difference in Table S6 is the effect of solving in the order of the BLT decomposition (role order and cell order).

## S4.3 Uniqueness and nonsingularity of the solution of the cell equations

We write the system of cell $k$ of (E14) of the main paper with the inlet component flows $b_i = F^{\mathrm{b}}_{k-1,i}$, the outlet component flows $f_i = F^{\mathrm{b}}_{k,i}$, and $F = \sum_i f_i$. With $\alpha_i = k_L a_i\,(V_{\mathrm{L}}/N)/F^{\gamma}_{\mathrm{ref}}$, $\beta_i = \alpha_i\,p_{\mathrm{b}}/K_i$, and $a_i = \alpha_i c_i$, the system becomes $f_i\bigl(1 + \beta_i F^{\gamma-1}\bigr) = b_i + a_i F^{\gamma}$. Hence, once $F > 0$ is fixed,

$$
\begin{gathered}
f_i = \frac{b_i + a_i F^{\gamma}}{1 + \beta_i F^{\gamma-1}} \ (\geq 0), \\
\sum_i q_i(F) = 1, \quad q_i(F) = \frac{b_i F^{-\gamma} + a_i}{F^{1-\gamma} + \beta_i}
\end{gathered}
\tag{S4.13}
$$

and $F$ is a root of the second equation. If $0 \leq \gamma \leq 1$, the numerator of each $q_i$ does not increase in $F$ and its denominator increases, and therefore $q_i$ decreases strictly for every component with $b_i > 0$. Since $\sum_i q_i \to \infty$ as $F \to 0$ and $\sum_i q_i \to 0$ as $F \to \infty$, there is exactly one root at every point with $p_{\mathrm{b}}, K_i, V_{\mathrm{L}} > 0$, $c_i, k_L a_i \geq 0$, and $\sum_i b_i > 0$, and the cell has a unique solution. The Jacobian of the system has the form $-D + u\,\mathbf{1}^{\top}$ ($d_i = 1 + \beta_i F^{\gamma-1}$, $u_i = (1-\gamma)\beta_i f_i F^{\gamma-2} + \gamma a_i F^{\gamma-1}$), and therefore by the matrix determinant lemma it is nonsingular whenever $\sum_i u_i/d_i \neq 1$. Differentiating the first equation of Eq. (S4.13) with respect to $F$ gives $\sum_i u_i/d_i - 1 = \mathrm{d}(\sum_i f_i - F)/\mathrm{d}F = F\,\mathrm{d}(\sum_i q_i)/\mathrm{d}F$, which is negative at the root; hence the Jacobian is nonsingular. In this example $\gamma$ is 0.7, and the formulations with 1 to 20 compartments all stack cells of this system, and therefore this holds for all six of them. A cell whose inlet flow is at most $10^{-12}$ times the sparging flow has its outlet set equal to its inlet (Jacobian $-\mathbb{1}$); up to $2 \times 10^{-12}$ times, the volumetric mass-transfer coefficient is multiplied by a weight rising $C^1$ from 0 to 1, and therefore the cell equations are $C^1$ in the inlet, and the uniqueness and nonsingularity above still hold.

This result was confirmed numerically from 0.9 times the minimum to 1.1 times the maximum of the volumetric mass-transfer coefficient factor and of the quantities received by *transport* in the 39 computations of Section 5.3 of the main paper (sparging flow, liquid volume, bubble pressure, liquid concentrations, Henry coefficients). At 10,000 Latin-hypercube points of this range inside the admissible region of the feed step (Eq. (S4.12)) and 1,599 points on the 39 trajectories, the cell systems were solved cell by cell and the smallest singular value of their Jacobian (after equilibration) computed; at the first 500 points, Newton's method was also run per cell from 20 starting points. All six formulations were solved at all points, with minimum smallest singular values of $1.1 \times 10^{-3}$ for one compartment and $1.7 \times 10^{-3}$ to $3.9 \times 10^{-3}$ for the others, and all multi-start Newton runs converged to the same solution.

# S5 Forms of the additive term on the balance equations in batch distillation

In the comparison of Section 5.2 of the main paper, an additive correction to the stage component balances was

Table S4 Parameters of the oxidation model used in the computations (altered values that keep only the orders of magnitude of a real process; species A, O, P, B).

| Item | Value |
| --- | --- |
| *Conversion* | |
| Rate constants at $T_{\mathrm{ref}} = 300$ K | $k_{\mathrm{P,ref}} = 8.0 \times 10^{-5}$, $k_{\mathrm{B,ref}} = 4.0 \times 10^{-6}$ $\mathrm{m^3/(mol\,s)}$ |
| Activation energies, $\gamma_j = E_j/(R_{\mathrm{g}} T_{\mathrm{ref}})$ | $E_{\mathrm{P}} = 60$, $E_{\mathrm{B}} = 90$ kJ/mol |
| Stoichiometric coefficients | $\nu_{\mathrm{OP}} = 0.5$, $\nu_{\mathrm{OB}} = 1.5$, $\nu_{\mathrm{B}} = 2.0$ |
| Heats of reaction (exothermic positive) | $\Delta H_{\mathrm{P}} = 200$, $\Delta H_{\mathrm{B}} = 600$ kJ/mol |
| *Transport* | |
| Bubble volumetric mass-transfer coefficients at $F_{\mathrm{ref}}$ | $k_L a_i = 0.08\, r_i^{1/2}$ $\mathrm{s^{-1}}$ with $r_i = 0.8$, 1.0, 0.7, 0.9 for A, O, P, B; $F_{\mathrm{ref}} = 0.03$ mol/s, $\gamma = 0.7$ |
| Free-surface volumetric mass-transfer coefficients | $k_L a_{\mathrm{s},i} = 5.0 \times 10^{-4}\, r_i^{1/2}$ $\mathrm{s^{-1}}$ |
| Dissolved bubbles | absorption and correction of a cell set to zero below $10^{-12}$ of the sparging flow ($C^1$ switch between 1 and $2 \times 10^{-12}$) |
| Vent valve | $c_{\mathrm{v}} = 4.0 \times 10^{-6}$ mol/(s Pa), $s = 1.0 \times 10^3$ Pa, $p_{\mathrm{d}} = 3.5 \times 10^5$ Pa |
| Gas heat capacity | $c_{p,\mathrm{G}} = 30$ J/(mol K) |
| *Heat transfer* | |
| Heat-transfer coefficients | $UA_{\mathrm{jk}} = 1500$, $UA_{\mathrm{LV}} = 100$, $UA_{\mathrm{Vw}} = 30$, $UA_{\mathrm{ls}} = 50$ W/K |
| Agitation heat | $q_{\mathrm{st}} = 300$ W |
| Jacket | $\dot{m}_{\mathrm{jk}} c_{p,\mathrm{jk}} = 2500$ W/K, $\mathcal{C}_{\mathrm{jk}} = 2.0 \times 10^5$ J/K |
| *Mapping and heat capacities* | |
| Henry coefficients at $T_{\mathrm{ref}}$ | $K_{i,\mathrm{ref}} = 120$, 1000, 100, 300 $\mathrm{Pa\,m^3/mol}$ for A, O, P, B |
| Heats of solution, $\gamma_{\mathrm{v},i} = \Delta H_{\mathrm{sol},i}/(R_{\mathrm{g}} T_{\mathrm{ref}})$ | $\Delta H_{\mathrm{sol},i} = -10$, $-8$, $-10$, $-6$ kJ/mol for A, O, P, B |
| Liquid volume | $V_{\mathrm{L0}} = 0.60$ $\mathrm{m^3}$ at 285 K, $b_V = 1.0 \times 10^{-3}$ $\mathrm{K^{-1}}$ |
| Vessel | $V_{\mathrm{tk}} = 1.00$ $\mathrm{m^3}$; cross-section 0.80 $\mathrm{m^2}$, $\Delta p_{\mathrm{h}} = \rho_{\mathrm{L}} g V_{\mathrm{L}}/(2 \times 0.80\ \mathrm{m^2})$ |
| Liquid | $\rho_{\mathrm{L}} = 1500$ $\mathrm{kg/m^3}$, $c_{p,\mathrm{L}} = 1000$ J/(kg K), $\mathcal{C}_{\mathrm{L}} = \rho_{\mathrm{L}} c_{p,\mathrm{L}} V_{\mathrm{L}}$ |
| Headspace | $\mathcal{C}_{\mathrm{V}} = c_{p,\mathrm{G}} n^V + 2.0 \times 10^4$ J/K (wall lumped with the gas); $Z_{\mathrm{g}} = 1$, $R_{\mathrm{g}} = 8.314$ J/(mol K) |
| *Operation* | |
| Initial state | 1000 mol of A in the liquid, no O, P, B; headspace A vapor in equilibrium with the liquid; $T_{\mathrm{L}} = T_{\mathrm{V}} = T_{\mathrm{jk}} = 285$ K |
| Heat-up | $T_{\mathrm{jk,in}} = 315$ K, no sparging; to the feed step at $T_{\mathrm{L}} = 300$ K |
| Feed | $F_{\mathrm{feed}} = 0.03$ mol/s of pure O at $T_{\mathrm{feed}} = 293$ K, $T_{\mathrm{jk,in}} = 292$ K; to post-reaction at $\xi_{\mathrm{O}}^V = 0.01$ or after 6 h |
| Post-reaction | $T_{\mathrm{jk,in}} = 292$ K, no sparging, 1 h |
| Surroundings | $T_{\mathrm{amb}} = 293$ K |

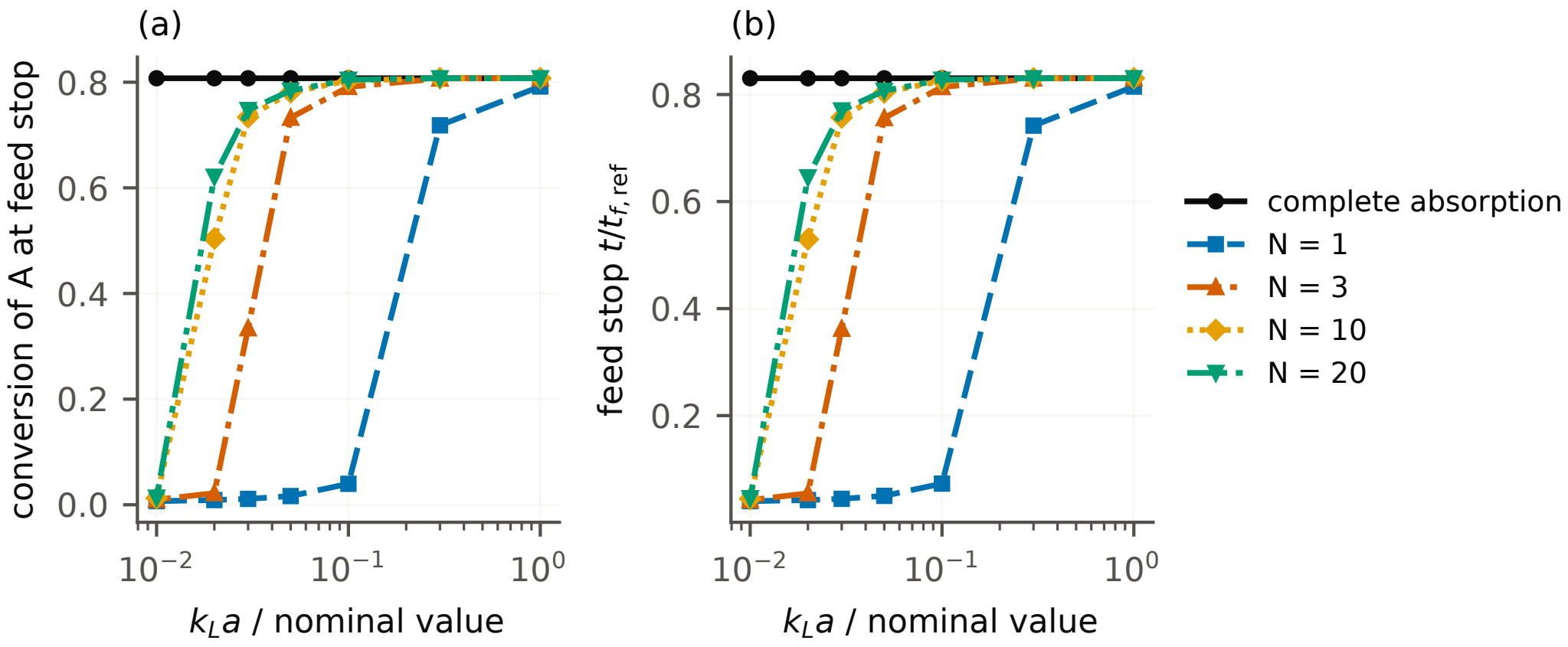


Fig. S4 Effect of the volumetric mass-transfer coefficient of the bubbles (normalized by its nominal value) for five absorption formulations: (a) substrate conversion at the feed stop; (b) feed-stop time, normalized as in Table S5.

Table S5 Feed-stop time (Stop), substrate conversion at the stop (Conv.), and absorption ratio (Abs.) per absorption formulation in the standard and rate-limited operations (dimensionless). Time is normalized by the end time of the one-compartment formulation in the standard operation; the absorption ratio is the oxidant absorbed over the oxidant fed, averaged over the feed step. The 40-compartment row (rate-limited operation only) tests the convergence in the number of compartments.

| | Standard | | | Rate-limited | | |
|---|---|---|---|---|---|---|
| Formulation | Stop | Conv. | Abs. | Stop | Conv. | Abs. |
| Complete absorption | 0.830 | 0.808 | 1.000 | 0.830 | 0.808 | 1.000 |
| 1 compartment | 0.815 | 0.792 | 0.999 | 0.045 | 0.011 | 0.904 |
| 2 compartments | 0.830 | 0.807 | 1.000 | 0.061 | 0.028 | 0.968 |
| 3 compartments | 0.830 | 0.808 | 1.000 | 0.362 | 0.334 | 0.985 |
| 5 compartments | 0.830 | 0.808 | 1.000 | 0.700 | 0.676 | 0.992 |
| 10 compartments | 0.830 | 0.808 | 1.000 | 0.757 | 0.734 | 0.996 |
| 20 compartments | 0.830 | 0.808 | 1.000 | 0.770 | 0.747 | 0.997 |
| 40 compartments | — | — | — | 0.775 | 0.752 | 0.997 |

Table S6 Per absorption formulation: algebraic variables in the feed step, failed runs, and CPU time of one standard batch (median of three) for the role-ordered (Seq.) and simultaneous (Simul.) solutions; —: failed. The denominator is the number of runs: seven for the five formulations of Fig. S4 (two operations and the scan of $k_L a$), two operations for the others. Failures count runs started from the holdups only; the Simul. CPU time includes a consistent initialization at each step, which left the failures unchanged.

| | | Failed runs | | CPU time [s] | |
|---|---|---|---|---|---|
| Formulation | Variables | Seq. | Simul. | Seq. | Simul. |
| Complete absorption | 45 | 0/7 | 0/7 | 1.5 | 8.5 |
| 1 compartment | 49 | 0/7 | 0/7 | 3.3 | 36.5 |
| 2 compartments | 53 | 0/2 | 0/2 | 4.9 | 60.5 |
| 3 compartments | 57 | 0/7 | 0/7 | 7.5 | 68.9 |
| 5 compartments | 65 | 0/2 | 1/2 | 10.6 | — |
| 10 compartments | 85 | 0/7 | 2/7 | 14.0 | — |
| 20 compartments | 125 | 0/7 | 2/7 | 17.5 | — |
| Total | | 0/39 | 5/39 | | |

fitted in seven forms. The term added to the balance of component $i$ on stage $j$ ($j = 1, \ldots, N$) is $\delta_{j,i} = \omega_j \, J \, s_{j,i}$, with $s_{j,i}$ in one of two directions:

Vapor–liquid : $s_{j,i} = \xi^V_{j,i} - \xi^L_{j,i}$ (the direction of (B) in the main paper).

Vapor–vapor : $s_{j,i} = \xi^V_{j,i} - \xi^V_{b(j),i}$ (vapor leaving the stage minus vapor entering from the compartment below; it shifts the composition like a stage-efficiency deficit).

The coefficient $\omega_j$ is common to all stages, quadratic in stage number (three coefficients), or per stage (20). Every form sums to zero over the components, and therefore it keeps the stage holdups but not the total amount of each component. The coefficients minimize $\mathcal{J}$ of (E19) of the main paper, by Brent's method on the search interval of Table 7 of the main paper for one coefficient and by least squares with a finite-difference Jacobian for several. As in the main paper, the measurements are noise-free distillate compositions at reflux ratio 4; ratios 2 and 8 are evaluated without refitting.

The fit of the seven forms and the drift of the total amount of each component are in Table S7. The fitted coefficients of (A), (C), and (B) of the main paper are $\lambda = 0.487$, $\kappa = 0.882$, and $\omega = 1.13 \times 10^{-3}$. Only the per-stage vapor–vapor form reached the $\mathcal{J}$ of (A), 0.0046; it shifted the total amounts by up to 59% and, at reflux ratios 2 and 8, fitted worse than the uncorrected reference model. In the other forms, the lower $\mathcal{J}$, the larger the drift in general: 1.4–1.7% for $\mathcal{J}$ of 0.025–0.027 and 8–24% for 0.009–0.011. Hence an additive correction on the balances shifts the total component amounts more as coefficients are added to improve the fit, and at a fit comparable to (A) it broke the predictions at the other reflux ratios.

For (A), (B), and (C) of the main paper, Fig. S5 shows the distillate error and total-amount drift over time and the fit at reflux ratios not used in training. The coefficients were also refitted to noisy measurements (standard deviations 0.005 and 0.02) and to measurements thinned to every 0.2 h (Table 7 of the main paper). The total-amount drift stayed at the rounding-error level throughout for (A) and (C), but for (B) exceeded it by orders of magnitude from the start and grew with time. (A) and (C) fitted better than the reference model and (B) even at reflux ratios 2 and 8 without refitting, and refitting to noisy or thinned measurements changed neither this order nor their conservation of the total amounts.

Table S7 Additive terms on the stage balances: fit $\mathcal{J}$ at the fitted reflux ratio 4 and at reflux ratios 2 and 8 without refitting, and maximum relative drift of the total amounts at reflux ratio 4 (stage holdups are conserved to round-off by all forms). Rows (A), (C), the reference model, and the first and last additive rows are those of Table 9 of the main text.

| Correction | Direction | Coefficients | $\mathcal{J}$ (reflux ratio 4) | 2 | 8 | Drift |
|---|---|---|---|---|---|---|
| Reference model | — | 0 | 0.0275 | 0.0115 | 0.0292 | rounding |
| (A) stage-efficiency correction ratio | — | 1 | 0.0046 | 0.0027 | 0.0063 | rounding |
| (C) exchange between stages | — | 1 | 0.0045 | 0.0017 | 0.0051 | rounding |
| (B) | vapor–liquid | 1 | 0.0266 | 0.0109 | 0.0248 | 1.7% |
| | vapor–liquid | quadratic, 3 | 0.0109 | 0.0132 | 0.0290 | 24% |
| | vapor–liquid | per stage, 20[a] | 0.0246 | 0.0104 | 0.0224 | 1.6% |
| | vapor–liquid | per stage, 20[b] | 0.0086 | 0.0264 | 0.0304 | 7.6% |
| | vapor–vapor | 1 | 0.0269 | 0.0111 | 0.0249 | 1.4% |
| | vapor–vapor | quadratic, 3 | 0.0104 | 0.0106 | 0.0450 | 18% |
| (B′) | vapor–vapor | per stage, 20 | 0.0039 | 0.0952 | 0.2559 | 59% |

[a] Coefficients restricted to the interval $[-3, 5] \times 10^{-3}$ of (B) in the main paper (19 of the 20 at an end of the interval). [b] Interval widened to $[-0.1, 0.1]$ (stopped after 40 evaluations).

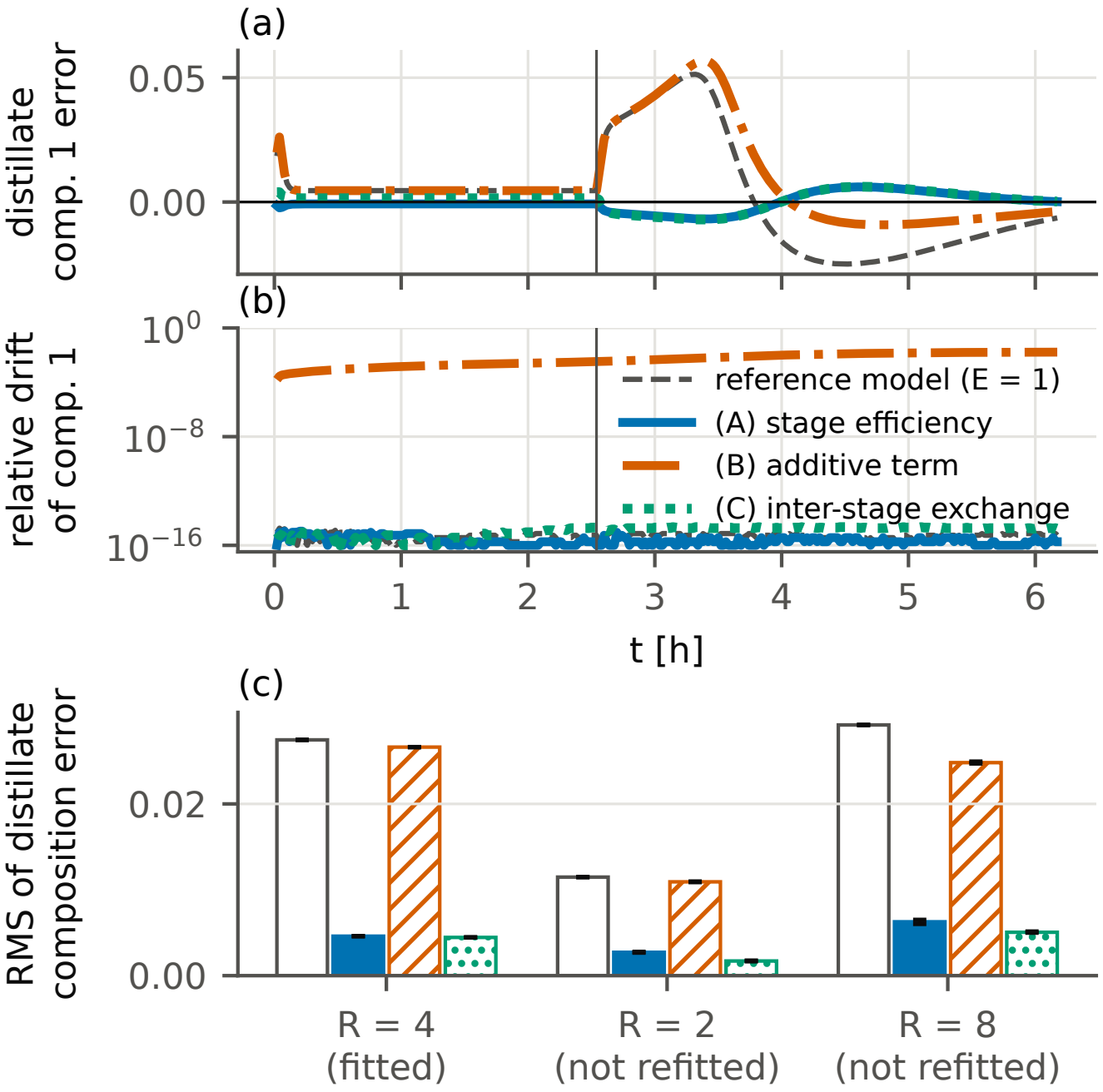


Fig. S5 Comparison of the placements of the correction: (a) distillate composition error of component 1; (b) drift of the total amount of component 1 (the lower end is the round-off level); (c) RMS error at the fitted reflux ratio and at two other reflux ratios without refitting (error bars: coefficients refitted to noisy data, 5–95%).

# S6 Tie margin and situations absent from training in the comparison of equilibria in batch distillation

The tie margin of 0.005 in Section 5.4 of the main paper comes from the product switching time. The product is switched when the distillate mole fraction of component 1 falls below 0.70. At reflux ratio 2, where this fraction falls most slowly and the shift is therefore largest, a composition error of 0.005 shifts the switching time by one measurement interval of 0.02 h.

In the comparison of Section 5.4 of the main paper in situations absent from the training batches, two quantities were counted besides the distillate-composition error. On both sides, the root of the bubble-point equation was unique over the whole composition simplex at both 101.3 kPa and 60 kPa. Over the whole simplex, the error of the bubble-point vapor composition from the data-generating Wilson equation was 0.030 for the SbC side and 0.006 for the side with a learned correction on the equilibrium ratio at 101.3 kPa, and 0.030 and 0.061 at 60 kPa.

# S7 Verification that Table 3 of the main paper is an SbC interface table

This section verifies that Table 3 of the main paper satisfies (C1)–(C3) of Definition 3, from cells of Table 4 and the providing-to-requiring column of Table 3.

(C1) follows because, in Table 4, no interface marked a is in the *equilibrium*-group column. (C2) follows from the directions of I3, I5, and I7, the a interfaces from the *rate* group to the *rate* group in Table 4. In the providing-to-requiring column of Table 3, these run from *conversion* to

*heat transfer*, from *characterization* to *heat transfer* and *transport*, and from *heat transfer* to *transport*: no cycle. I4 in the same cell is s, and therefore it does not concern (C2). (C3) follows because, among the s interfaces of Table 4, those *conversion* provides (I4, I5, I6) go in Table 3 to *characterization*, *energy accumulation*, and *material accumulation*, respectively ($R_0$ is *conversion*).

# S8 Allocating equations to roles

Rewriting an existing model as an SbC model requires deciding each equation's role by the following two-stage procedure. The first stage looks up the allocation target by matching the quantity an equation represents to the role responsibilities stated in Section 3.1 of the main paper (e.g., *transport*: material fluxes across boundaries). It is called **allocation by responsibility**. The second stage is a test for borderline cases in which allocation by responsibility alone does not settle the allocation target at a glance; it is called the **allocation test** and is shown in Table S8. The allocation test consists of three questions: what flows, across which boundary, and what an equation with nothing flowing determines.

Table S8 Allocation test: what flows, across which boundary, and what a non-flowing equation gives.

| Test | Role |
| --- | --- |
| Amount crosses a boundary, with the enthalpy it carries | *transport* |
| Energy crosses a boundary without a flow of material (heat transfer, heat loss, agitation heat) | *heat transfer* |
| Amount is produced or consumed chemically within a compartment | *conversion* |
| Energy is released or absorbed chemically within a compartment (heat of reaction) | *conversion* |
| Nothing flows; gives the state of a compartment from its holdups (intensive quantities, geometry, phase equilibria) | *equilibrium* group (*mapping*) |
| Nothing flows; gives a transport property or the change of a distribution or history | *characterization* |

Allocation by responsibility alone easily leaves the target of agitation heat, weir overflow, venting, and reaction in doubt. The allocation test puts agitation heat in *heat transfer*: non-chemical energy crosses from the equipment side (agitator shaft) to the fluid. Weir overflow (stage $j$ to $j-1$) and venting (to outside; valve opening $u$) go to *transport*: an amount crosses a boundary, even without phase change. Reaction, a chemical source within a compartment with no amount crossing a boundary, goes to *conversion*. Table 2 of the main paper gives Example 1's equations so allocated.

# S9 Jacobian of the algebraic equations of Example 1 and its BLT decomposition

The property of Section 3.2.2 of the main paper is verified here on the total-reflux mode of Example 1. The role order, *mapping*, *conversion*, *characterization*, *heat transfer*, *transport*, follows from (C1) and (C2) as in Section 3.2.2.

**Verification on Example 1** Equations (E1)–(E6) are those of the main paper; the allocation follows the example in Section 3.1. With the algebraic equations in residual form, the algebraic variables among the arguments of each, with their roles, are as follows. State variables (component amounts, jacket temperature) and inputs (heat input $q_{\mathrm{jk}}$, distillate fraction $\varphi$, pressure $p$) are not algebraic variables and do not appear. An algebraic variable of another role in an algebraic equation makes its row and column a structural nonzero, that is, a dependency through an algebraic equation.

- (E1) (*mapping*): the residuals $\xi_i^L - n_i^L/\sum_j n_j^L$ and $\xi_{\mathrm{dr},i} - n_{\mathrm{dr},i}/\sum_j n_{\mathrm{dr},j}$ have only $\xi^L$ and $\xi_{\mathrm{dr}}$ (*mapping*) as algebraic variables; no dependency.
- (E2) (*mapping*): the residual $\sum_i K_i\,\xi_i^L - 1$ has $K$ and $\xi^L$ (both *mapping*); no dependency.
- The $K$ equation of (E3) (*mapping*): the residual $K_i - p_i^{\mathrm{sat}}(T)/p$ has $K$ and $T$ (both *mapping*); no dependency.
- The $\xi^{V*}$ equation of (E3) (*mapping*): the residual $\xi_i^{V*} - K_i\,\xi_i^L$ has $\xi^{V*}$, $K$, and $\xi^L$ (all *mapping*); no dependency.
- (E4) (*heat transfer*): the residual $Q - UA_{\mathrm{jk}}(T_{\mathrm{jk}} - T)$ has $Q$ (*heat transfer*) and $T$ (*mapping*). The column of $T$ is a mapping-to-heat-transfer dependency (I1).
- (E5) (*transport*): the residual $J - Q/\Lambda$ ($\Lambda := \sum_i \xi_i^{V*}\Delta H_i$) has $J$ (*transport*), $Q$ (*heat transfer*), and $\xi^{V*}$ (*mapping*). The columns of $Q$ and $\xi^{V*}$ are heat-transfer-to-transport (I7) and mapping-to-transport (I2) dependencies.
- (E6) (*transport*): besides the algebraic variables of *transport*, the residuals $J_i^V - J\,\xi_i^{V*}$, $J_i^{\mathrm{rf}} - (1-\varphi_m)J\,\xi_{\mathrm{dr},i}$, and $J_i^{\mathrm{ds}} - \varphi_m J\,\xi_{\mathrm{dr},i}$ have $\xi^{V*}$ and $\xi_{\mathrm{dr}}$ (both *mapping*): mapping-to-transport dependencies (I2, I1).

Each dependency has its providing role in a set before the requiring role's and lies in $\mathcal{P}_g$ of Table 3. Differentiation gives $\partial g_m/\partial z$ as Eq. (S9.1), with $\kappa_i := p^{-1}\,\mathrm{d}p_i^{\mathrm{sat}}/\mathrm{d}T$.

| $\partial g_m/\partial z$ | $\xi^L$ | $\xi_{\mathrm{dr}}$ | $T$ | $K$ | $\xi^{V*}$ | $Q$ | $J$ | $J^V$ | $J^{\mathrm{rf}}$ | $J^{\mathrm{ds}}$ |
|---|---|---|---|---|---|---|---|---|---|---|
| (E1) ($\xi^L$) | $\mathbb{1}$ | · | · | · | · | · | · | · | · | · |
| (E1) ($\xi_{\mathrm{dr}}$) | · | $\mathbb{1}$ | · | · | · | · | · | · | · | · |
| (E2) ($T$) | $K^\top$ | · | 0 | $(\xi^L)^\top$ | · | · | · | · | · | · |
| (E3) ($K$) | · | · | $-\kappa$ | $\mathbb{1}$ | · | · | · | · | · | · |
| (E3) ($\xi^{V*}$) | $-\mathrm{diag}\,K$ | · | · | $-\mathrm{diag}\,\xi^L$ | $\mathbb{1}$ | · | · | · | · | · |
| (E4) ($Q$) | · | · | $UA_{\mathrm{jk}}$ | · | · | 1 | · | · | · | · |
| (E5) ($J$) | · | · | · | · | $Q\,\Delta H^\top/\Lambda^2$ | $-1/\Lambda$ | 1 | · | · | · |
| (E6) ($J^V$) | · | · | · | · | $-J\,\mathbb{1}$ | · | $-\xi^{V*}$ | $\mathbb{1}$ | · | · |
| (E6) ($J^{\mathrm{rf}}$) | · | $-(1-\varphi_m)J\,\mathbb{1}$ | · | · | · | · | $-(1-\varphi_m)\xi_{\mathrm{dr}}$ | · | $\mathbb{1}$ | · |
| (E6) ($J^{\mathrm{ds}}$) | · | $-\varphi_m J\,\mathbb{1}$ | · | · | · | · | $-\varphi_m\xi_{\mathrm{dr}}$ | · | · | $\mathbb{1}$ |

(S9.1)

Rows of Eq. (S9.1) are algebraic equations; columns, algebraic variables. Entries are $n_c$-component blocks for per-component quantities such as $\xi^L$, scalars for $T$, $Q$, and $J$. · is zero, $\mathbb{1}$ the identity matrix, diag a diagonal matrix; lines bound the role sets (phase state, *heat transfer*, *transport*). *Conversion* and *characterization* have no algebraic equations in the total-reflux mode.

All entries above the diagonal blocks delimited by the lines are zero, and therefore the block lower triangular form of Section 3.2.2 holds. Every algebraic equation of *heat transfer* and *transport* has the residual form “output − (function of quantities already obtained)”, and therefore both roles are explicit and their diagonal blocks are unit lower triangular. In $\mathcal{J}_S$, the only structural nonzero above the diagonal is the $K$ column of the (E2) row. With $-\kappa$ in the $T$ column of the (E3) row, it forms the cycle $T \to K \to T$. Merging $T$ and $K$ makes $\mathcal{J}_S$ block lower triangular with blocks $[\xi^L]$, $[\xi_{\mathrm{dr}}]$, $[T, K]$, $[\xi^{V*}]$. This is the BLT decomposition of $\mathcal{J}_S$. The block of $[T, K]$ is

$$\begin{bmatrix} 0 & (\xi^L)^\top \\ -\kappa & \mathbb{1}_{n_c} \end{bmatrix} \tag{S9.2}$$

Subtracting from the first row each lower row times its $\xi_i^L$ makes the first row $(\sum_i \xi_i^L \kappa_i, 0, \ldots, 0)$ and the block lower triangular with diagonal $\sum_i \xi_i^L \kappa_i, 1, \ldots, 1$. This keeps the determinant, and therefore the block of $[T, K]$ has determinant $\sum_i \xi_i^L \kappa_i$. The operation amounts to substituting $K_i = p_i^{\mathrm{sat}}(T)/p$ of (E3) into (E2), giving $\sum_i \xi_i^L p_i^{\mathrm{sat}}(T)/p = 1$ in $T$ alone, whose $T$-derivative is $\sum_i \xi_i^L \kappa_i$. As the other diagonal blocks have determinant 1, the equivalence of nonsingularity in Section 3.2.2 gives

$$\det \frac{\partial g_m}{\partial z} = \sum_i \xi_i^L \, \frac{1}{p} \, \frac{\mathrm{d}p_i^{\mathrm{sat}}}{\mathrm{d}T} \tag{S9.3}$$

Since saturation vapor pressures rise with temperature, $\xi_i^L \geq 0$, and $\sum_i \xi_i^L = 1$, Eq. (S9.3) is positive. Nonsingularity of $\partial g_m/\partial z$ in Example 1 thus reduces to the sign of this one number.

# S10 Rewriting the right-hand sides of the conservation laws

A model whose conservation-law right-hand sides contain products of constitutive outputs, such as a flux times a specific enthalpy computed as a constitutive output, does not fit the closure-affine form (4) of the main paper. Such a model takes the closure-affine form if the conservation-law right-hand side $f_{m,(M,H)}$ (rows $x_M$, $x_H$ of $f_m$) is placed in a new algebraic variable $z_{\mathrm{f}}$ by adding the algebraic equation $0 = z_{\mathrm{f}} - f_{m,(M,H)}(x, z, u)$. The new $\partial g_m/\partial z$ is block triangular with the old one and an identity matrix as its diagonal blocks, and $z_{\mathrm{f}}$ is determined uniquely as a $C^1$ function of $(x, z, u)$, and therefore Axiom A1 (i)–(iii) are preserved. As $\mathrm{proj}_{(x,u)}\, D_m$ is unchanged, Axiom A2 is preserved too, and the solutions are those of the original model with $z_{\mathrm{f}}$ appended.

With the whole right-hand side in $z_{\mathrm{f}}$, however, $B_R$ is the identity, whose columns are each compartment’s change itself; $z_{\mathrm{f}}$ has no origin or destination of a flow, and therefore this violates the column rule of Definition 12 of the main paper. To cast such a model into the architecture, make each product term a new algebraic variable output by its flow’s role (*transport* for an enthalpy flow); the columns of $B_R$ then give flow destinations.

# S11 The rate-based form and the merged model

On the smallest system, this section writes two phases in equilibrium in three ways, showing what breaks when equilibrium is imposed by a constraint function and how merging and the rate-based form repair it. It also shows by Tikhonov’s theorem that rate-based solutions approach merged-model solutions as the coefficient grows, and quantifies their difference for Example 2.

## S11.1 Minimal example

In a vessel with constant phase volumes and temperature, one solute is partitioned between liquid and vapor with constant partition coefficient $K > 0$ (equilibrium holdup ratio $n^V/n^L$). Only a liquid feed $u$ enters; nothing leaves. Taking $x = (n^L, n^V)$ as state variables and the interphase flow $z = J$ as algebraic variable, and imposing instantaneous equilibrium as a constraint function, gives

$$\dot{n}^L = u - J, \qquad \dot{n}^V = J, \qquad 0 = n^V - K\,n^L \tag{S11.1}$$

Since the algebraic equation $g(x, z, u) = n^V - K\,n^L$ lacks $z = J$, $\partial g/\partial z = 0$, and $J$ is fixed not by $g = 0$ but only by differentiating the constraint function once in time:

$$0 = \dot{n}^V - K\,\dot{n}^L = J - K(u - J) \quad \Rightarrow \quad J = \frac{K\,u}{1 + K} \tag{S11.2}$$

The ODE right-hand side of Eq. (S11.1) is fixed only after Eq. (S11.2), and therefore the differentiation index is exactly 2 (Hessenberg; $(\partial g/\partial x)(\partial f/\partial z) = (-K, 1) \cdot (-1, 1)^\top = 1 + K \neq 0$ nonsingular).

This formulation causes two practical problems. First, the initial state values are not free but must satisfy $n^V(0) = K\,n^L(0)$ (a constraint on state variables). With one degree of freedom and $J$ not fixed by the algebraic equation, the first two semi-explicit index-1 properties of Appendix A.1 fail: algebraic variables fixed at each point, and every point of the projection a consistent initial value. Second, $J$ is not a flux set by intensive quantities but holds equilibrium by responding instantly to the feed $u$ (a constraint force shaped like a Lagrange multiplier), with no coefficient. Hence the phase boundary has no constitutive-equation output on which Definition 4 (R3) places corrections.

Merging the same physics gives

$$\dot{n} = u, \qquad 0 = n^L + n^V - n, \qquad 0 = n^V - K\,n^L \tag{S11.3}$$

For the algebraic variables $z_S = (n^L, n^V)$, $\det(\partial g_S/\partial z_S) = 1 + K > 0$, and therefore it is index-1, solving to $n^L = n/(1 + K)$, $n^V = K\,n/(1 + K)$. Solutions of Eq. (S11.1) satisfying $n^V(0) = K\,n^L(0)$ coincide with those of Eq. (S11.3). Hence merging removes the constraint function without changing solutions.

Replacing instantaneous equilibrium by an approach at a rate proportional to the deviation from equilibrium gives the rate-based form of Definition S1 ($g_{\mathrm{eq}} = K\,n^L - n^V$, $k = k_L a$). Keeping both phase amounts as state variables and setting $J$ to $k_L a$ times this deviation gives

$$\dot{n}^L = u - J, \qquad \dot{n}^V = J, \qquad J = k_L a\,(K\,n^L - n^V) \tag{S11.4}$$

$K$ is the partition coefficient of Eqs. (S11.1) and (S11.3); $k_L a$ is the coefficient this form adds for the approach rate. (S11.4) is index-1 with an explicit constitutive equation of the form (2b), satisfies Axioms A1 and A2, and coincides with (S11.3) as $k_L a \to \infty$.

## S11.2 Formal statement of the rate-based form and Tikhonov's theorem

The rate-based form, stated informally in Section 2.3.6, is formalized below.

**Definition S1 (Rate-based form).** For $\Pi_{\mathrm{gr}}$ of Definition 9, split the equilibrium conditions as $g_{\mathrm{gr}} = (\hat{g}_{\mathrm{gr}}, g_{\mathrm{eq}})$. $g_{\mathrm{eq}}$ consists of $\dim J_{\mathrm{gr}}$ ($= \dim x_{\mathrm{gr}} - \dim x_{\mathrm{tot}}$) equations, and $\hat{g}_{\mathrm{gr}}$ of $\dim z_{\mathrm{gr}}$ equations. Among the algebraic equations $g_m = (\hat{g}_{\mathrm{gr}}, g_{\mathrm{eq}}, g_{\mathrm{r}})$ of the original model, replace the $\dim J_{\mathrm{gr}}$ equations $g_{\mathrm{eq}} = 0$ by the $\dim J_{\mathrm{gr}}$ equations $J_{\mathrm{gr}} - k\,g_{\mathrm{eq}}(x_{\mathrm{gr}}, z_{\mathrm{gr}}, u) = 0$ ($k > 0$ real), and keep the state variables, the algebraic variables, the state equations, the other algebraic equations, and the open set of the original model. This model is called the **rate-based form** for this division and is written $M_k$.

The division follows physics: $g_{\mathrm{eq}}$ comprises the equations of equilibrium between compartments. $M_k$ depends on the division; the merged model, using all equilibrium conditions, does not.

**Tikhonov's theorem** Consider, with small $\varepsilon > 0$,

$$\dot{x} = f(x, z, u), \qquad \varepsilon\,\dot{z} = g(x, z, u) \tag{S11.5}$$

with piecewise continuous $u(t)$ on finite $[t_0, t_1]$, discontinuities of $u$ being $t_0 < s_1 < \cdots < s_J < t_1$ ($s_0 := t_0$, $s_{J+1} := t_1$). For an isolated root $z = Z(x, u)$ of $0 = g(x, z, u)$, the reduced system is $\dot{x} = f(x, Z(x, u), u)$; the boundary-layer system, $\mathrm{d}z/\mathrm{d}\tau = g(x, z, u)$ in fast time $\tau = t/\varepsilon$ with $(x, u)$ frozen. Conditions for application: (a) the reduced-system solution $\bar{x}(t)$ exists on $[t_0, t_1]$; (b) the boundary-layer equilibrium $z = Z(x, u)$ is asymptotically stable (exponentially stable) uniformly in $(x, u)$; (c) $f$, $g$, $Z$ are $C^1$, $z(t_0)$ is in the domain of attraction of $Z(x(t_0), u(t_0))$, and at each $s_j$ the pre-jump $Z(\bar{x}(s_j), u(s_j^-))$ is inside that of the post-jump $Z(\bar{x}(s_j), u(s_j^+))$. Under these conditions, as $\varepsilon \to 0$, $x(t)$ of Eq. (S11.5) converges uniformly to $\bar{x}(t)$ on $[t_0, t_1]$, and $z(t)$ to $Z(\bar{x}(t), u(t))$ on $[s_j + \delta, s_{j+1})$ for any $\delta > 0$ and each $j$ (Khalil, 2002, Thm 11.1). The standard statement (continuous $u$) is applied on each $[s_j, s_{j+1}]$ in turn, starting from the previous end value. $f, g$ may depend $C^1$ on $\varepsilon$; the reduced and boundary-layer systems are formed with $\varepsilon = 0$. Times just after each left end are excluded since continuous $z$ needs time of order $\varepsilon$ to reach the jumped equilibrium, needless if $Z(\bar{x}, u)$ does not jump at $s_j$.

**Standard form of the rate-based form** A change of coordinates puts the general rate-based form $M_k$ (Definition S1) into the standard form above, with reduced system $M_\infty$. Of the algebraic equations of $M_k$, only $J_{\mathrm{gr}} - k\,g_{\mathrm{eq}} = 0$ contains $J_{\mathrm{gr}}$; hence $\hat{g}_{\mathrm{gr}} = 0$ and $g_{\mathrm{r}} = 0$ fix $z_{\mathrm{gr}}$ and $z_{\mathrm{r}}$ independently of $k$. By Axiom A1, write them $(z_{\mathrm{gr}}, z_{\mathrm{r}}) = \hat{Z}(x, u)$. By the interphase-flux definition (Definition 8), $J_{\mathrm{gr}}$ appears only in the term $B_{\mathrm{gr}} J_{\mathrm{gr}}$ of $f_{\mathrm{gr}}$, and therefore $M_k$ has the state equations

$$\dot{x}_{\mathrm{gr}} = f_{\mathrm{gr}}^0(x, \hat{Z}, u) + k\,B_{\mathrm{gr}}\,g_{\mathrm{eq}}(x_{\mathrm{gr}}, \hat{Z}, u), \quad \dot{x}_{\mathrm{r}} = f_{\mathrm{r}}(x, \hat{Z}, u)$$

With $B_{\mathrm{gr}}^+ := (B_{\mathrm{gr}}^\top B_{\mathrm{gr}})^{-1} B_{\mathrm{gr}}^\top$, replace $x_{\mathrm{gr}}$ by $(x_{\mathrm{tot}}, w) := (\mathcal{A}(x_{\mathrm{gr}}), B_{\mathrm{gr}}^+ x_{\mathrm{gr}})$. The summing map $\mathcal{A}$ is surjective with kernel of dimension $\dim x_{\mathrm{gr}} - \dim x_{\mathrm{tot}}$. $B_{\mathrm{gr}}$ is injective with that many columns and $\mathcal{A} \circ B_{\mathrm{gr}} = 0$ (Definition 8), and therefore the image of $B_{\mathrm{gr}}$ is the kernel of $\mathcal{A}$. The kernel of $B_{\mathrm{gr}}^+$ is its orthogonal complement, and therefore the change is invertible. Then $\mathcal{A} \circ B_{\mathrm{gr}} = 0$, $B_{\mathrm{gr}}^+ B_{\mathrm{gr}} = \mathbb{1}$, and $\varepsilon := 1/k$ give

$$\dot{x}_{\mathrm{tot}} = \mathcal{A}(f_{\mathrm{gr}}^0), \qquad \dot{x}_{\mathrm{r}} = f_{\mathrm{r}}, \qquad \varepsilon\,\dot{w} = \varepsilon B_{\mathrm{gr}}^+ f_{\mathrm{gr}}^0 + g_{\mathrm{eq}}$$

This is Tikhonov's standard form with slow variables $(x_{\mathrm{tot}}, x_{\mathrm{r}})$ and fast $w$. This change of coordinates is that of Kumar et al. (1998, Thm 1) for constant fast-term coefficient matrices. Equilibria of the boundary-layer system $\mathrm{d}w/\mathrm{d}\tau = g_{\mathrm{eq}}$ are the points satisfying $g_{\mathrm{eq}} = 0$, $\hat{g}_{\mathrm{gr}} = 0$,

$\mathcal{A}(x_{\mathrm{gr}}) = x_{\mathrm{tot}}$, i.e., solve $\mathcal{A}(x_{\mathrm{gr}}) = x_{\mathrm{tot}}$ and $g_{\mathrm{gr}} = 0$; in $\mathcal{W}_m$ they are $(x_{\mathrm{gr}}, z_{\mathrm{gr}}) = \Theta(x_{\mathrm{tot}}, u)$ by uniqueness of the phase-split solution (Definition 8). So the reduced system, with $x_{\mathrm{gr}}$ and $z_{\mathrm{gr}}$ from the phase-split map, is $\dot{x}_{\mathrm{tot}} = \mathcal{A}(f^0_{\mathrm{gr}})$ and $\dot{x}_{\mathrm{r}} = f_{\mathrm{r}}$: $M_\infty$ of Definition 9 (b) and (3). Under the conditions for application, as $k \to \infty$ the slow variables $(x_{\mathrm{tot}}, x_{\mathrm{r}})$ converge uniformly to the $M_\infty$ solution over the whole interval. For any $\delta > 0$, the fast $w$ converges uniformly to the boundary-layer equilibrium except within $\delta$ after the initial time and each input discontinuity. As $x_{\mathrm{gr}}$ is linear in $(x_{\mathrm{tot}}, w)$ and the continuous $\hat{Z}$ fixes $z_{\mathrm{gr}}, z_{\mathrm{r}}$, these converge likewise to the values of $M_\infty$ there.

**Agreement in the limit** Let the rate-based form $M_k$ satisfy Axiom A1, with merged model $M_\infty$ of $\Pi_{\mathrm{gr}}$. The standard form above has reduced system $M_\infty$. Tikhonov's conditions for application here are: the merged-model solution exists over the whole interval; with totals and inputs frozen and only phase amounts moving, the equilibrium point is uniformly asymptotically stable; and the equations are $C^1$, with the equilibrium point just before each discontinuity in the domain of attraction of the one just after. Of these, whole-interval existence of the reduced-system solution follows from Theorem 2 (b) of the main paper if $M_\infty$ meets its hypotheses; uniform asymptotic stability of the boundary-layer equilibrium is verified per phase boundary. Hence, under these conditions, as $k \to \infty$: the totals $\mathcal{A}(x_{\mathrm{gr}})$ and $x_{\mathrm{r}}$ of $M_k$ converge uniformly over the whole interval to $x_{\mathrm{tot}}$ and $x_{\mathrm{r}}$ of $M_\infty$; for any $\delta > 0$, the phase amounts $x_{\mathrm{gr}}$ and algebraic variables $z_{\mathrm{gr}}$, $z_{\mathrm{r}}$ converge uniformly to the values of $M_\infty$ except within $\delta$ after the initial time and each input discontinuity.

**The conditions hold for the minimal example** For the minimal example's rate-based form in Eq. (S11.4) ($g_{\mathrm{eq}} = K\,n^L - n^V$, $k = k_L a$), Tikhonov's conditions all hold. With coordinates $n = n^L + n^V$ (total) and $n^V$ (vapor) and $\varepsilon := 1/(k_L a)$, it becomes

$$\dot{n} = u, \qquad \varepsilon\, \dot{n}^V = K\,n - (1 + K)\,n^V \tag{S11.6}$$

the standard form above with slow $n$ and fast $n^V$ ($n^V$ may replace $B^+_{\mathrm{gr}} x_{\mathrm{gr}}$ as the fast variable). Its boundary-layer equilibrium $n^V = K\,n/(1 + K)$ is the merged-model value in Eq. (S11.3). The boundary-layer system $\mathrm{d}n^V/\mathrm{d}\tau = K\,n - (1 + K)\,n^V$ is linear, and therefore its domain of attraction is the whole space and deviations decay exponentially at the $n$-independent rate $1 + K > 0$. Independent of $u$, the equilibrium does not jump at input discontinuities. The reduced system $\dot{n} = u$ has a solution on the whole $[t_0, t_1]$ for piecewise continuous $u$. So by Tikhonov's theorem, as $k_L a \to \infty$, $n$ of Eq. (S11.4) converges uniformly to $n$ of Eq. (S11.3) on $[t_0, t_1]$, and $n^L, n^V$ to the values of Eq. (S11.3) on $[t_0 + \delta, t_1]$ for any $\delta > 0$.

For a general multicomponent or non-isothermal phase boundary, one sufficient condition for uniform asymptotic stability of the boundary-layer equilibrium is that $g_{\mathrm{eq}}$ be a positive coefficient times the negative gradient of the Gibbs energy with respect to the fast variables, with a positive definite Hessian at the equilibrium; the Gibbs energy is then a Lyapunov function.

## S11.3 Difference in Example 2

The limit agreement above says solutions of the rate-based form and the merged model coincide as the volumetric mass-transfer coefficient tends to infinity, but not how far apart they are at a finite coefficient. This subsection shows this difference numerically for the two formulations of Example 2 (Section S1.1).

Table S9 gives the maximum over time of the difference between the rate-based-form solution, with $k_L a_0$ of Eq. (S1.7) increased, and the merged-model solution. Both start from the same point, with W split at equilibrium between liquid and gas phase. From the second row on, the difference in every column falls in proportion to $1/k_L a_0$, the first-order behavior in $\varepsilon = 1/k_L a_0$ expected from singular-perturbation reduction. Of Tikhonov's conditions above, boundary-layer stability was also verified: the equilibrium point coincides with the equilibrium row $c_{\mathrm{W}} = c^*_{\mathrm{W}}$ of Eq. (S1.11), with negative eigenvalues along the whole trajectory.

Hence a near-equilibrium operating step written with the merged model differs from the rate-based form in inverse proportion to the volumetric mass-transfer coefficient.

Table S9 Differences between the rate-based form and the merged model of Example 2 (maximum over the time interval; dimensionless).

| $k_L a_0$ | Bond fraction $n_{\mathrm{E}}/n_{\mathrm{A}}(0)$ | $X_{\mathrm{w}}$ | $n_{\mathrm{W}}$ | $T$ |
| --- | --- | --- | --- | --- |
| $2 \times 10^1$ | $1.7 \times 10^{-2}$ | 1.7 | $1.3 \times 10^{-1}$ | $2.9 \times 10^{-2}$ |
| $2 \times 10^2$ | $1.9 \times 10^{-3}$ | $2.0 \times 10^{-1}$ | $1.4 \times 10^{-2}$ | $3.5 \times 10^{-3}$ |
| $2 \times 10^3$ | $1.9 \times 10^{-4}$ | $2.1 \times 10^{-2}$ | $1.5 \times 10^{-3}$ | $3.5 \times 10^{-4}$ |
| $2 \times 10^4$ | $2.0 \times 10^{-5}$ | $2.1 \times 10^{-3}$ | $1.5 \times 10^{-4}$ | $3.5 \times 10^{-5}$ |
| $2 \times 10^5$ | $2.0 \times 10^{-6}$ | $2.1 \times 10^{-4}$ | $1.5 \times 10^{-5}$ | $3.5 \times 10^{-6}$ |

# S12 Temperature, vapor fraction, and step size at the onset of boiling

The computation uses the charge and heating rate of Example 1, an initial liquid temperature of 300 K, a still vapor residence time $\tau_{\mathrm{V}} = 10$ s, and the BDF method (relative tolerance $10^{-8}$, maximum step 0.01 h). At the point just after the switch, the determinant of the Jacobian of

the phase-split equations was 2701.8–2703.1 for vapor fractions $|\beta| \leq 2.1 \times 10^{-3}$. If the vapor fraction is restricted to 0–1 by an equation, one Jacobian column at the first step evaluates $\beta = -3.0 \times 10^{-9}$ and the computation stops. For the boiling-onset computation of Section 5.1 of the main paper, Fig. S6 shows the still and jacket temperatures, the vapor fraction around the switch, and the BDF step size over time. On the liquid-only heating trajectory, the vapor fraction of the extended phase split approached 0 from below at a constant slope, and the post-switch solution continued above 0 at the same slope. The first phase-split calculation after the switch took 5 outer and 18 inner iterations from an initial temperature of 370 K, and 1 outer and 2 inner from the left-limit values.

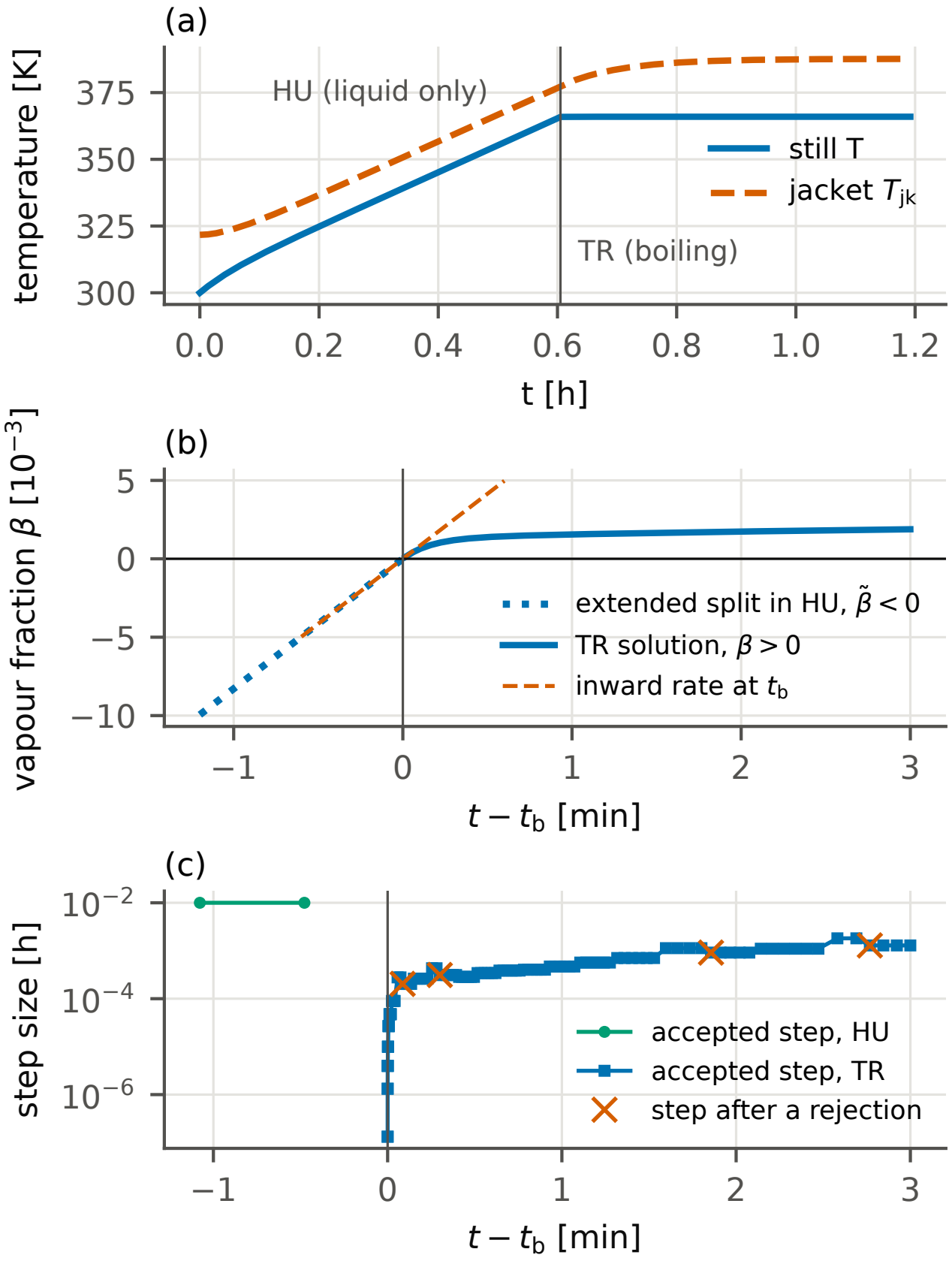


Fig. S6 Boiling onset of the still of Example 1: (a) still and jacket temperatures; (b) vapor fraction around the switch (dotted: extended phase split on the HU trajectory; dashed: inward rate at $t_{\mathrm{b}}$); (c) BDF step sizes (×: step accepted after a rejection).

# S13 Structural index and numerical rank of each operating step of the case studies

Placing the two case studies of the main paper beside the polycondensation batch of Section S1, we examine whether three processes of different nature can be written with the same set of roles, without adding dependencies that no interface of Table 3 of the main paper allows. That an assembled model satisfies Axiom A1 (ii) is supported for each instance in the following two stages, together called **mechanical verification**.

1. Structural index test: compute the structural index by the algorithm of Pantelides (1988) or the method of Pryce (2001) and confirm that it is 1.
2. Nonsingularity test of the algebraic block: compute the numerical rank of $\partial g_m / \partial z$ at sample points on actual trajectories and confirm full rank ($= n_z$).

Two stages are needed because structural index 1 is only a necessary condition for index 1. We also examine whether every operating step written by the rules passes mechanical verification, as Theorem 1 of the main paper predicts, and whether comparison models written without merging equilibria become index 2 (Section 4.2 of the main paper).

The role allocation of all equations of the main paper's two case studies is in Table S10. The last row of Table S10 lists the unused interfaces; the polycondensation batch uses every interface. The dependencies of the three processes are all restricted to Table 3 of the main paper, and every interface was used in at least one process.

The assumptions of Theorem 1 of the main paper hold in all three processes on the received quantities' solvability range. All polycondensation role equations are explicit and smooth in the admissible region. Only batch distillation's compartment bubble-point equations (formulation B) are implicit; as saturation vapor pressures rise with temperature, their left-hand side $\sum_i \xi_i^L p_i^{\mathrm{sat}}(T)/p$ increases strictly, and therefore the solution is unique and the Jacobian nonsingular, as for Example 1 (Section 3.2.2 of the main paper). The oxidation absorption equation's solvability range is in Section S4.3.

The structural index and numerical rank of each operating step are in Table S11. Every operating step and formulation written by the rules had structural index 1 and full numerical rank, a form a general-purpose integrator solves as is. The comparison models that impose equilibria as constraints, violating the rules, had structural index 2 in all three processes, as in Section 4.2 of the main paper, and lost rank in the two whose numerical rank was examined. An index-2 model cannot be integrated without index reduction and consistent initialization, and therefore mechanical verification finds this violation of the rules. In contrast, correction (B) of batch distillation, which violates the rules by adding to the balance equations, only

Table S10 Role allocation of the two case studies of the main paper. Batch distillation: formulation B; “A:”, changes for formulation A (stage temperatures as states). †: placement of the correction. Equation numbers with S refer to this Supplementary Material.

| Role | Semi-batch oxidation | Batch distillation |
|---|---|---|
| *conversion* | Reaction rates, source terms, heat of reaction (S4.4)(S4.5) | — |
| *characterization* | — | — |
| *material accumulation* | Components in the liquid and headspace Eq. (E13) | Components in the still, stages, drum, and receiver Eq. (E12) |
| *transport* | Bubble absorption, free-surface transfer, vent gas (E14)(S4.6)–(S4.8) | Vapor, inter-stage, reflux, and distillate flows (E5)(E10)(E6); stage vapor composition† (E11). A: evaporation proportional to the departure from equilibrium |
| *energy accumulation* | Temperatures of the liquid, headspace, and jacket (S4.2)(S4.3) | —. A: stage temperatures |
| *heat transfer* | Heat transfer at the jacket, gas–liquid interface, wall, and surroundings (S4.9) | Still heat duty (input). A: condenser heat removal |
| *mapping* | Volume, pressure, concentrations, Henry coefficients, equilibrium concentrations (S4.10)(S4.11) | Mole fractions, stage temperatures, equilibrium ratios, equilibrium vapor composition (E1)–(E3) |
| Unused interfaces | I3, I4, I7 | I3, I4, I5, I6, I12 |

Table S11 Structural index of each operating step and numerical rank of $\partial g_m/\partial z$ at sample points on actual trajectories (the correction-comparison models take measurements as inputs; A in parentheses: formulation A).

| Process, step, formulation | Structural index | Rank of $\partial g_m/\partial z$ |
|---|---|---|
| Polycondensation | | |
| Heating, reaction, devolatilization (correction-comparison model) | 1 | 41/41 |
| Heating, reaction, devolatilization (process-model part of the virtual plant) | 1 | 50/50 |
| Comparison: partitioning equilibrium imposed as a constraint (not merged) | 2 | not computed |
| Semi-batch oxidation | | |
| Heating, post-reaction | 1 | 45/45 |
| Feed (seven bubble-absorption formulations) | 1 | 45/45–125/125 |
| Comparison: dissolved-oxidant transfer as an equilibrium constraint | 2 | 44/45 |
| Batch distillation | | |
| Formulation A: total reflux, distillate withdrawal | 1 | 377/377 |
| Formulation B: total reflux, distillate withdrawal | 1 | 398/398 |
| Comparison (distillate step): still equilibrium imposed as a constraint (liquid and vapor not merged) | 2 | 398/401 (A: 377/380) |
| Corrections (A) stage efficiency and (B) additive term | 1 | 398/398 |

adds a smooth term to the right-hand side, and therefore its index and rank equal those of the reference model and its computation did not stop.

# S14 Solvability-range test and pre-use simulation: time, missed detections, stopping factors, and scope of the guarantee

The solvability-range test (P1) of Section 5.3 of the main paper was timed on a 12-core computer with 12 parallel processes. The first step solves the cell system at about 20,000 points inside and on the boundary faces of the range set by the design values, all points together by the Newton method, for each of the six $N$-cell models; only for models solved at every point does it re-solve 500 points from 20 starting points to confirm that the solution is unique. The second step integrates each model failing the first step once at the standard operating condition, solves the corrected equations again at the states of 60 times chosen along that trajectory (from the start to the end of the feed step, where bubbles are present) with the flow rate (7 values) and the factor (121 values) varied, and integrates once where they fail. Per correction, P1 needed no computation for the multiplicative form M, which passes at line 1

of Algorithm 1 of the main paper, and took 8.6–19.4 s for the additive form D (3.2–17.6 s in the first step). The first step and the re-solution of the second step solve independent algebraic equations point by point, and therefore the points can be solved in parallel. Five of the 23 model configurations failing the first step (D1N5, D2N5, D3N2, D4N2, and D6N2) finished every integration at the 200 operating conditions of a grid over the range (5 flow rates times 40 factors), and their corrected equations were solvable everywhere on the map at the start of feeding described below.

In Section 5.3 of the main paper, P2 integrates each model configuration at the standard operating condition. P3 adds the operating condition with the factor at 0.2, the low end of the range, and, for N1, N3, N10, and N20, five operating conditions with factors spaced evenly on a log scale between 0.2 and 1. The effort counts neither the 1440 evaluation integrations nor the solves of the corrected equations, which run independently and in parallel over the points.

The line and band of Fig. 6 of the main paper are the mean and the 5–95% range of the number of missed detections of pre-use simulation that integrates each stopping model configuration at $n$ operating conditions drawn independently and uniformly from the operating range. The probability that one integration stops was measured for each model configuration by the stopping fraction. The stopping fraction is the fraction of operating conditions, over 25 flow rates and 241 logarithmically spaced factors, at which the corrected equations have no solution at the state of the start of feeding. Whether they had a solution there agreed with whether the integration stopped in all 720 evaluation integrations of the 36 model configurations of the additive form D. The stop of a model configuration with stopping fraction $a$ goes undetected with probability $(1-a)^n$, and the distribution of the number of missed detections was computed as that of the number of 18 independent events that occur. Having no missed detection with a probability of 90% requires $n = 13$ (936 integrations over the 72 model configurations). Estimating the stopping fraction by the share of the 20 evaluation operating conditions that stopped gives $n = 22$ (1584 integrations). For D5N10, which stops only in narrow intervals of the factor, that share is 0.10 against 0.167 on the map, and therefore the figure of the main paper uses the fraction on the map.

The stop mechanism summarized in Section 5.3 of the main paper follows from the cell balances at the start of feeding. Each $N$-cell model treats a cell as dissolved when the bubble flow entering it falls below the dissolution threshold of $10^{-12}$ times the sparging flow rate and sets its absorption and correction to zero. Because the liquid holds no oxidant then, the quasi-steady oxidant balance of the bubbles in cell $k$ in Eq. (E14) of the main paper solves as $F^{\mathrm{b}}_{k,\mathrm{O}} = (F^{\mathrm{b}}_{k-1,\mathrm{O}} - d)/(1 + \alpha_k)$, where $\alpha_k > 0$ grows with $k_L a_{\mathrm{O}}$. The oxidant lines of Fig. 7 of the main paper show the oxidant entering each cell, $F^{\mathrm{b}}_{k-1,\mathrm{O}}$, obtained for D1N10 by solving this cell by cell from the bottom. When a higher factor lowers the oxidant entering a cell below $d$, $F^{\mathrm{b}}_{k,\mathrm{O}}$ becomes negative. The cell balance then has no solution, and the integration stops. When the factor rises further and the bubble flow entering that cell falls below the dissolution threshold, the absorption and $d$ there become zero and the integration finishes. Since $d$ is almost zero, the factor at which the oxidant falls below $d$ lies just below the factor at which the threshold is reached. The interval between these two factors, where the integration stops, is called the stopping interval of the cell.

The stopping intervals of Fig. 7 of the main paper appear one per cell. The four stopping intervals of D1N10 belong, from low factors, to cells 10, 9, 8, and 7, and that of cell 10 lies at factors 0.331–0.396. P3 integrates at the factor 0.342 in this interval but at no factor in the stopping intervals of D5N10 (0.353–0.396, 0.472–0.518, 0.688–0.729). Bubbles entering the upper cells lose their oxidant but do not dissolve completely. The partial pressures of the gas in equilibrium with the liquid (liquid concentrations times Henry coefficients) sum to 0.98 times the bubble pressure of $2.0 \times 10^5$ Pa, and therefore the liquid is below its bubble point and the bubbles shrink as they rise, but the oxidant transfers to the liquid much faster than the vapor of substrate A. For D1N10 at factor 0.35, the bubbles entering cell 10 carry $4.7 \times 10^{-12}$ mol/s of A vapor and $1.0 \times 10^{-19}$ mol/s of oxidant, $1.6 \times 10^{-10}$ of the sparging flow rate in all, above the dissolution threshold ($10^{-12}$). The absorption that D1 imposes on one cell is its value in the liquid at the start of feeding, $1.64 \times 10^{-17}$ $\mathrm{mol/(s\,m^3)}$, times the cell liquid volume of 0.0609 $\mathrm{m^3}$, that is, $1.0 \times 10^{-18}$ mol/s; the oxidant entering cell 10 falls below it at factor 0.33. The more cells, the less oxidant enters the upper cells at the same factor. In N5 the cell volume doubles and the imposed absorption is $2.0 \times 10^{-18}$ mol/s, but even at factor 1.1 no cell receives less oxidant than that, and the integration does not stop. In D1N20 the intervals of adjacent cells overlap into one wide interval from the low end of the range to factor 0.52, and all seven factors at which P3 integrates fall in stopping intervals. The stop condition solved explicitly from the cell balances at the start of feeding agreed with the Newton method at 216,871 of the 216,900 map points (36 model configurations times 6,025 operating conditions; 99.99%).

For operation outside the design range, such as a reduced charge, the guarantee of the test depends on the correction form. For the multiplicative form M, the cell balances have a unique solution for every input with positive bubble pressure, Henry coefficients, and liquid volume and nonnegative concentrations and volumetric mass-transfer coefficients (Section S4.3), and therefore the model does not stop outside the design range either, without verifying again. For the additive form D, a pass of the first step of P1 guarantees that the corrected equations are solvable only within the product of the design intervals of the 13 re-

ceived quantities. Operation with a reduced charge whose liquid volume falls below the lower bound of this range (0.54 $m^3$, 0.9 times the initial 0.60 $m^3$) is not covered; the test is then repeated over a widened range (a few seconds, without integration), or, as in the second step of P1, the standard operating condition of that operation is integrated once and the test repeated at the states reached.

# S15 Rewriting formulations that break the dependency rules

Formulations that break the dependency rules (C1)(C2) of Section 3 of the main paper fit the architecture once rewritten as in Table S12. Rewrites (a) and (e) are approximations that add fast dynamics and change the solution slightly; (b)–(d) leave the solution unchanged. Rewriting fails only when two rate-determining roles receive each other's outputs algebraically and neither can take a holdup; that simultaneous system is then merged into the role equations of one role.

# S16 Settings for reproducing the solvability-range test

Three tables reproduce the computations of Section 5.3 of the main paper: the virtual plant generating the measurements, correction forms, and learning (Table S13); the ranges of the 13 quantities the absorption equation receives in the solvability-range test (Table S14); and the settings of Algorithm 1 of the main paper (Table S15).

# S17 Property constants of batch distillation

Table S16 gives the property constants used in the batch-distillation computations of the main paper (Example 1, Section 5.1, Section 5.2, and Section 5.4). Example 1 and Section 5.1 use two of the components, cyclohexane and toluene.

Table S12 Formulations outside the dependency rules (C1)(C2) of the main paper and their rewriting in SbC.

| | Original formulation | Rule | Rewriting in SbC |
|---|---|---|---|
| (a) | Flow-dependent stage pressure drop in the bubble-point equation | (C1) | Vapor holdup of the stage as a state; pressure from the vapor equation of state; vapor flow from the pressure difference (*transport*) |
| (b) | Two-film model with equilibrium and flux continuity at the interface | (C1) | Interface equilibrium and flux continuity solved together within the equations of *transport* (an implicit role equation) |
| (c) | Heat-transfer coefficient depending on the condensate flow | (C2) | Coefficient written with the heat flux and solved together within the equations of *heat transfer* |
| (d) | Enhancement factor depending on the reaction rate | row missing in the table | Add the row *conversion* $\to$ *transport*, which keeps (C1)–(C3) |
| (e) | Reaction equilibrium imposed as an equality of holdups in a compartment | axiom A1 (ii) | Fast reaction in the rate-based form |

Table S13 Virtual plant, correction forms, and learning of the 12 absorption corrections.

| Item | Setting |
|---|---|
| Virtual plant | Oxidant absorption of the reference model times the enhancement factor $E(c_{\mathrm{A}}, T_{\mathrm{L}}) = 1.5 + 1.5\sqrt{c_{\mathrm{A}}/c_{\mathrm{A,max}}}\,\exp\bigl(0.02(T_{\mathrm{L}} - 330\,\mathrm{K})\bigr)$, $c_{\mathrm{A,max}}$ the substrate concentration of the full charge (1.5 to about 3) |
| Form M | Absorption of the oxidant in each cell times $\hat{\lambda}(c_{\mathrm{A}}, T_{\mathrm{L}}) > 0$; the learner gives $\ln \hat{\lambda}$; training target: $\ln E$ |
| Form D | Absorption of the oxidant in each cell plus $\hat{d}(c_{\mathrm{A}}, T_{\mathrm{L}})\,V_{\mathrm{L}}/N$; training target: difference of the absorption of the virtual plant and of the reference model per liquid volume |
| Training data | Standard operation (factor 1 on $k_L a_i$), or standard operation and operation with factor 0.03 |
| Noise | 1% or 5%: added to $\ln E$ for M, relative to the training target for D |
| Learners | Quadratic polynomial in $(c_{\mathrm{A}}, T_{\mathrm{L}})$ by least squares, or one hidden layer of six tanh units with L2 weight $10^{-4}$ |
| Saturation | Learner output kept by tanh within the range of the training targets widened by a factor 1.1 |
| Corrections M1–M6 and D1–D6 | 1: (standard, 1%, polynomial); 2: (standard, 5%, polynomial); 3: (both, 1%, polynomial); 4: (both, 5%, polynomial); 5: (standard, 1%, network); 6: (both, 5%, network) |

Table S14 Range of the 13 quantities received by the absorption equation in the solvability-range test, from the settings of the device and operation only.

| Quantity | Lower and upper bounds |
|---|---|
| Oxidant sparging flow rate | 0.9 and 1.1 times the set point |
| Liquid volume | 0.9 times the charged volume; 0.9 times the vessel volume |
| Bubble pressure | Atmospheric; 1.1 times (back pressure of the vent + hydrostatic head of a full vessel) |
| Liquid temperature | Charge temperature; heating-medium temperature + 15 K |
| Concentrations of A, P, B | 0; all of the charged substrate in the liquid as A, P, or B at the smallest liquid volume |
| Concentration of O | 0; saturation at the largest bubble pressure |
| Henry coefficients of A, O, P, B | 0.9 times the smallest and 1.1 times the largest value over the liquid-temperature range |
| Factor on $k_L a_i$ | 0.2; 1.1 (points spaced on a log scale); the agitation heat and the heat-transfer coefficient kept at their set-point values |

Table S15 Settings of Algorithm 1 in the example.

| Item | Setting |
|---|---|
| Points | $N_{\mathrm{in}} = 10^4$ Latin-hypercube points inside the range and $N_{\mathrm{face}} = 400$ on each of the 26 faces, all satisfying the boiling inequality of the feed step; the face at the lower bound of the bubble pressure and the faces at the upper bounds of the concentrations of O and B hold only 207, 1, and 0 such points |
| Newton's method | On all points at once, cell by cell; at most 60 iterations; converged when the residual is below $10^{-12}$ times the scale of the cell flows |
| Least squares | Accepted when the residual is below $10^{-9}$ times the scale |
| Uniqueness and regularity | First $N_{\mathrm{u}} = 500$ points, $N_{\mathrm{s}} = 20$ random starts; another solution when a start converges more than $10^{-7}$ times the scale away; smallest singular value of the equilibrated cell Jacobian recorded (at least $1.2 \times 10^{-3}$ for every pair, and therefore any $\varepsilon \leq 10^{-3}$ gives the same outcome) |
| Order | Uniqueness verified only when every point is solved |
| Second step | One integration at the standard operating condition; 60 states evenly spaced in the sequence of absorption solves of the feed step with bubbles; at each state the corrected equations solved again with the oxidant sparging flow rate at 7 values evenly spaced over 0.9–1.1 times its set point and the factor on $k_L a_i$ at 121 values evenly spaced on a log scale over 0.2–1.1, the other 11 quantities kept at the state; when some point fails, one more integration at the operating condition of the middle failing point in the order of states, flow rates, and factors |
| Computer | 12 cores, 12 parallel processes, Python and SciPy |

Table S16 Property constants of the three components in the batch-distillation computations, set as values of the virtual plant. Vapor pressure: $\log_{10}(p^{\text{sat}}/\text{mmHg}) = A - B/(T/^{\circ}\text{C} + C)$; latent heats are constant at the normal boiling point; molar volumes in the Wilson equation are molar mass over density.

| | cyclohexane (1) | n-heptane (2) | toluene (3) |
|---|---|---|---|
| Antoine $A$ | 6.84130 | 6.89677 | 6.95464 |
| Antoine $B$ | 1201.53 | 1264.90 | 1344.80 |
| Antoine $C$ | 222.65 | 216.54 | 219.48 |
| Normal boiling point from the Antoine equation [K] | 353.88 | 371.58 | 383.78 |
| Latent heat of vaporization [kJ/mol] | 29.97 | 31.77 | 33.18 |
| Liquid heat capacity [J/(mol K)] | 156 | 224 | 157 |
| Liquid density at 25 °C [$\text{kg/m}^3$] | 774 | 680 | 867 |
| Molar mass [kg/kmol] | 84.16 | 100.20 | 92.14 |

Wilson parameters of the data-generating column of Section 5.4 of the main paper, $(g_{ji} - g_{ii})$ and $(g_{ij} - g_{jj})$ in cal/mol for the pairs $(i, j)$: (1,2) 46 and 13; (1,3) $-64$ and 292; (2,3) 70 and 180 (Table 1 in Nagata, 1973, fitted at 760 mmHg).


\end{document}

%% file: thmstyle_en.tex
\newtheoremstyle{jthm}%
  {0.6\baselineskip}{0.6\baselineskip}%
  {\normalfont}%
  {}%
  {\bfseries}%
  {.}%
  {.5em}%
  {\thmname{#1}\thmnumber{ #2}\thmnote{ (#3)}}%
\newtheoremstyle{jrem}
  {0.4\baselineskip}{0.4\baselineskip}
  {\normalfont}{}{\bfseries}{.}{.5em}
  {\thmname{#1}\thmnumber{ #2}\thmnote{ (#3)}}

\theoremstyle{jthm}
\newtheorem{axiominner}{Axiom}
\newenvironment{axiom}[2]{\renewcommand{\theaxiominner}{#1}\begin{axiominner}[#2]}{\end{axiominner}}

\newtheorem{lemma}{Lemma}
\newtheorem{theorem}{Theorem}
\newtheorem{corollary}{Corollary}%

\newtheorem{definition}{Definition}
\theoremstyle{jrem}

\crefformat{axiominner}{#2#1#3}
\crefrangeformat{axiominner}{#3#1#4--#5#2#6}
\crefmultiformat{axiominner}{#2#1#3}{ and~#2#1#3}{, #2#1#3}{, and~#2#1#3}
\crefformat{invariant}{Invariant~#2#1#3}
\crefrangeformat{invariant}{Invariants~#3#1#4--#5#2#6}
\crefmultiformat{invariant}{Invariants~#2#1#3}{ and~#2#1#3}{, #2#1#3}{, and~#2#1#3}
\crefformat{lemma}{Lemma~#2#1#3}
\crefmultiformat{lemma}{Lemmas~#2#1#3}{ and~#2#1#3}{, #2#1#3}{, and~#2#1#3}
\crefformat{theorem}{Theorem~#2#1#3}
\crefrangeformat{theorem}{Theorems~#3#1#4--#5#2#6}
\crefmultiformat{theorem}{Theorems~#2#1#3}{ and~#2#1#3}{, #2#1#3}{, and~#2#1#3}
\crefformat{bacccond}{Definition~\ref*{def:bacc}~(#2#1#3)}
\crefrangeformat{bacccond}{Definition~\ref*{def:bacc}~(#3#1#4)--(#5#2#6)}
\crefmultiformat{bacccond}{Definition~\ref*{def:bacc}~(#2#1#3)}{ and~(#2#1#3)}{, (#2#1#3)}{, and~(#2#1#3)}
\crefformat{tablecond}{Definition~\ref*{def:bacc-table}~(#2#1#3)}
\crefrangeformat{tablecond}{Definition~\ref*{def:bacc-table}~(#3#1#4)--(#5#2#6)}
\crefmultiformat{tablecond}{Definition~\ref*{def:bacc-table}~(#2#1#3)}{ and~(#2#1#3)}{, (#2#1#3)}{, and~(#2#1#3)}
\crefformat{corollary}{Corollary~#2#1#3}
\crefrangeformat{corollary}{Corollaries~#3#1#4--#5#2#6}
\crefmultiformat{corollary}{Corollaries~#2#1#3}{ and~#2#1#3}{, #2#1#3}{, and~#2#1#3}
\crefformat{proposition}{Proposition~#2#1#3}
\crefrangeformat{proposition}{Propositions~#3#1#4--#5#2#6}
\crefmultiformat{proposition}{Propositions~#2#1#3}{ and~#2#1#3}{, #2#1#3}{, and~#2#1#3}
\crefformat{definition}{Definition~#2#1#3}
\crefrangeformat{definition}{Definitions~#3#1#4--#5#2#6}
\crefmultiformat{definition}{Definitions~#2#1#3}{ and~#2#1#3}{, #2#1#3}{, and~#2#1#3}
\crefformat{remark}{Remark~#2#1#3}
\crefformat{figure}{Fig.~#2#1#3}
\crefmultiformat{figure}{Figs.~#2#1#3}{ and~#2#1#3}{, #2#1#3}{, and~#2#1#3}
\crefrangeformat{figure}{Figs.~#3#1#4--#5#2#6}%
\crefformat{table}{Table~#2#1#3}
\crefmultiformat{table}{Tables~#2#1#3}{ and~#2#1#3}{, #2#1#3}{, and~#2#1#3}
\crefrangeformat{table}{Tables~#3#1#4--#5#2#6}%
\crefformat{section}{Section~#2#1#3}
\crefformat{subsection}{Section~#2#1#3}
\crefformat{subsubsection}{Section~#2#1#3}
\crefmultiformat{section}{Sections~#2#1#3}{ and~#2#1#3}{, #2#1#3}{, and~#2#1#3}
\crefmultiformat{subsection}{Sections~#2#1#3}{ and~#2#1#3}{, #2#1#3}{, and~#2#1#3}
\crefmultiformat{subsubsection}{Sections~#2#1#3}{ and~#2#1#3}{, #2#1#3}{, and~#2#1#3}
\crefformat{equation}{Eq.~#2(#1)#3}
\crefrangeformat{equation}{Eqs.~#3(#1)#4--#5(#2)#6}
\crefmultiformat{equation}{Eqs.~#2(#1)#3}{ and~#2(#1)#3}{, #2(#1)#3}{, and~#2(#1)#3}
\crefformat{appendix}{#2#1#3}
\crefformat{subappendix}{#2#1#3}
\crefformat{subsubappendix}{#2#1#3}
\crefmultiformat{subappendix}{#2#1#3}{ and~#2#1#3}{, #2#1#3}{, and~#2#1#3}

\newcommand{\proj}{\operatorname{proj}}
\newcommand{\dd}{\mathrm{d}}
\newcommand{\Split}{\Theta}%
\newcommand{\Real}{\mathbb{R}}
\newcommand{\Rch}{\mathrm{ch}}%
\newcommand{\Rtf}{\mathrm{tf}}%
\newcommand{\Rtp}{\mathrm{tp}}%
\newcommand{\rl}[1]{\textit{#1}}%
\newcommand{\Rcv}{\mathrm{cv}}%
\newcommand{\Rmp}{\mathrm{mp}}%
\newcommand{\RacM}{\mathrm{ac}_{M}}%
\newcommand{\RacH}{\mathrm{ac}_{H}}%
\newcommand{\prov}{\operatorname{prov}}%
\newcommand{\unit}{\operatorname{vol}}%
\newcommand{\kind}{\operatorname{cls}}%
\newcommand{\tot}{\mathcal{A}}%
\newcommand{\req}{\operatorname{req}}%
\newcommand{\dst}{\operatorname{dst}}%
\newcommand{\true}{\mathrm{true}}
\newcommand{\model}{\mathrm{model}}
\crefformat{algorithm}{Algorithm~#2#1#3}%
\crefmultiformat{algorithm}{Algorithms~#2#1#3}{ and~#2#1#3}{, #2#1#3}{, and~#2#1#3}

%% file: abstract.tex
\begin{abstract}
Hybrid models of multi-mode batch processes are rebuilt and re-analyzed whenever a constitutive equation is swapped or a correction relearned, because solvability is a property of the whole system of equations.
We propose a solvable-by-construction (SbC) reference architecture under which such changes become reconfigurations.
Before any model is written, its interface table orders seven roles so that phase equilibria are solved first and the rate-determining roles never depend on one another in a cycle.
Conservation laws are confined to the balance roles, and corrections to rates, fluxes, and coefficients.
No learned correction can therefore alter a phase equilibrium or break a balance.
Under stated assumptions, we prove that solvability composes: if each role is uniquely and regularly solvable over its range, every assembled mode is index 1 with a unique solution.
If an equation swap or a correction relearning leaves a role's range unchanged, whole-model analysis therefore reduces to verifying the solvability of that role alone.
In a semi-batch oxidation, this verification found, without simulating the model, every relearned correction that would make the model unsolvable in operation, including those missed by simulations at chosen conditions.
Layered on existing modeling tools, SbC shifts the maintenance of hybrid batch-process models from rebuilding to reconfiguration.
\end{abstract}

%% file: sec1.tex
\section{Introduction}\label{sec:1}

In multi-product batch production, the same reactor or distillation column makes different product grades by switching between operating steps such as heating, reaction, and distillation according to a recipe.
Models of the physics and chemistry inside the equipment supply the predictions for real-time optimization and run-to-run control between batches \citep{bonvin2006,chachuat2009}, and a digital twin keeps updating such a model with operating data \citep{wright2020}.
Because first-principles models rest on balances and thermodynamics, their predictions stay physically consistent when recipes or operating conditions change.
Phenomena such as fouling of heat-transfer surfaces and catalyst deactivation, however, cannot be fully written as equations, and a mismatch with the plant remains.
Multivariate statistical models built only from measurements \citep{nomikos1994,flores2003} capture the mismatch but cannot be used outside the recipes and equipment they learned.
Hybrid models combining the two are therefore sought as elements of digital twins \citep{vonstosch2014,sansana2021,rasheed2020,bradley2022}.
In design and analysis, experts resolve phenomena in detail with general-purpose tools such as gPROMS \citep{barton1994} and Modelica \citep{fritzson1998}, whereas in operation plant engineers who are not modeling experts keep using the same model as product grades and equipment change \citep{foss1998,pantelides2013}.
In a 1000-grade plant the author worked with, the grade changes every week, and the model for the new grade must be usable by the next batch.

In practice, models are rebuilt whenever the product grade or equipment changes \citep{pantelides2013,otsu2026,ishitobi2023}.
Simulation programs often code constitutive equations such as reaction-rate expressions and heat-transfer correlations directly in the function integrating the material and energy balances (conservation laws), and swapping them per grade or equipment therefore rewrites the balance calculations too.
For the rewritten model, the calculation of state-variable values consistent with the equations at a switch between operating steps (consistent initialization) often fails to converge \citep{gopal1998,casella2021}, and in equation-oriented tools initialization takes up to 20\% of a project's effort \citep{pantelides2013}.
Equations imposing equilibrium also often leave the model unsolvable by general-purpose integrators.
Because corrections are embedded in the same program, they cannot be carried over to another grade.
When the engineer in charge swaps an equation or correction for accuracy, the calculation may stop or the balances break in part of the operating range, unnoticed until the assembled model is simulated and verified at each operating condition.
These difficulties raise three questions: how to divide a model so that only constitutive equations are swapped (\emph{division}), whether the assembled model stays solvable after swapping, including switches between operating steps (\emph{solvability}), and where to place corrections so that relearning them keeps the balances intact and the model solvable (\emph{placement}).

This paper poses these questions for multi-mode DAE models of batch and semi-batch processes used repeatedly in operation.
Such a model consists of finitely many well-mixed compartments (including stages), and the process control system switches its operating steps and makes phases appear or disappear.
Relations treated as instantaneous, such as phase equilibrium and quasi-steady relations, are assumed to be uniquely determined by the current holdups, history quantities, and inputs.

Equation-oriented languages and the construction rules placed on top of them address the division and solvability questions.
A model can be divided into components by sorting its equations into balance, constitutive, and constraint types \citep{marquardt1996,bogusch1997,gilles1998,mangold2002} or by ontologies \citep{marquardt2010,preisig2021}.
The Modelica Standard Library \citep{franke2009} and IDAES \citep{lee2021} supply balance components with swappable constitutive equations.
For the solvability question, modeling tools obtain the structural index of each assembled model by structural analysis \citep{pantelides1988,pryce2001,unger1995} and index reduction \citep{mattsson1993} and test the Jacobian for nonsingularity at the computed points.
Modelica 3.0 \citep{olsson2008} requires each component to have equal numbers of equations and unknowns, and \citet{benveniste2023} test whether the Jacobian's nonzero pattern of each component assigns an unknown to each equation.
\citet{westerweele2003} restricts the states to conserved quantities, guaranteeing structural index 1 by assembly \citep[see also][]{westerweele1999}.
Switches at which a phase appears are handled by nonsmooth DAEs \citep{sahlodin2016}, by reformulations that avoid consistent initialization \citep{kroner1997}, and the theory of DAEs with switching \citep{barton1994,mehrmann2009}.
The placement question is addressed by serial hybrid modeling \citep{psichogios1992}, which passes rates output by learners to the balances, and by incremental identification \citep{brendel2006,kahrs2008,srinivasan2012,caspari2026}, which back-calculates fluxes or coefficients from the balances and measurements before fitting learners.
Both preserve the balances of the states, whereas parallel hybrid modeling \citep{vonstosch2014,thompson1994}, universal differential equations \citep{rackauckas2020}, and physics-informed neural networks \citep{raissi2019} leave the balances to where the learner is placed or how the loss is weighted.

Existing solvability analyses examine either the structure alone or one assembled model with its coefficient values.
Structural analysis, its component-wise variants, and Westerweele's restriction examine the structure alone and therefore cannot show that the Jacobian is nonsingular.
Modeling tools can show that the Jacobian of one assembled model is nonsingular, because they evaluate it with the coefficient values at the points they compute.
Engineers likewise verify that model by simulating it at each operating condition.
However, because solvability is a property of the whole system of equations, the whole model must be verified again after every equation swap or correction relearning.
With grades changing every week, this verification falls to plant engineers who are not modeling experts and must be finished before the next batch.

\input{tab_prior}
For these batch-process models, this paper aims to ensure that, after each swap or relearning, only the changed equation needs its solvability range verified.
To this end, we propose the solvable-by-construction (SbC) architecture, which sorts the equations of a model into seven roles and fixes the directions of the quantities passed between the roles before any model is written.
The roles and the directions stay the same in every target model, and models differ only in their role equations, settings, and corrections.
The architecture sets the directions so that the phase state receives no outputs of constitutive equations and the roles that determine rates pass no quantities around a cycle.
The roles are therefore solved in the same order in every model.
Two restrictions are then imposed.
The first restricts state variables (quantities tracked by time derivatives) to holdups (including temperature in place of energy) and to distributions and history variables such as catalyst activity and fouling of heat-transfer surfaces. All other quantities, equilibrium included, are computed algebraically at each time.
The second restricts corrections to reaction rates, fluxes, and coefficients, never placing them anywhere in the conservation-law or phase-equilibrium equations.

Because the roles are solved in this fixed order, the engineer needs to show only that the equations of each role have exactly one solution with a nonsingular Jacobian over the range of the quantities they receive.
Every assembled model is then index 1 in each operating step over that range.
The phase-equilibrium calculation depends on no correction, and, as in existing rules \citep{lee2021,westerweele2003,preisig2010}, the balances are preserved by construction under any correction.
The range of the received quantities acts as the tolerance of an interchangeable component: equations solvable over the same range can be interchanged without verifying the range again.

The contributions of this paper to multi-product batch operation are as follows:
\begin{itemize}[leftmargin=2.4em]
\item \textbf{Predictions through phase appearance}
Within a batch, a model that merges the phases in equilibrium keeps computing across switches where a phase appears or a feed starts, without re-solving for the state.
Models in which equilibrium raises the index also take this form, with the same solution, once both phases share one compartment.
\item \textbf{Relearning that keeps unmeasured totals correct}
After each batch, corrections relearned from measurements alone by regression or trajectory fitting keep the component and energy totals correct.
Product amounts can therefore be decided from the relearned model.
\item \textbf{Corrections screened without simulation}
Before the next batch, the engineer decides whether to adopt a relearned correction by solving only the corrected equation over the range it receives, and integrates the assembled model only if the corrected equation is not uniquely and regularly solvable somewhere in this range.
\item \textbf{Grade changeovers by swapping equations}
At a changeover, an equilibrium or rate equation is swapped and its coefficients refitted, and only the swapped equation needs its solvability range verified.
\end{itemize}

Like the prior work in \cref{tab:prior}, the SbC architecture is a reference architecture \citep{angelov2009} placed on top of languages such as Modelica and gPROMS.
\cref{tab:prior} compares it with the prior work, together with the results and applications supporting swapping and relearning.

Our earlier work wrote the fixed parts of a batch-process model as first-principles equations and the parts needing tuning as machine learning \citep{ishitobi2023}, and a follow-up conference paper (in Japanese) \citep{otsu2026} implemented a platform that assembles such components and corrects physical properties while keeping the balances.
This paper gives the architecture this platform presupposes, with its guarantees.

The rest of this paper is organized as follows.
\cref{sec:2} defines the target model (\cref{def:model}) and the Axioms A1 and A2 imposed on it; \cref{sec:3} defines the rules allocating equations to roles (the SbC architecture, \cref{def:bacc}); \cref{sec:4} presents the results supporting each contribution, with proofs in Appendix A.
\cref{sec:5} confirms each contribution on two processes, and \cref{sec:7} concludes with the scope of the guarantees and extensions.

%% file: tab_prior.tex
\begin{table}[tp]
\centering
\scriptsize
\caption{Requirements met for every model built by each convention. S: solvability of assembled models, also after swapping constitutive equations or relearning corrections. L: learning corrections from data.}%
\label{tab:prior}
\setlength{\tabcolsep}{1.6pt}
\newcommand{\tpY}{\checkmark}\newcommand{\tpN}{$\times$}\newcommand{\tpZ}{--}\newcommand{\tpB}{$\pmb{\checkmark}$}
\newcommand{\tpH}[1]{\rotatebox{90}{#1}}
\begin{tabularx}{\columnwidth}{@{}l>{\raggedright\arraybackslash}Xccccccc@{}}
\toprule
& Requirement & \tpH{Modelica.Fluid} & \tpH{IDAES} & \tpH{Nonsmooth DAE} & \tpH{Westerweele} & \tpH{Serial hybrid} & \tpH{Extent-based} & \tpH{SbC} \\
\midrule
S & Structurally index 1 by construction & \tpN & \tpN & \tpN & \tpY & \tpZ & \tpZ & \tpY \\
& Equation count verified once per component & \tpY & \tpN & \tpZ & \tpY & \tpZ & \tpZ & \tpY \\
& Solvability verified once per component & \tpN & \tpN & \tpN & \tpZ & \tpZ & \tpZ & \tpB \\
& Phase equilibria independent of corrections & \tpN & \tpN & \tpZ & \tpN & \tpN & \tpY & \tpY \\
& Only the relearned component re-verified & \tpN & \tpN & \tpZ & \tpZ & \tpZ & \tpN & \tpB \\
\addlinespace
L & Phase-equilibrium mismatch reduced by refitting equations to data & \tpY & \tpY & \tpZ & \tpY & \tpY & \tpZ & \tpY \\
& Measurements to separate corrections stated & \tpZ & \tpZ & \tpZ & \tpZ & \tpN & \tpY & \tpZ \\
& Unknown stoichiometry identified & \tpZ & \tpZ & \tpZ & \tpZ & \tpY & \tpY & \tpZ \\
\bottomrule
\multicolumn{9}{@{}p{\columnwidth}@{}}{\checkmark: holds for every model; $\times$: verified after each model is assembled; --: not addressed (left to the language or other conventions). The first two columns include the language and the general library they build on.}
\end{tabularx}
\end{table}

%% file: sec2.tex
\section{System context and the target models}\label{sec:2}

\subsection{Digital-twin structure and the boundary of this paper}\label{sec:2.1}

\begin{figure}[tb]
\centering
\includegraphics[width=\columnwidth]{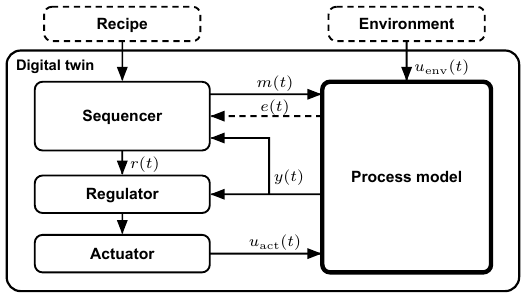}
\caption{Structure of the digital twin; $r$ denotes the setpoints of each operating step.}
\label{fig:1}
\end{figure}

To locate where rebuilding occurs, \cref{fig:1} divides the digital twin into four elements.
The \textbf{sequencer} manages the progress through the operating segments written in a recipe and decides which segment is active.
These segments are called \textbf{operating steps}, for example heating, reaction, and devolatilization in a reactor, or total reflux and distillate withdrawal in a distillation column.
The \textbf{regulator} executes the control laws for the setpoints of each operating step received from the sequencer.
The \textbf{actuator} passes the control-law outputs to the equipment as valve openings or rotational speeds.
The \textbf{process model} solves the physics and chemistry inside the equipment and returns the quantities that would be measured.
The sequencer, regulator, and actuator are collectively called the \textbf{process control system}.

Rebuilding occurs on the process-model side, and this paper treats that side alone.
The sequencer is standardized as procedural control in ISA-88 (IEC 61512), and the regulator and actuator as basic control in the same standard \citep{iec61512}.
A change of product grade or equipment therefore alters mainly the recipe and the control setpoints of the process control system.

Four signals enter or leave the process model.
The \textbf{mode} $m(t)$ is a discrete signal from the sequencer indicating the active operating step.
An operating step is a set of ISA-88 phases running simultaneously in one unit.
The input $u(t)$ is a continuous signal of two kinds.
The manipulated input $u_{\mathrm{act}}$ comes from the regulator and actuator and includes feed flow rates, the jacket inlet temperature, pressure set points, and the agitator speed.
The boundary input $u_{\mathrm{env}}$ comes from outside the twin and includes cooling-water and ambient temperatures.
The measurement $y(t)$, returned by the process model, comprises the quantities that would be measured.
The \textbf{event indicator} $e(t)$, also returned by the process model, is a feature for deciding switches between operating steps, corresponding to feature tags (e.g., target viscosity reached, holdup vanished) that a distributed control system builds from measurements and monitors.

The process model consists of a physical model and \textbf{data-driven corrections} (hereafter \textbf{corrections}), which are learned from operating data and compensate for phenomena that the physical model cannot fully write as equations, such as fouling, catalyst deactivation, and mass transfer.
These phenomena drift from batch to batch, and corrections are therefore relearned after each batch and at each grade change.
This paper treats the placement of corrections in the physical model, not in the measurement equations, and the construction of their training data from measurements.
We leave two tasks to existing learning methods such as incremental identification \citep{caspari2026} and the extent-based method \citep{srinivasan2012}: estimating coefficients that cannot be back-calculated directly from measurements, and identifying which constitutive equation differs from the plant.

\subsection{Example (batch distillation)}\label{sec:2.2}\label{sec:2.2.ex1}

This paper treats a process model as a semi-explicit DAE in each mode with linear maps transferring the solution at switching times.
Example 1, with phase equilibrium against a holdup-free vapor phase and a receiver appearing at a switch, shows this treatment to be natural for batch-equipment physics.
Other examples are given in \cref{sec:5} and in the Supplementary Material (Section~S1.1).

\begin{figure}[tp]
\centering
\includegraphics[width=\linewidth]{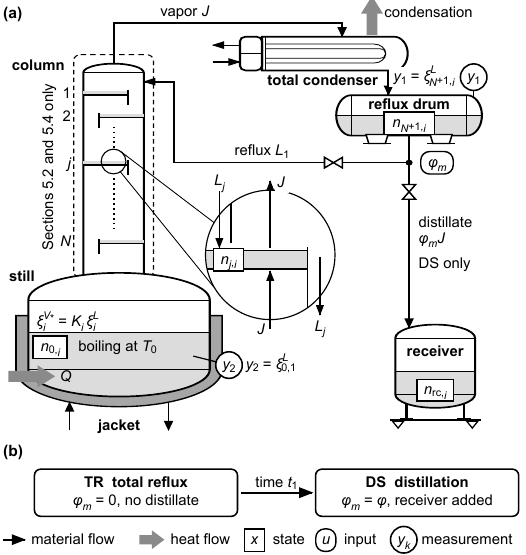}
\caption{Batch distillation of Example~1 and \cref{sec:5}: (a) equipment and variables in the distillate-withdrawal step; (b) operating steps and the switching time. Symbols and the measurements $y_1$, $y_2$ follow \cref{sec:5}, whereas Example~1 measures $y$ in \cref{eq:E8}.}
\label{fig:ex1}\label{fig:proc-column}
\end{figure}

Consider binary batch distillation in a jacket-heated still with total condenser, reflux drum, and receiver.
Example 1 excludes the stages in the dashed box of \cref{fig:ex1}.
The mixture has two components, indexed by $i\in\{1,2\}$.
The still pressure $p$ is constant, and the still-liquid energy balance is treated as quasi-steady.
This approximation neglects the sensible heat of the still-liquid temperature change and therefore gives a solution different from that of the differential energy balance.
The still vapor phase and the total condenser have zero holdup.
The condensate therefore enters the drum directly.
At time $t_1$, the sequencer switches the column from total reflux ($\mathrm{TR}$) to distillate withdrawal ($\mathrm{DS}$).
The distillate fraction $\varphi$ is the fraction of the drum outflow sent to the receiver.
Its value in mode $m$, written $\varphi_m$, is $\varphi_{\mathrm{TR}}:=0$ and $\varphi_{\mathrm{DS}}:=\varphi$.
The equations are as follows.
\begin{align}
&\xi_i^{L}=\frac{n_i^{L}}{\sum_j n_j^{L}},\qquad \xi_{\mathrm{dr},i}=\frac{n_{\mathrm{dr},i}}{\sum_j n_{\mathrm{dr},j}}, \etag\label{eq:E1}\\
&0=\sum_i K_i\,\xi_i^{L}-1, \etag\label{eq:E2}\\
&K_i=\frac{p_i^{\mathrm{sat}}(T)}{p},\qquad \xi_i^{V*}=K_i\,\xi_i^{L}, \etag\label{eq:E3}\\
&Q=U A_{\mathrm{jk}}\,(T_{\mathrm{jk}}-T), \etag\label{eq:E4}\\
&J=\frac{Q}{\sum_i \xi_i^{V*}\,\Delta H_i}, \etag\label{eq:E5}\\
&J_i^{V}=J\,\xi_i^{V*},\qquad J_i^{\mathrm{rf}}=(1-\varphi_m)\,J\,\xi_{\mathrm{dr},i},\notag\\
&J_i^{\mathrm{ds}}=\varphi_m\,J\,\xi_{\mathrm{dr},i}, \etag\label{eq:E6}\\
&\dot n_i^{L}=-J_i^{V}+J_i^{\mathrm{rf}},\qquad \dot n_{\mathrm{dr},i}=J_i^{V}-J_i^{\mathrm{rf}}-J_i^{\mathrm{ds}},\notag\\
&\dot n_{\mathrm{rc},i}=J_i^{\mathrm{ds}}\ (\mathrm{DS}\ \text{only}),\notag\\
&\mathcal{C}_{\mathrm{jk}}\,\dot T_{\mathrm{jk}}=q_{\mathrm{jk}}-Q, \etag\label{eq:E7}\\
&y=(T,\,T_{\mathrm{jk}})\ (\mathrm{TR}),\notag\\
&y=\Bigl(T,\,T_{\mathrm{jk}},\,\sum_i n_{\mathrm{rc},i}\Bigr)\ (\mathrm{DS}), \etag\label{eq:E8}\\
&\mathcal{T}_1\colon (n^{L},\,n_{\mathrm{dr}},\,T_{\mathrm{jk}})\mapsto(n^{L},\,n_{\mathrm{dr}},\,0,\,0,\,T_{\mathrm{jk}}). \etag\label{eq:E9}
\end{align}
\cref{eq:E1} gives the still and drum liquid mole fractions.
The bubble-point condition in \cref{eq:E2} fixes the still temperature $T$.
In \cref{eq:E3}, $K_i$ is the equilibrium ratio (K value), $p_i^{\mathrm{sat}}$ the vapor pressure of component $i$, and $\xi_i^{V*}$ the equilibrium vapor mole fraction.
\cref{eq:E4} gives the heat flux $Q$ from the jacket to the still liquid, where $U$ is the overall heat-transfer coefficient and $A_{\mathrm{jk}}$ the heat-transfer area.
\cref{eq:E5} divides $Q$ by the latent heats $\Delta H_i$ to give the vapor flow rate $J$.
\cref{eq:E6} gives the component vapor, reflux, and distillate flow rates.
\cref{eq:E7} balances the component amounts $n_i^{L}$, $n_{\mathrm{dr},i}$, $n_{\mathrm{rc},i}$ of the still, drum, and receiver liquids and the jacket temperature $T_{\mathrm{jk}}$, where $\mathcal{C}_{\mathrm{jk}}$ is the heat capacity of the jacket and $q_{\mathrm{jk}}$ its heating rate.
\cref{eq:E9}, the transfer at $t_1$, adds zero receiver amounts.
The input is $u=(q_{\mathrm{jk}},\varphi,p)$.

\subsection{Equations within each mode}\label{sec:2.inmode}

\subsubsection{Equations and variables}\label{sec:2.2.eq}
Within mode $m(t)$, the process model obeys the following semi-explicit DAE.
\begin{subequations}\label{eq:dae}
\begin{align}
\dot x &= f_m(x,z,u), \label{eq:dae-a}\\
0 &= g_m(x,z,u), \label{eq:dae-b}\\
y &= h_m(x,z,u). \label{eq:dae-c}
\end{align}
\end{subequations}
The model is written per compartment.
A \textbf{compartment} is a zero-dimensional region treated as perfectly mixed, either a phase or a space on the \textbf{equipment side}, which is the non-fluid equipment such as jackets, condensers, and agitator shafts.
Whatever lies in no compartment of the model is the \textbf{outside of the system}.
Because models for operation need only per-compartment values, distributions in columns and bubble columns are written as chains of stage or bubble-phase compartments.

The \textbf{state variables} $x=(x_M,x_H,x_D)\in\Real^{n_x}$ (differential variables) are the variables whose time derivatives appear in \cref{eq:dae-a}.
Here $x_M$ is the amount of each of the $n_c$ modeled components in each compartment, and $x_H$ is the energy of each compartment or of the equipment side, or the temperature in its place.
The amounts and the energy are conserved quantities.
$x_D$ comprises the distribution and history variables, which carry no conserved quantity, e.g., moments of a molecular-weight distribution, catalyst activity, and fouling factors.
The \textbf{algebraic variables} $z\in\Real^{n_z}$ are the remaining variables of \cref{eq:dae}, which appear without time derivatives \citep{brenan1996}.
The input $u\in\mathcal{U}\subset\Real^{n_u}$ comprises the manipulated and boundary inputs, given from outside as functions of time, and $y$ comprises the quantities that would be measured, such as temperature, pressure, and flow rate.
\Cref{eq:dae-a} consists of the balance ODEs and the ODEs of $x_D$, \cref{eq:dae-b} of the algebraic equations for intensive quantities, equilibria, and constitutive relations, and \cref{eq:dae-c} of the measurement equations.
Momentum balances are not solved.
Pressure follows from the gas-phase equation of state, and hydraulic correlations, such as those for weir overflow, stage pressure drop, and agitator power, are algebraic equations in \cref{eq:dae-b}.

Example 1 has the state variables $x_M=(n^{L},n_{\mathrm{dr}},n_{\mathrm{rc}})$, the component amounts of the still, drum, and receiver liquids, and $x_H=T_{\mathrm{jk}}$.
The number of state variables is $n_x=5$ at total reflux and $n_x=7$ in distillate withdrawal, where the receiver adds its two component amounts.
The $n_z=17$ algebraic variables are determined by \crefrange{eq:E1}{eq:E6}.
\Cref{eq:E2} determines the still temperature $T$, and each of the other equations determines the variable on its left-hand side.

Since conservation laws are written per compartment, each state variable of mode $m$ belongs to an element of a finite set $\Pi_m$.
An element of $\Pi_m$, called a \textbf{balance volume} \citep{hangos2001}, is either a compartment or several compartments in equilibrium combined into one.
Each state-variable entry is assigned one balance volume and one \textbf{quantity class}, namely the amount of component $i$ ($i=1,\dots,n_c$), energy, temperature, or a distribution or history variable.
\Cref{def:units} in the appendix defines this \textbf{volume--class assignment} formally.

\subsubsection{Two-way split of the algebraic quantities}\label{sec:2.2.split}
Once the phase-state quantities are solved simultaneously, the remaining algebraic equations of Example 1 can be solved one by one.
We split the algebraic variables into two parts, $z_S$ and $z_\Phi$, with $z=(z_S,z_\Phi)$, and the algebraic equations into a set $g_S$ with as many equations as $z_S$ and the remaining equations.
The split requires only that $g_S$ does not contain $z_\Phi$ as an argument.
We write the remaining equations as $z_\Phi=\Phi_m(x,z_S,z_\Phi,u)$.
An equation given in residual form, $0=g_\Phi(x,z_S,z_\Phi,u)$, takes this form with $\Phi_m:=z_\Phi-g_\Phi$.
\Cref{eq:dae-b} then becomes
\begin{subequations}\label{eq:alg}
\begin{align}
0 &= g_S(x,z_S,u), \label{eq:alg-S}\\
z_\Phi &= \Phi_m(x,z_S,z_\Phi,u). \label{eq:alg-Phi}
\end{align}
\end{subequations}
In Example 1, the split $z_S=(\xi^{L},\xi_{\mathrm{dr}},T,K,\xi^{V*})$ and $z_\Phi=(Q,J,J^{V},J^{\mathrm{rf}},J^{\mathrm{ds}})$ meets this requirement.
\Crefrange{eq:E1}{eq:E3}, taken as $g_S$, determine $z_S$ from the state variables and inputs alone.
\Cref{eq:E4,eq:E5,eq:E6} then give $Q$, $J$, and $(J^{V},J^{\mathrm{rf}},J^{\mathrm{ds}})$ in this order.

\subsubsection{Explicit and implicit sets of algebraic equations}\label{sec:2.2.explicit}
Example 1 solves some algebraic equations one at a time and others only together.
A set of algebraic equations is \textbf{explicit} if its equations can be ordered so that each gives one variable of the set from the state variables, the inputs, the variables outside the set, and those given by the preceding equations.
Otherwise the set is \textbf{implicit} (\cref{def:explicit-set}).
An explicit set is solved by evaluating its equations once in this order, and its Jacobian in this order is unit lower triangular and thus nonsingular.
The variables of an implicit set depend on one another and are solved simultaneously, e.g., by Newton's method.

In Example 1, \cref{eq:E1} is explicit, whereas \cref{eq:E2} and the $K_i$ equations of \cref{eq:E3} are implicit because $T$ and $K_i$ depend on each other.

\subsubsection{Domain of the equations and admissible region}\label{sec:2.2.domain}
Example 1's \cref{eq:E1} divides by the total holdup and is thus undefined for an empty still.
The model therefore comes with an open set $\mathcal{O}_m\subset\Real^{n_x}\times\Real^{n_z}\times\mathcal{U}$, the domain of the equations of mode $m$, namely the points satisfying (i)(ii) below and all mode-specific inequalities.
\begin{itemize}[nosep]
\item[(i)] Every phase or compartment of the mode whose composition appears in an equation has positive holdup.
\item[(ii)] Each phase fraction within a set of compartments in instantaneous equilibrium lies in the open interval $(0,1)$.
\end{itemize}
Solutions of mode $m$ lie in the \textbf{admissible region}
\begin{equation}\label{eq:Dm}
D_m:=\{(x,z,u)\in\mathcal{O}_m:\ g_m(x,z,u)=0\},
\end{equation}
the points of $\mathcal{O}_m$ that also satisfy the algebraic equations.
The states and inputs at which these equations have a solution form the projection $\proj_{(x,u)}D_m$ of $D_m$ onto $(x,u)$.
The boundary of $D_m$ consists of the limit points of $D_m$ outside $\mathcal{O}_m$, where an inequality of $\mathcal{O}_m$, such as (i) or (ii), holds with equality.
A switch can start the next mode on the boundary, e.g., when a phase appears.
Points of $D_m$ itself are called interior points of the admissible region.

Example 1's $\mathcal{O}_m$ requires positive still- and drum-liquid component amounts, mole fractions in $(0,1)$, and a boiling still ($Q>0$, $J$ of \cref{eq:E5} positive), plus $\varphi\in(0,1)$ in distillate withdrawal.
The receiver, whose composition appears in no equation, may appear empty at the switch to distillate withdrawal.
Since \cref{eq:E2,eq:E3} set $T$ to the still-liquid boiling point, $\proj_{(x,u)}D_m$ consists of states with positive holdups and jacket temperature $T_{\mathrm{jk}}$ above it.

\subsubsection{Constraint functions and consistent initialization}\label{sec:2.2.constraint}\label{sec:2.2.solution}
If some algebraic equations outnumber the algebraic variables they contain (most simply, one equation containing no algebraic variable), eliminating the algebraic variables leaves an equation $0=\psi(x,u)$ relating only state variables and inputs.
$\psi$ is called a \textbf{constraint function}.
Because $\psi$ contains no algebraic variable, some algebraic variables are fixed only after $\psi$ is differentiated in time.
The DAE then has index 2 or more, where the index is the number of differentiations of the algebraic equations needed to obtain an ODE for all variables \citep{brenan1996}.
The initial values of the state variables must also satisfy $\psi(x,u)=0$ and therefore cannot be chosen freely.
Initial values $x_0$ from which a solution starts are called \textbf{consistent initial values} \citep{brenan1996}.

If Example 1 replaces \cref{eq:E5} with a balance of the still-liquid internal energy $E$ and takes $E$ as a state variable, eliminating $T$ from $0=E-E^{L}(n^{L},T)$ leaves a constraint function of $E$ and $n^{L}$ only.
$T$ can be eliminated because the still pressure $p$ is constant, and \cref{eq:E2} with the $K_i$ of \cref{eq:E3} therefore fixes $T$ by $\xi^{L}$ alone.
This constraint function does not contain the vapor flow rate $J$, but its time derivative does, through $\dot E$ and $\dot n^{L}$.
One differentiation therefore fixes $J$, a second gives $\dot J$, and the index is 2.
Consistent initial values are then confined to $E=E^{L}(n^{L},T(n^{L}))$.
Because calculation cannot start elsewhere, general DAE solvers find consistent initial values by root finding before the calculation and at every switch between operating steps (\textbf{consistent initialization} \citep{brenan1996}).
Example 1 therefore treats the still-liquid energy balance as quasi-steady and fixes $J$ by \cref{eq:E5}.

\subsubsection{Merging and the rate-based form for phases in equilibrium}\label{sec:2.2.merge}
A constraint function also arises when both phases in instantaneous equilibrium keep their amounts as state variables.
For example, if Example 1 takes the still-liquid and still-vapor component amounts as separate state variables and imposes the vapor--liquid equilibrium in \cref{eq:E3}, eliminating algebraic variables leaves $0=\psi(x)$ linking the two phases' component amounts.
This constraint function disappears once the two phases form one balance volume with their total amounts as state variables.

Let $\Pi_{\mathrm{gr}}$ be a set of balance volumes of mode $m$, such as the still liquid and vapor, and $x_{\mathrm{gr}}$ the component amounts and energies of these volumes.
$\Pi_{\mathrm{gr}}$ is said to be \textbf{in equilibrium} if its compartments are linked by algebraic equations $g_{\mathrm{gr}}$ in algebraic variables $z_{\mathrm{gr}}$, the \textbf{equilibrium conditions}, such as equal temperature and pressure and equilibrium-ratio equations.
Its thermal state must be held as energy, not temperature, because temperatures held as states and set equal would form a constraint function.
The \textbf{totals} $x_{\mathrm{tot}}:=\tot(x_{\mathrm{gr}})$ are the component amounts and energy of $\Pi_{\mathrm{gr}}$ as a whole, and the summing map $\tot$ adds $x_{\mathrm{gr}}$ over the compartments for each quantity class.
The \textbf{phase-split map} $\Split$ is the flash calculation \citep{michelsen2007} written as a map.
From $x_{\mathrm{tot}}$ and $u$, the phase-split map returns the phase amounts $x_{\mathrm{gr}}$, which sum to $x_{\mathrm{tot}}$, and the values $z_{\mathrm{gr}}$, which satisfy the equilibrium conditions with $x_{\mathrm{gr}}$.
The phase-split map is required to be $C^1$ on an open domain, to return exactly one solution in $\mathcal{O}_m$ at each point, and to have there a nonsingular Jacobian of the equations it solves with respect to $(x_{\mathrm{gr}},z_{\mathrm{gr}})$.
The \textbf{interphase flux} $J_{\mathrm{gr}}$, the material and energy flux between the phases in equilibrium, has no rate equation and appears only on the right-hand sides of the state equations of $x_{\mathrm{gr}}$.

\textbf{Merging} $\Pi_{\mathrm{gr}}$ makes it one balance volume, the \textbf{merged balance volume}, whose state variables are the totals $x_{\mathrm{tot}}$.
The phase amounts $x_{\mathrm{gr}}$ become algebraic variables, fixed by the added \textbf{total equations} $\tot(x_{\mathrm{gr}})-x_{\mathrm{tot}}=0$ together with the equilibrium conditions.
We write $x_{\mathrm{r}}$, $z_{\mathrm{r}}$, and $g_{\mathrm{r}}$ for the remaining state variables, algebraic variables, and algebraic equations, so that $x=(x_{\mathrm{gr}},x_{\mathrm{r}})$, $z=(z_{\mathrm{gr}},J_{\mathrm{gr}},z_{\mathrm{r}})$, and $g_m=(g_{\mathrm{gr}},g_{\mathrm{r}})$.
Since interphase fluxes do not change the totals, $J_{\mathrm{gr}}$, which no equation determines, drops out of the resulting \textbf{merged model}.
\cref{def:merge} in the appendix gives its variables, equations, and open set $\mathcal{O}'_m$.
In Example 1, merging the still liquid and vapor, with component amounts and total enthalpy as state variables, keeps the same state variables before and after the still starts to boil.

Alternatively, in the \textbf{rate-based form}, the phases of $\Pi_{\mathrm{gr}}$ approach equilibrium at a rate proportional to the deviation rather than instantly, as in material transport from bubbles to liquid.
This form replaces part of the equilibrium conditions, $g_{\mathrm{eq}}=0$, by the rate equation $J_{\mathrm{gr}}=k\,g_{\mathrm{eq}}$ with a real $k>0$ and keeps all other equations and variables.
Its solutions approach those of the merged model as $k$ grows  \citep{kumar1998} (Supplementary Material, Section~S11).

\subsubsection{Closure-affine form}\label{sec:2.2.linear}
The right-hand sides of the balance rows of $x_M$ and $x_H$ sum flows and source terms multiplied by coefficients, as in Example 1's \cref{eq:E7}.
These flows and source terms are either entries of $z_\Phi$, such as fluxes, reaction rates, and heat generation rates of reaction, or boundary flows set by the input $u$.
We group $z_\Phi$ into four blocks $z_{\Phi,R}$ by physical meaning: reaction rates with their heat generation rates, quantities fixed by transport properties and distributions, material fluxes with their enthalpy flows, and heat fluxes.
A coefficient belongs to the block of the equations that use it.
The balance rows are said to have the \textbf{closure-affine form} if they can be written as
\begin{equation}\label{eq:linear-form}
\dot x_{(M,H)} = f_{0,m}(x,z_S,u) + \sum_R B_R(x,z_S,u)\, z_{\Phi,R}.
\end{equation}
Here $f_{0,m}$ collects boundary terms such as feeds whose flow rate the input $u$ sets directly, and the coefficient matrix $B_R$ maps the outputs of block $R$ to the balance rows.
A vent flow rate computed from the valve opening, in contrast, is an entry of $z_\Phi$ and belongs to the second term.
Each entry of $B_R$ is 0 or $\pm1$, marking which output appears in which row, times a stoichiometric coefficient or a temperature- and composition-dependent coefficient such as a reciprocal heat capacity or an enthalpy.
For the block of transport properties and distributions, $B_R$ may be zero, because these quantities affect the balances only as arguments of other constitutive equations.
In Example 1's \cref{eq:E7}, $B_R$ has $\pm1$ in the material-flux columns and $-1/\mathcal{C}_{\mathrm{jk}}$ in the column of the heat flux $Q$, and $f_{0,m}=q_{\mathrm{jk}}/\mathcal{C}_{\mathrm{jk}}$.
The form thus separates what the constitutive equations compute, $z_{\Phi,R}$, from how the balances use it, $B_R$.

\subsection{Multi-mode DAE model}\label{sec:2.multimode}\label{sec:2.2.switch}\label{sec:2.2.model}
The equations of \cref{sec:2.inmode} hold within one operating step, and a switch between steps can change them.
In Example 1, the switch from total reflux to distillate withdrawal adds the receiver and its component amounts.
Each operating step is therefore treated as a mode $m$, a discrete state fixing its equations $(f_m,g_m,h_m,e_m)$, domain $\mathcal{O}_m$, and admissible region $D_m$, and $M$ denotes the finite set of modes.

Phases and compartments that appear or disappear, like the receiver, are likewise handled by mode switches, not as continuous phenomena within one mode.
Writing the disappearance of a phase within one continuous DAE needs complementarity conditions, which make the equations non-smooth where the phase vanishes.
Neither the theory of smooth DAEs nor general-purpose solvers then apply \citep{sahlodin2016}.
Instantaneous additions of material from outside the system, such as seeding, are in contrast written not as switches but as brief feed flow rates in the input $u$.

Over a batch, the mode is piecewise constant on the interval $[0,t_f]$.
With finitely many switching times $0=t_0<t_1<\dots<t_{N_\Gamma}<t_f$, $m_k$ is the mode on $[t_k,t_{k+1})$ ($t_{N_\Gamma+1}:=t_f$).
The sequence $\Gamma=(m_0,t_1,m_1,\dots,t_{N_\Gamma},m_{N_\Gamma})$ of modes and switching times is a \textbf{mode sequence}.
A model with this structure, a sequence of discrete modes with continuous dynamics within each, is called \textbf{multi-mode}, a combined discrete/continuous system in the sense of \citet{barton1994}.

At each switching time $t_k$ of the mode sequence, the calculation passes from mode $m_{k-1}$ to mode $m_k$.
The state variables are carried over as $x(t_k^+)=\mathcal{T}_k x(t_k^-)$ (\textbf{state transfer at switching}), and the algebraic variables are recomputed from \cref{eq:dae-b} of the new mode.
The \textbf{transition map} $\mathcal{T}_k$ is fixed once the engineer decides which new-mode balance volume receives the contents of each old-mode balance volume.
It adds component amounts and energies at each destination, copies temperatures and distribution and history variables, and sets coordinates without a source to 0 (\cref{def:transition} in the appendix).
The post-switch state therefore needs no equation solving.
Because amounts and energies are only added up, the switch also preserves the system-wide amount of each component and the total energy of the balance volumes that hold their thermal state as energy.
A newly appearing balance volume holds its thermal state as energy, because an empty compartment has no defined temperature.
In Example 1, $\Gamma=(\mathrm{TR},t_1,\mathrm{DS})$, and the transition map in \cref{eq:E9} sets the receiver amounts to 0 and copies the rest.

The models this paper addresses combine the equations of each mode with the set of modes, the mode sequence, and the transition maps.

\begin{definition}[Multi-mode DAE model]\label{def:model}
A \textbf{multi-mode DAE model} is a tuple of the following (a)--(d).
\begin{enumerate}[label=(\alph*),ref=(\alph*),leftmargin=2.4em,nosep]
\item A finite set $M$ of modes.
\item For each mode $m\in M$: finite dimensions $n_x$ and $n_z$, the volume--class assignment of the state variables, the open domain $\mathcal{O}_m\subset\Real^{n_x}\times\Real^{n_z}\times\mathcal{U}$ of the equations, and functions $f_m$, $g_m$, $h_m$, and the event indicator $e_m$ on $\mathcal{O}_m$.
\item A mode sequence $\Gamma=(m_0,t_1,m_1,\dots,t_{N_\Gamma},m_{N_\Gamma})$ ($N_\Gamma$ finite), a range $\mathcal{U}\subset\Real^{n_u}$ of the inputs, and an input $u\colon[0,t_f]\to\mathcal{U}$.
\item An initial value $x(0)$ of the state variables of mode $m_0$, and a transition map $\mathcal{T}_k$ for each switching time $t_k$ ($k=1,\dots,N_\Gamma$), a linear map of the form in \cref{def:transition} in the appendix.
\end{enumerate}
In each mode, the model consists of \cref{eq:dae} on the admissible region of \cref{eq:Dm}; the state starts from $x(0)$ at $t=0$ and is transferred at each switching time $t_k$ by $x(t_k^+)=\mathcal{T}_k x(t_k^-)$.
\end{definition}
A solution over the whole interval $[0,t_f]$ is a sequence of solutions of the modes on their intervals (\cref{app:known}), joined at the switching times by state transfer.

\subsection{Conditions for integration and switching}\label{sec:2.3}

In operation, such a solution must be obtained from freely given initial values, with each mode integrated numerically and the next mode started from the transferred state alone.
This rests on two premises: each mode determines its algebraic variables uniquely from the state and inputs, and the process control system switches modes before the equations fail.

The state and inputs determine the algebraic variables uniquely in models that assume local thermodynamic equilibrium within each compartment.
Intensive quantities then follow from the holdups and inputs, and reaction rates and fluxes from the current intensive quantities, $x_D$, and inputs.
The algebraic equations in \cref{eq:dae-b} are therefore smooth functions of current values, and by the implicit function theorem they fix $z$ uniquely near each point where the Jacobian $\partial g_m/\partial z$ is nonsingular.

\begin{axiom}{A1}{Regularity within each mode}\label{ax:regular}
In each mode $m$ of the multi-mode DAE model, the following (i)--(iii) hold.
\begin{enumerate}[label=(\roman*),leftmargin=2.4em,nosep]
\item $f_m$ and $g_m$ are $C^1$ on $\mathcal{O}_m$.
\item $\partial g_m/\partial z$ is nonsingular at each point of $D_m$.
\item For each $(x,u)\in\proj_{(x,u)}D_m$, there exists exactly one $z$ such that $(x,z,u)\in D_m$.
\end{enumerate}
\end{axiom}

Axiom~A1~(i) means that property, rate, and flow equations depend smoothly on the state.
Ordinary correlations satisfy it, and equations that switch, such as at valve opening or phase presence, are written as separate modes.
Axiom~A1~(ii) means that a small change of holdups and inputs changes intensive quantities, fluxes, and reaction rates in one way.
Models closed with local equilibrium in compartments and overall transport coefficients satisfy it, provided that phases in equilibrium are merged or written in the rate-based form, which create no constraint function.
Axiom~A1~(iii) means that the same holdups and inputs correspond to one physical state.
It holds once $\mathcal{O}_m$ excludes the non-physical roots among the three real roots of a cubic equation of state in the two-phase region, for example by an upper bound on liquid volume or the vapor fraction $\beta\in(0,1)$ of the phase-split calculation.

Over the whole interval $[0,t_f]$, the inputs must be bounded and piecewise continuous so that the differential equations have solutions on each interval.
The mode must also switch without delay once the trajectory reaches the boundary of the admissible region, so that calculation does not continue where the equations fail.

\begin{axiom}{A2}{Inputs and switching}\label{ax:control}
The input $u$ and the mode sequence $\Gamma$ of the multi-mode DAE model satisfy the following (i)--(iii).
\begin{enumerate}[label=(\roman*),leftmargin=2.4em,nosep]
\item $u$ is piecewise continuous and bounded on $[0,t_f]$.
\item For each $k$, if a solution $x(t)$ of the model from $x(0)$ exists in mode $m_k$ on the interval $[t_k,t^{*})$ and the distance between $(x(t),u(t))$ and the boundary of $\proj_{(x,u)}D_{m_k}$ converges to 0 as $t\to t^{*-}$, then $t_{k+1}\le t^{*}$.
\item The transition at each switching time $t_k$ is \textbf{connectable}: the post-switch point $(\mathcal{T}_k x(t_k^-),u(t_k^+))$ lies inside $\proj_{(x,u)}D_{m_k}$, or on its boundary where the new mode's equations, extended beyond the boundary, are regularly solvable and the state moves inward (\cref{def:connectable}).
\end{enumerate}
\end{axiom}

Axiom~A2~(i) means that manipulated inputs change by steps or ramps and stay bounded.
It holds whether the process control system passes inputs computed from measurements by a zero-order hold or gives measured inputs by linear interpolation.
Axiom~A2~(ii) means that the operating step is switched before the state enters a region where the equations fail, such as a vanishing phase or an empty vessel.
It holds if the sequencer decides only from time, measurements $y$, and the event indicators $e=e_m(x,z,u)$ the model exposes, and switches without delay when a threshold is reached (\cref{app:switch}).
This requires the model to expose, among its event indicators, entries that reach their thresholds as the trajectory approaches the boundary of the admissible region.
Even a sequencer that switches by time, as in Example~1, satisfies it if the state does not reach the boundary before the switching time.
Axiom~A2~(iii) means that the new operating step can be computed directly from the transferred state, and it holds for ordinary batch switches.
Switches that change no compartment or phase place the post-switch point inside the admissible region, as do switches that add a compartment, such as a receiver, whose composition appears in no equation.
A switch that makes a phase appear instead places the point on the boundary.
Axiom~A2~(iii) still holds there, because merging the phases and extending the phase-split calculation beyond the boundary \citep{whitson1989} make the equations regularly solvable on the boundary.
The heating or cooling that brought the state to the boundary also continues and therefore moves the state inward.

The axioms are satisfied by lumped models, in which equilibrium relations and overall transport coefficients supply the fluxes and rates for the balances of well-mixed compartments, including stages, and state variables carry histories such as catalyst activity and fouling factors.
Models violating the axioms fall into two kinds, distinguished by whether rewriting them as models satisfying the axioms changes the solution.
In the first kind, the physics itself violates the axioms.
Examples are spatial distributions in drying or filtration layers and particle-size distributions kept as partial differential equations, transport delays written as delays, and transients such as flooding that require momentum balances.
Discretization, e.g., into chains of compartments, brings these within the multi-mode DAE models, but only as an approximation that changes the solution.
The first kind also includes states near critical points and liquid--liquid stability limits, where the phase-split equations become singular and Axiom~A1~(ii) fails physically \citep{michelsen2007}.
So does a switch at which liquid starts to collect on an empty tray, which is written approximately with a small initial holdup on the tray.
In the second kind, a choice of description violates the axioms, and rewriting satisfies them with the same solution.
Formulations imposing equilibrium by constraint functions are rewritten by merging within the range where the phase-split calculation is solvable, and reaction equilibria by the rate-based form of a fast reaction, whose solution approaches the equilibrium solution as the rate coefficient grows.
Formulations writing phase disappearance, the onset of weir overflow, or relief-valve opening and closing in one DAE are rewritten with mode switches.
Formulations with multiple solutions are rewritten as one mode per solution branch.
A mode sequence that keeps an operating step until its set time after a phase vanishes, e.g., continuing distillate withdrawal after the still liquid runs out, is rewritten to switch when the phase vanishes.

%% file: sec3.tex
\section{The SbC reference architecture}\label{sec:3}

The axioms of \cref{sec:2} constrain the equations of a model but do not say where in the model each equation is written or where corrections are added.
This section proposes the SbC architecture, which allocates equations to roles by responsibility, and shows that every model built with it obtains three properties. The solving order is fixed before the model is written, the balances hold whatever the corrections, and each change in operation and production enters as a swap of equations, settings, or corrections within roles.
The architecture consists of roles, an interface table, and rules.
Roles (\cref{sec:3.1}) separate conservation laws, phase-equilibrium equations, and constitutive equations, and the last two hold everything that differs between processes: phase-equilibrium properties, rate correlations, and transport properties.
The interface table (\cref{sec:3.3}) fixes which quantities may pass between roles and in which direction.
Constitutive equations are therefore evaluated one way, from the phase state to transport properties and reaction rates and then to heat and material fluxes, and the solving order is fixed before a model is written.
The rules (\cref{sec:3.bacc}) write the conservation laws once, as an uncorrected skeleton valid for every process, place the differential equations of distributions and histories, and confine corrections learned from data to constitutive equations.
The design trades part of the freedom of expression for these properties.

\subsection{Roles and allocation}\label{sec:3.1}\label{sec:3.1.roles}\label{sec:3.1.assign}
The architecture first fixes where each equation of a process model is written.
It collects the equations by responsibility into seven \textbf{roles}, called \textbf{\rl{conversion}}, \textbf{\rl{characterization}}, \textbf{\rl{material accumulation}}, \textbf{\rl{energy accumulation}}, \textbf{\rl{transport}}, \textbf{\rl{heat transfer}}, and \textbf{\rl{mapping}}.
The architecture sorts the seven roles into three \textbf{groups}, namely \rl{balance}, \rl{equilibrium}, and \rl{rate}, by the physics they handle.
\rl{Material accumulation} and \rl{energy accumulation} form the \textbf{balance group} and handle the balance equations, which write the time change of a conserved quantity as the sum of flows and sources.
\rl{Material accumulation} writes them for the component amounts of each compartment, and \rl{energy accumulation} for the energy of the compartments and the equipment side.
\rl{Mapping} determines the current state of each compartment from its holdups and the inputs.
Its outputs are intensive quantities, compositions, and concentrations, including low-order moments of distributions, the volume and the areas set by the volume and the vessel shape, and the values at phase equilibrium, e.g., equilibrium concentrations from Henry's law and equilibrium ratios from vapor pressures and activity coefficients.
The bubble-point condition and the phase-split map also belong to \rl{mapping}.
Its equations, including definitional conversions and geometry, contain no rate and are called equilibrium equations, and \rl{mapping} alone forms the \textbf{equilibrium group}.
\rl{Conversion} gives reaction rates and the heat generation rates of reaction.
\rl{Characterization} gives transport properties and the differential equations of distributions and histories, e.g., chain-length distribution, catalyst activity, and fouling factor.
\rl{Transport} gives the material fluxes across boundaries, e.g., by evaporation, absorption, overflow, and discharge.
\rl{Heat transfer} gives the heat fluxes through heat-transfer surfaces and those from heat loss and agitation.
\rl{Transport} also covers fluxes that pass in series through an intermediate phase whose holdup is not a state, such as a bubble layer.
These four handle the constitutive equations and form the \textbf{rate group}.
At the border, pressure--volume--temperature relations count as equilibrium equations, whereas the equations that give a flux from the deviation from equilibrium in the rate-based form (\cref{sec:2.2.merge}) and flow-determined interfacial areas (the $a$ in $k_L a$) count as constitutive equations.

To state the rules and theorems, we write the roles and the allocation of equations to them in symbols.
The set of roles is $\mathcal{V}_{\mathrm{role}}:=\{\RacM,\RacH,\Rcv,\Rch,\Rmp,\Rtp,\Rtf\}$, whose elements stand for \rl{material accumulation}, \rl{energy accumulation}, \rl{conversion}, \rl{characterization}, \rl{mapping}, \rl{transport}, and \rl{heat transfer}, respectively.
The \rl{balance} group is $\{\RacM,\RacH\}$, the \rl{equilibrium} group $\{\Rmp\}$, and the \rl{rate} group $\{\Rcv,\Rch,\Rtp,\Rtf\}$.
For a \rl{rate}-group role $R$, $z_{\Phi,R}$ denotes its output block and $\Phi_R$ its map, and these blocks are the four blocks of the closure-affine form in \cref{eq:linear-form}.
The allocation defined next assigns the equations to roles so that the \rl{equilibrium} group outputs $z_S$ and the \rl{rate} group outputs $z_\Phi$ of the two-way split (\cref{sec:2.2.split}).

\begin{definition}[Allocation]\label{def:assign}
In mode $m$, the rows of the state equations in \cref{eq:dae-a} are indexed by the indices $i=1,\dots,n_x$ of the state variables, and the algebraic equations in \cref{eq:dae-b} and the algebraic variables are written as $g_m=(g_1,\dots,g_{n_z})$ and $z=(z_1,\dots,z_{n_z})$.
Equal numbers of algebraic equations and algebraic variables are a prerequisite for the model to be closed.
An \textbf{allocation} is a triple of maps
\begin{equation}\label{eq:assign}
\begin{gathered}
\rho_x\colon\{1,\dots,n_x\}\to\mathcal{V}_{\mathrm{role}},\\
\rho_g,\ \rho_z\colon\{1,\dots,n_z\}\to\mathcal{V}_{\mathrm{role}}
\end{gathered}
\end{equation}
that satisfies the following two conditions.
\begin{itemize}[nosep]
\item The maps $\rho_g$ and $\rho_z$ take values in $\{\Rmp,\Rcv,\Rch,\Rtp,\Rtf\}$.
\item For every role $R\in\mathcal{V}_{\mathrm{role}}$, the number of indices $k$ such that $\rho_g(k)=R$ equals the number of indices $j$ such that $\rho_z(j)=R$.
\end{itemize}
$\rho_x(i)$ is called the role of the state equation of $x_i$, $\rho_g(k)$ the role of the algebraic equation $g_k$, and $\rho_z(j)$ the role of the algebraic variable $z_j$.
The state equations such that $\rho_x(i)=R$ and the algebraic equations such that $\rho_g(k)=R$ are called the \textbf{equations of role $R$}, and the algebraic variables such that $\rho_z(j)=R$ are called the \textbf{outputs of role $R$}.
The notation $\rho_x(x_i):=\rho_x(i)$, $\rho_g(g_k):=\rho_g(k)$, and $\rho_z(z_j):=\rho_z(j)$ is also used, and, for a collection $X$ of entries of the state variables, $\rho_x(X):=\{\rho_x(x_i):x_i\in X\}$.\end{definition}
Because each role has as many algebraic equations as outputs, solving order and swapping can be treated role by role.
\cref{tab:4} allocates the equations of Example~1 to roles.

\begin{table}[tp]
\centering
\footnotesize
\caption{Allocation of Example~1.}
\label{tab:4}
\setlength{\tabcolsep}{3pt}
\begin{tabularx}{\linewidth}{@{}>{\raggedright\arraybackslash}X>{\raggedright\arraybackslash}p{2.4cm}@{}}
\toprule
Role & Equations \\
\midrule
\rl{material accumulation}, \rl{energy accumulation} & \cref{eq:E7} \\
\rl{mapping} & \crefrange{eq:E1}{eq:E3} \\
\rl{conversion} & --- \\
\rl{characterization} & --- \\
\rl{transport} & \cref{eq:E5,eq:E6} \\
\rl{heat transfer} & \cref{eq:E4} \\
\bottomrule
\end{tabularx}
\end{table}

\subsection{Interfaces and dependencies}\label{sec:3.3}

\subsubsection{Interfaces and restriction of dependencies}\label{sec:3.3.table}\label{sec:3.3.handover}\label{sec:3.3.itable}\label{sec:3.3.graph}
\begin{figure}[tp]
\centering
\includegraphics[width=\linewidth]{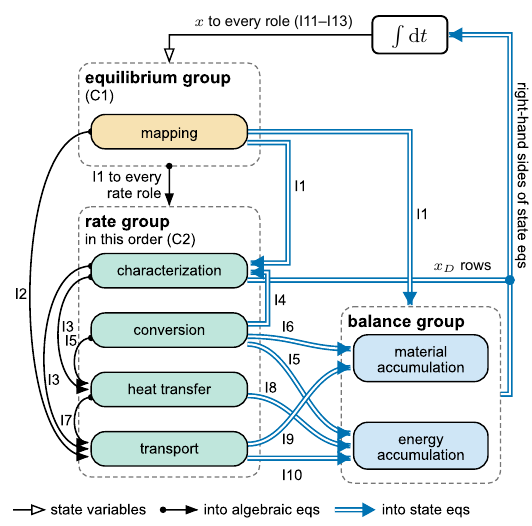}
\caption{Role dependency graph allowed by Table~\ref{tab:3}. Single lines (dot at the start): dependencies through algebraic equations; double lines: dependencies through state equations; one line per interface. An arrow ending at a dashed outline goes to every role inside; $m$ and $u$, which enter every role, are omitted.}
\label{fig:2}
\end{figure}

With every equation placed in a role, the architecture turns to the outputs that each equation takes from other roles, which decide the solving order.
The use of another role's output in an equation is called a \textbf{dependency}.
The architecture fixes the allowed dependencies in a table before any model is written, so that guarantees on the solving order are proved once for the table rather than for each model.
An \textbf{interface} is an agreement that one role, the \textbf{providing role}, may pass its output to another, the \textbf{requiring role}, and states whether the output enters the algebraic or the state equations of the requiring role.
Each row of \cref{tab:3} is one interface.
\cref{fig:2} draws the interfaces of \cref{tab:3}, with the roles in the order in which the algebraic equations are solved at each time.

\begin{table*}[tp]
\centering
\footnotesize
\caption{Interfaces. Whether each quantity enters algebraic or state equations of the requiring role is shown in \cref{fig:2}.}
\label{tab:3}
\setlength{\tabcolsep}{4pt}
\begin{tabularx}{\textwidth}{@{}l>{\raggedright\arraybackslash}X>{\raggedright\arraybackslash}p{5.6cm}@{}}
\toprule
No. & Quantity & Providing $\to$ requiring \\
\midrule
I1 & Volume, concentrations, mole fractions, areas set by vessel geometry, low-order distribution moments, and the bubble-point temperature when temperature is not a state & \rl{mapping} $\to$ all roles of the rate and \rl{balance} groups \\
I2 & Equilibrium and partitioning quantities (e.g., equilibrium concentrations, fractions, and partition coefficients) & \rl{mapping} $\to$ \rl{transport} \\
I3 & Transport properties such as viscosity & \rl{characterization} $\to$ \rl{transport}, \rl{heat transfer} \\
I4 & Reaction rate $r$ [mol/s] & \rl{conversion} $\to$ \rl{characterization} \\
I5 & Heat generation rate of reaction [W] & \rl{conversion} $\to$ \rl{energy accumulation}, \rl{heat transfer} \\
I6 & Reaction source terms (production and consumption rate of each component [mol/s]) & \rl{conversion} $\to$ \rl{material accumulation} \\
I7 & Heat-limited flux (heat supply for boiling [W]) & \rl{heat transfer} $\to$ \rl{transport} \\
I8 & Heat flux $Q$ [W] & \rl{heat transfer} $\to$ \rl{energy accumulation} \\
I9 & Material flux $J$ [mol/s] & \rl{transport} $\to$ \rl{material accumulation} \\
I10 & Phase-change enthalpy flow [W] & \rl{transport} $\to$ \rl{energy accumulation} \\
\bottomrule
\end{tabularx}

\smallskip
\begin{minipage}{\linewidth}\footnotesize
I11--I13 pass state variables, which the table does not restrict: I11 liquid-phase holdups $n_i^{L}$ (\rl{material accumulation} $\to$ \rl{conversion} / \rl{mapping} / \rl{transport}), I12 gas-phase holdups $n_i^{V}$ (\rl{material accumulation} $\to$ \rl{mapping} / \rl{transport}), I13 temperature when it is a state variable (\rl{energy accumulation} $\to$ \rl{conversion} / \rl{characterization} / \rl{mapping} / \rl{transport} / \rl{heat transfer}).
\end{minipage}
\end{table*}

The table distinguishes the receiving kind of equation because the two kinds affect the solving order differently.
If an algebraic equation of a role $R'$ uses an output of another role $R$, the Jacobian $\partial g_m/\partial z$ has a structural nonzero in a row of $R'$ and a column of $R$, and $R$ must be solved before $R'$.
A \textbf{structural nonzero} is an entry whose column variable appears in its row equation, even if its value vanishes at some points.
If a state equation of $R'$ uses the output instead, the output is an entry of $\partial f_m/\partial z$ and places no constraint on the solving order.
For example, the reaction rate $r$ of I4 enters only the right-hand side of the distribution ODE of \rl{characterization} and therefore does not require \rl{conversion} to be solved before the algebraic equations of \rl{characterization}.
An SbC interface table therefore records, for each allowed dependency, its direction and its receiving kind, and a model follows the table if each of its dependencies is allowed.

\begin{definition}[SbC interface table]\label{def:bacc-table}
Consider a tuple of a finite set $\mathcal{I}$ and maps that assign to each $I\in\mathcal{I}$ a providing role $\prov(I)\in\mathcal{V}_{\mathrm{role}}$ and a set of requiring roles $\req(I)\subseteq\mathcal{V}_{\mathrm{role}}$, and to each $R\in\req(I)$ a nonempty set $\dst(I,R)\subseteq\{g_m,f_m\}$ of the kinds of equation that receive the quantity.
The tuple defines two sets of role pairs,
\begin{equation}\label{eq:handover-rel}
\begin{aligned}
\mathcal{P}_g&:=\{(\prov(I),R):\ I\in\mathcal{I},\ g_m\in\dst(I,R)\},\\
\mathcal{P}_x&:=\{(\prov(I),R):\ I\in\mathcal{I},\ f_m\in\dst(I,R)\}.
\end{aligned}
\end{equation}
The tuple is called an \textbf{SbC interface table} if it satisfies the following (C1)--(C3).
\begin{enumerate}[label=(C\arabic*),ref=C\arabic*,leftmargin=3.2em,nosep]
\item\label[tablecond]{tc:1} \textbf{Precedence of the \rl{equilibrium} group}. No pair of $\mathcal{P}_g$ ends at the \rl{equilibrium}-group role.
\item\label[tablecond]{tc:2} \textbf{Acyclicity within the \rl{rate} group}. The directed graph whose edges are the pairs of $\mathcal{P}_g$ with both ends in the \rl{rate} group has no cycle.
\item\label[tablecond]{tc:3} \textbf{Path to the balances}. For some \rl{rate}-group role $R_0$ other than \rl{characterization}, $(R_0,\RacM)$, $(R_0,\RacH)$, and $(R_0,\Rch)$ belong to $\mathcal{P}_x$.
\end{enumerate}
The dependencies of a model form two sets of role pairs, one per receiving kind: $\mathcal{D}_g$ of the pairs $(\rho_z(z_j),\rho_g(g_k))$ and $\mathcal{D}_x$ of the pairs $(\rho_z(z_j),\rho_x(x_i))$, where $z_j$ appears in $g_k$ or in the row of $x_i$ in $f_m$, respectively, and the role of $z_j$ differs from that of the equation.
If $\mathcal{D}_g\subseteq\mathcal{P}_g$ and $\mathcal{D}_x\subseteq\mathcal{P}_x$, the dependencies of the model are said to be \textbf{restricted to the SbC interface table}.
\end{definition}

\cref{tab:3} is an SbC interface table with its ten rows as $\mathcal{I}$. It satisfies (C1)--(C3), as verified in the Supplementary Material, Section~S7, and the examples and case studies of this paper are written with it. For each row $I$, the arrow in the third column runs from $\prov(I)$ to the roles of $\req(I)$, and \cref{fig:2} draws each pair $(\prov(I),R)$ as a single line if $g_m\in\dst(I,R)$ and as a double line if $f_m\in\dst(I,R)$. The single lines are therefore the pairs of $\mathcal{P}_g$ and the double lines those of $\mathcal{P}_x$. A model whose dependencies are restricted to the table has $\mathcal{D}_g\subseteq\mathcal{P}_g$ and $\mathcal{D}_x\subseteq\mathcal{P}_x$, and every dependency of the model therefore lies on a line of \cref{fig:2}. (C1) means that no single line ends at \rl{mapping}, that is, the algebraic equations of \rl{mapping} take no flux, reaction rate, or coefficient from the \rl{rate} group. The \rl{equilibrium}-group and \rl{rate}-group outputs therefore satisfy the two-way split conditions of \cref{sec:2.2.split}, and the phase state, such as temperature and equilibrium ratios, is determined from state variables and inputs alone, before the flux and reaction-rate equations. (C2) means that the single lines within the \rl{rate} group form no cycle, and the \rl{rate}-group roles can therefore be solved once each in order. (C3) means that one \rl{rate}-group role other than \rl{characterization} has double lines to \rl{material accumulation}, \rl{energy accumulation}, and \rl{characterization}. A correction placed on the outputs of that role therefore reaches the changes of holdups, distributions, and histories.

\cref{tab:lawgrid} condenses \cref{fig:2} to groups. (C1) appears in it as the empty \rl{Equilibrium} column, and (C3) as the state-equation entries of the \rl{Rate} row, I5, I6, I8, I9, and I10 under \rl{Balance} and I4 under \rl{Rate}.
(C2) appears in \cref{fig:2} as the single lines within the \rl{rate} group pointing only down. A dependency to be added is tested against (C1) and (C3) on the cells of this table.

\begin{table}[tp]
\centering
\footnotesize
\caption{\cref{fig:2} condensed to groups: interfaces of \cref{tab:3} by the groups of the providing and the requiring roles. a: into algebraic equations; s: into state equations.}
\label{tab:lawgrid}
\setlength{\tabcolsep}{3pt}
\begin{tabularx}{\linewidth}{@{}>{\raggedright\arraybackslash}p{1.75cm}*{3}{>{\raggedright\arraybackslash}X}@{}}
\toprule
 & \multicolumn{3}{c}{Requiring} \\
\cmidrule(l){2-4}
Providing & \rl{Balance} & \rl{Equilibrium} & \rl{Rate} \\
\midrule
\rl{Balance} & --- & --- & --- \\
\rl{Equilibrium} & I1 (s) & --- & I1 (a; a and s for \rl{characterization}), I2 (a) \\
\rl{Rate} & I5, I6, I8, I9, I10 (s) & --- & I3, I5, I7 (a); I4 (s) \\
\bottomrule
\end{tabularx}
\end{table}

When a process needs a dependency that no interface of \cref{tab:3} allows, the engineer extends the table into another SbC interface table, only by rows that preserve (C1)--(C3). A dependency violating (C1) or (C2) can be accommodated by replacing the passed quantity with one determined from holdups or by combining the two equations into a simultaneous system within one role. The Supplementary Material, Section~S15, shows that five common formulations violating (C1) or (C2) fit the architecture after such rewriting, three of them with an unchanged solution.

\subsubsection{Solving and verifying role by role}\label{sec:3.3.roleorder}
The role order that an SbC interface table fixes lets a model be solved, and its nonsingularity be verified, role by role rather than as a whole system.
Given the state $x$ and the input $u$, $z$ and $f_m$ are obtained by solving the \rl{equilibrium} group first and then each \rl{rate}-group role once in the order of (C2).
A role whose algebraic equations form an explicit set, with the quantities it receives known, is called \textbf{explicit} and is evaluated by substitution.
Otherwise it is called \textbf{implicit} and is solved by Newton's method (\cref{sec:2.2.explicit}).

Axiom~A1~(ii), the nonsingularity of $\partial g_m/\partial z$ at each point of $D_m$, can also be verified role by role, because ordering the equations and variables by role makes $\partial g_m/\partial z$ block lower triangular.
The \textbf{diagonal block} of a set of roles is the square submatrix of $\partial g_m/\partial z$ with the rows of algebraic equations and columns of algebraic variables allocated to its roles, and $\mathcal{J}_S$ denotes that of the \rl{equilibrium} group.
In a model whose dependencies are restricted to an SbC interface table, ordering the algebraic equations and algebraic variables with the \rl{equilibrium} group first and the \rl{rate}-group roles in the order of (C2) makes $\partial g_m/\partial z$ block lower triangular on $\mathcal{O}_m$, with the diagonal blocks of the roles on its diagonal.
The reason is that, by (C1)(C2), the dependencies through algebraic equations between roles are of only two kinds: from the \rl{equilibrium} group to the \rl{rate} group, and within the \rl{rate} group along that order.
This ordering applies the known permutation of a Jacobian into block lower triangular (BLT) form \citep{duff1978,dulmage1958,duff1977} with the role order that the table fixes in advance.
Because the determinant of a block triangular matrix is the product of those of its diagonal blocks (\cref{app:known}) and the diagonal block of an explicit role is always nonsingular, $\partial g_m/\partial z$ is nonsingular at each point of $D_m$ if and only if $\mathcal{J}_S$ and the diagonal blocks of the implicit \rl{rate}-group roles are all nonsingular.

In Example~1's total-reflux mode, \rl{heat transfer} and \rl{transport} are explicit, and only $\mathcal{J}_S$ therefore needs to be verified.
Up to sign, its determinant is the temperature derivative of the bubble-point equation, $\sum_i\xi_i^{L}\,p^{-1}\,\dd p_i^{\mathrm{sat}}/\dd T$, which is positive at each point of the admissible region because saturation vapor pressures rise with temperature (Supplementary Material, Section~S9).

\subsection{Rules and changes in operation and production}\label{sec:3.bacc}

On top of the fixed solving order, the rules (R1)--(R3) below place the conservation laws, the distribution and history variables, and the corrections in specific roles.
These placements keep the balances exact whatever the corrections and let every change in operation and production enter a model as a swap of equations, settings, or corrections within roles.

\begin{definition}[SbC model]\label{def:bacc}
An \textbf{SbC architecture} (solvable-by-construction architecture) is the tuple of the seven roles, an SbC interface table, and the \textbf{architecture rules} (R1)--(R3) below.
A model that has an allocation, whose dependencies are restricted to an SbC interface table, and that satisfies (R1)--(R3) is called an \textbf{SbC model}.
\begin{enumerate}[label=(R\arabic*),ref=R\arabic*,leftmargin=3.2em,nosep]
\item\label[bacccond]{inv:1} \textbf{Unique placement of the conservation laws}. $\rho_x(x_M)\subseteq\{\RacM\}$ and $\rho_x(x_H)\subseteq\{\RacH\}$, the rows of $x_M$ and $x_H$ have the closure-affine form in \cref{eq:linear-form}, and its $B_R$ satisfies the column rule of \cref{def:columns} in the appendix. The balances of compartments whose conserved quantities are not state variables, called \textbf{quasi-steady balances}, and the equations that sum flows are written as algebraic equations of the \rl{rate} group and are not corrected.
\item\label[bacccond]{inv:2} \textbf{Placement of distributions and histories}. $\rho_x(x_D)\subseteq\{\Rch\}$.
\item\label[bacccond]{inv:3} \textbf{Placement of corrections}. Data-driven corrections are placed on outputs of the \rl{rate} group, but not on the component-wise sources determined from reaction rates by stoichiometric coefficients or on phase-change enthalpy flows. A correction either modifies a parameter of the role equation or adds a term $d_R$ to the output. In both forms, the correction must be a $C^1$ static function of the quantities that the role receives, namely the outputs of other roles that the SbC interface table passes to its algebraic equations, all state variables, and the inputs $u$.
\end{enumerate}
\end{definition}

(R1) gives each component and energy balance of each compartment a single place in the \rl{balance} group and, together with (R3), keeps it free of corrections.
The \rl{balance}-group equations therefore keep their structure when the product grade or equipment changes, and only the flows entering them change.

(R2) places the ODEs of the distribution and history variables $x_D$ in \rl{characterization}, because these variables carry no conserved quantity and constitutive outputs such as reaction, deactivation, and deposition rates set their right-hand sides.
For catalyst activity or a fouling factor, \rl{characterization} computes the deactivation or deposition rate, which must not depend on the heat flux, integrates it, and passes the state to \rl{conversion} or \rl{heat transfer}.
For molecular-weight-distribution moments, it receives low-order moments from \rl{mapping} and reaction rates from \rl{conversion} and passes the viscosity to \rl{transport} and \rl{heat transfer} (Supplementary Material, Section~S1.1).
A history that drifts from batch to batch is thus carried over as a state rather than absorbed into corrections.

(R3) places corrections on the outputs of the \rl{rate} group, typically those computed with $k_L a$, the overall heat-transfer coefficient $U$, reaction rate constants, or viscosity correlations.
A parameter modification is only one way of writing an additive output term $d_R=\Phi_R(\theta)-\Phi_R(\theta_0)$, not conversely, and the rule therefore fixes the output as the place and allows both forms.
This placement gives two guarantees.
By the column rule of (R1), a correction changes only \rl{rate}-group output values, not balance-equation coefficients, and the system-wide component, element, and energy balances and the quasi-steady balances therefore hold for any correction values (\cref{app:balance}), as in the standard form of \citet{westerweele2003}.
The equilibrium equations carry no corrections, and the solvability of bubble-point and phase-split calculations therefore does not depend on the corrections.
In Example~1, the still-liquid energy balance is quasi-steady, and the correction therefore goes on $U$ in \cref{eq:E4}, not on $J$ in \cref{eq:E5}.

\begin{table*}[tp]
\centering
\footnotesize
\caption{Changes in operation and production and where they enter the SbC model.}
\label{tab:layers}
\setlength{\tabcolsep}{3pt}
\begin{tabular}{@{}lcccc@{\hspace{8pt}}ll@{}}
\toprule
 & \multicolumn{4}{c}{Occurs at (frequent $\to$ rare)} & & \\
\cmidrule(lr){2-5}
Change & Mode & Batch & Grade & Equip. & Changed in the SbC model & Corrections \\
\midrule
Phases appear; feeds start or stop &\checkmark & --- & --- & --- & active roles, formulations, $\Pi_m$ by mode & kept \\
Charge amount and composition & --- & \checkmark & \checkmark & --- & initial state & kept \\
Raw-material lot (impurities) & --- & \checkmark & --- & --- & initial composition, or not written & kept, or relearned \\
Cooling-water or ambient temperature & --- & \checkmark & --- & --- & inputs $u$ & kept \\
Timing of step switches & --- & \checkmark & --- & --- & switching times from event indicators & kept \\
Fouling, deactivation, mass transfer & --- & \checkmark & --- & --- & $x_D$ carried over (R2), or not written & kept, or relearned \\
Recipe (steps, set points) & --- & --- & \checkmark & --- & mode sequence, boundary conditions & kept \\
Catalyst or initiator & --- & --- & \checkmark & --- & \rl{rate}-group equations swapped & relearned \\
Components (monomer, solvent) &--- & --- & \checkmark & --- & \rl{equilibrium}-group equations swapped & relearned \\
Vessel, jacket, or scale & --- & --- & --- & \checkmark & dimensions; $U$ correlation swapped & relearned \\
Added equipment & --- & --- & --- & \checkmark & balance volumes, roles, modes added & relearned \\
\bottomrule
\end{tabular}
\end{table*}

SbC models share the roles, the interface table, and the rules and differ only in their role equations, settings, and corrections.
The model is therefore divided into parts that the engineer swaps.
Each change in operation and production enters by replacing role equations, settings, or corrections and leaves the balances, the solving order, and the other roles as they are.
\cref{tab:layers} lists the changes in order of frequency, with the part of the SbC model each alters and whether the corrections are relearned.
Changes within and between batches alter only inputs, initial states, switching times, or carried-over states, and the corrections are kept unless a drifting phenomenon is left unwritten.
Changes of grade and equipment swap \rl{rate}- or \rl{equilibrium}-group equations, and the corrections are relearned.

Two choices remain with the engineer.
One is whether impurities, fouling, and deactivation are written in the model with the corrections kept or left unwritten with the corrections relearned.
The other is whether phases in equilibrium are merged or written in the rate-based form.
Correcting a departure from equilibrium requires the rate-based form, because a merged set has no output to correct.
Either choice only changes which interfaces of the table are used.

The SbC architecture thus gives every model built with it three properties by construction, without examining the model itself.
Its algebraic equations are solved, and their nonsingularity verified, role by role in an order fixed before the model is written.
Its balances hold exactly whatever the corrections, and its phase-equilibrium calculations do not depend on them.
Each change in operation and production enters as a swap of parts within roles (\cref{tab:layers}).
What remains open is whether the assembled model stays solvable over the operating range after each swap or relearning, which is the solvability question addressed in \cref{sec:4}.

%% file: sec4.tex
\section{Guarantees and their premises}\label{sec:4}

For models assembled by the rules of \cref{sec:3}, this section shows what is guaranteed in assembling, running, fitting to operating data, and swapping equations.
In assembling, once the engineer verifies a solvability range for each role's equations, every assembled model that keeps each role within its range is index 1 in each operating step (\cref{sec:4.parts}).
A given model written otherwise, such as one imposing equilibrium as a holdup equality, enters the architecture with unchanged solutions (\cref{sec:4.repr}).
In running, a general-purpose solver integrates each operating step directly, and the computation restarts without consistent initialization even at a switch where a phase appears (\cref{sec:4.index1}).
In fitting, restricting corrections to \rl{rate}-group outputs loses no expressiveness for closing the mismatch. If the output of a corrected equation is determined from measurements, its coefficients also follow without solving the ODE (\cref{sec:4.corr}).
In swapping, whether an equation is swapped or a correction relearned, only the range of the replaced equation needs verifying again, without integrating the assembled model (\cref{sec:4.swap}).

\subsection{Solvability of the assembled model}\label{sec:4.parts}

To turn the role-by-role verification of \cref{sec:3.3.roleorder} into a guarantee for the assembled model, the solvability of each role is stated over the range of quantities it receives.
\begin{definition}[Solvability range]\label{def:range}
Let $R$ be a role of the \rl{equilibrium} or \rl{rate} group in mode $m$ of an SbC model.
Write $g_R$ for its algebraic equations, the $g_k$ with $\rho_g(k)=R$, and $z_R$ for its outputs, the $z_j$ with $\rho_z(j)=R$, which \cref{def:assign} makes equal in number.
Write $v_R$ for the quantities that $R$ receives, namely the outputs of other roles that the SbC interface table passes to $g_R$, the state variables $x$, and the inputs $u$.
A pair $(V_R,W_R)$ of an open set $V_R$ of values of $v_R$ and an open set $W_R$ of values of $z_R$ is called a \textbf{solvability range} of the role equations of $R$ if it satisfies the following (V1)(V2).
\begin{enumerate}[label=(V\arabic*),leftmargin=2.4em,nosep]
\item $g_R$ is $C^1$ on $V_R\times W_R$.
\item For each $v_R\in V_R$, the equations $g_R(v_R,z_R)=0$ have exactly one solution $z_R\in W_R$, and the diagonal block $\partial g_R/\partial z_R$ of $R$ is nonsingular there.
\end{enumerate}
\end{definition}
The roles of the \rl{balance} group have no algebraic equations and need no solvability range.
If every other role stays within its range, the assembled model is solvable in the following sense.

\begin{theorem}[Solvability of the assembled model]\label{thm:parts}
In one mode $m$ of an SbC model, assume that each role $R$ of the \rl{equilibrium} and \rl{rate} groups has a solvability range $(V_R,W_R)$ and that $(v_R,z_R)\in V_R\times W_R$ at each point of $\mathcal{O}_m$.
If $f_{0,m}$, $B_R$, and the right-hand sides of the rows of $x_D$ are $C^1$ on $\mathcal{O}_m$, then mode $m$ satisfies Axiom A1 and is index 1.
\end{theorem}

\cref{app:parts} proves it.
The engineer therefore needs to verify a solvability range only once for each role equation. Every model assembled from such equations, with $\mathcal{O}_m$ keeping each role within its solvability range, is then index 1 in each mode, whichever equations the other roles contain.

\subsection{Rewriting given models without changing solutions}\label{sec:4.repr}\label{sec:4.repr.merge}

A given model written outside the rules, which \cref{thm:parts} does not cover, enters the architecture without changing its solutions in two common cases.
In the first, its conservation-law right-hand sides contain products of constitutive outputs, e.g., a flux times a specific enthalpy.
The model enters once each product becomes an algebraic variable output by the role of the flow it represents (Supplementary Material, Section~S10).

In the second, the model imposes vapor--liquid equilibrium as a holdup equality between phases, $n^{V}=K\,n^{L}$.
The interphase flux $J_{\mathrm{gr}}$ then enters no algebraic equation, and its column in $\partial g_m/\partial z$ is zero.
Axiom~A1~(ii) therefore fails, and the index is not 1  \citep{ponton1991,gani1992}.
Merging (\cref{sec:2.2.merge}) rewrites the model with the totals over the phases in equilibrium as state variables and removes the fluxes without rate expressions from the balances (\citealp[\S 6.3.1]{westerweele2003}; \citealp{unger1995}).
The following lemma states that merging keeps the solutions and satisfies Axiom A1.

\begin{lemma}[Merging phases in equilibrium]\label{thm:merge}
In mode $m$, let $\Pi_{\mathrm{gr}}$ be a set of balance volumes in equilibrium, with phase-split map $\Split$ and interphase flux $J_{\mathrm{gr}}$ (\cref{def:merge-word}), and call the model in which $\Pi_{\mathrm{gr}}$ is merged (\cref{def:merge}) the merged model.
Then the following hold:
\begin{enumerate}[label=(\alph*),ref=(\alph*),leftmargin=2.4em,nosep]
\item If a solution of the original model keeps $(\tot(x_{\mathrm{gr}}),u)$ in the domain of $\Split$ at each time, removing $J_{\mathrm{gr}}$ from it gives a solution of the merged model.
Conversely, if the original model satisfies Axiom~A1~(i) and, on an interval on which $u$ is $C^1$, a solution of the merged model lies in its admissible region at each time and has continuous algebraic variables, there is exactly one continuous $J_{\mathrm{gr}}$ on that interval such that this solution with $J_{\mathrm{gr}}$ appended is a solution of the original model.
\item The merged model satisfies Axiom A1 if the following three conditions hold.
\begin{enumerate}[label=(b\arabic*),leftmargin=2.4em,nosep]
\item The original model satisfies Axiom~A1~(i).
\item $\partial g_{\mathrm{r}}/\partial z_{\mathrm{r}}$ is nonsingular at each point of the admissible region of the merged model.
\item For each $(x_{\mathrm{tot}},x_{\mathrm{r}},u)$ with $(x_{\mathrm{gr}},z_{\mathrm{gr}})=\Split(x_{\mathrm{tot}},u)$, at most one $z_{\mathrm{r}}$ in $\mathcal{O}'_m$ satisfies $g_{\mathrm{r}}=0$.
\end{enumerate}
\end{enumerate}
\end{lemma}

The proof is in \cref{app:merge}.
The merged model therefore has no constraint function (\cref{sec:2.2.constraint}) and needs neither index reduction nor a search for equilibrium-consistent initial values.
Once its roles have solvability ranges, \cref{thm:parts} also applies to the merged model.

\subsection{Index 1 in each mode and state transfer at switching}\label{sec:4.index1}

With Axiom~A1 given by \cref{thm:parts} or \cref{thm:merge}, running a model requires that the state variables determine the algebraic variables uniquely within each operating step, and that computation restart after a switch without consistent initialization.

Within an operating step, known results on semi-explicit index-1 DAEs (\cref{app:known})  \citep{brenan1996} give this uniqueness under Axioms A1 and A2: in each mode $m$, $\proj_{(x,u)}D_m$ is open, and exactly one $C^1$ map $Z_m$ on it satisfies $(x,Z_m(x,u),u)\in D_m$.
Substituting $z=Z_m(x,u)$ into \cref{eq:dae-a} therefore reduces each mode to an ODE in $x$ alone, the \textbf{reduced ODE}, with right-hand side $F_m$,
\begin{equation}\label{eq:reduced-ode}
\dot x=F_m(x,u):=f_m(x,Z_m(x,u),u).
\end{equation}
Every $x_0$ with $(x_0,u(t_0^{+}))\in\proj_{(x,u)}D_m$ is a consistent initial value.
Let exactly one solution start from a consistent initial value $x_0$, and extend it until it reaches a switching time, diverges, approaches the boundary of $\proj_{(x,u)}D_m$, or reaches an input discontinuity $s$ with $(x(s),u(s^{+}))$ outside $\proj_{(x,u)}D_m$. The extended solution is called the \textbf{maximal solution} from $x_0$.

After a switch that makes a phase appear, such as boiling onset, the post-switch point instead lies on the boundary of $\proj_{(x,u)}D_{m_k}$, where $Z_{m_k}$ is undefined and these results do not apply.
The following theorem shows that computation restarts in this case as well and continues over the whole interval.

\begin{theorem}[Solution over the whole interval]\label{thm:switch}
Let a multi-mode DAE model satisfy Axioms A1 and A2. Then the following (a) and (b) hold.
\begin{enumerate}[label=(\alph*),ref=(\alph*),leftmargin=2.4em,nosep]
\item \textbf{State transfer at switching}. Assume that the left limit $x(t_k^-)$ exists at a switching time $t_k$, and let $x_k:=\mathcal{T}_k\,x(t_k^-)$.
Then exactly one solution of mode $m_k$ (\cref{app:known}) starts from $x_k$ on an interval to the right of $t_k$, and $x_k$ is a consistent initial value.
If $(x_k,u(t_k^+))\in\proj_{(x,u)}D_{m_k}$, then $z(t_k^+)=Z_{m_k}(x_k,u(t_k^+))$.
If $(x_k,u(t_k^+))$ lies on the boundary of $\proj_{(x,u)}D_{m_k}$, then the solution enters the interior of the admissible region immediately after $t_k$.
In either case, no consistent initialization that solves the algebraic equations for $x$ is needed.
\item \textbf{Solution over the whole interval}. Assume the following (W1)--(W5).
\begin{enumerate}[label=(W\arabic*),ref=(W\arabic*),leftmargin=2.4em,nosep]
\item The initial value satisfies $(x(0),u(0^{+}))\in\proj_{(x,u)}D_{m_0}$.
\item The solution remains bounded on the interval of each mode.
\item At each discontinuity $s$ of the input within mode $m_k$, $(x(s),u(s^{+}))\in\proj_{(x,u)}D_{m_k}$.
\item The left limit of $x$ exists at each switching time.
\item The solution of the last mode $m_{N_\Gamma}$ does not approach the boundary of $\proj_{(x,u)}D_{m_{N_\Gamma}}$ up to $t_f$.
\end{enumerate}
Then the maximal solution of each mode is connected to the next mode by the state transfer at switching of \cref{thm:switch}~(a), and exactly one solution $(x,z)$ exists on the whole of $[0,t_f]$.
\end{enumerate}
\end{theorem}

The proof is in \cref{app:switch}.
By this theorem, a general-purpose solver such as a backward differentiation formula (BDF) integrates each operating step directly.
At initialization, at re-initialization after state estimation, and at each switch between operating steps, the solver takes the state variables as given, without a posteriori index reduction or consistent initialization.
The algebraic variables are solved at each time from the transferred state.

\subsection{Expressiveness and training targets of corrections}\label{sec:4.corr}

Corrections that fit the running model to operating data sit only on \rl{rate}-group outputs by \cref{inv:3}, which raises two questions: which mismatches they can close, and how their coefficients are obtained.
By \cref{inv:1,inv:3}, corrections leave $f_{0,m}$, $B_R$, and the quasi-steady balances unchanged. By \cref{inv:3} and \cref{tc:1}, they also leave the \rl{equilibrium}-group equations $g_S$ and their solution $z_S$ unchanged.
Suppose that the process follows an SbC model satisfying Axioms A1 and A2.
A corrected model can then coincide with that model in its equations only if every equation in which the two differ is a \rl{rate}-group algebraic equation other than the quasi-steady balances and the equations that sum flows.
Such a model is called a \textbf{true model} of the model.
The supposition that the process follows a true model underlies serial hybrid modeling and incremental identification, which keep the balances and learn only the rate equations  \citep{psichogios1992,brendel2006,srinivasan2012}.
Differences in compartments, flow connections, stoichiometry, or phase-equilibrium equations lie outside this supposition and therefore require swapping the equations concerned rather than corrections (\cref{sec:4.swap}).

Conversely, a correction allowed by \cref{inv:3} can make the reduced ODE of the model coincide with that of any true model, although \cref{inv:3} limits what a correction may receive.
To show this, the two models are compared, with their quantities distinguished by superscripts, as in $F^{\true}_m$ for the true model and $F^{\model}_m$ for the model.
The two models share $g_S$, which by \cref{tc:1} takes no \rl{rate}-group output. They therefore obtain the same equilibrium outputs $Z_S(x,u)$ at each $(x,u)$ that lies in $\proj_{(x,u)}D_m$ of both and at which $g_S=0$ has only one solution $z_S$ in the projection of $\mathcal{O}_m$.
With the equilibrium outputs equal, subtracting the closure-affine forms in \cref{eq:linear-form} of the two models, which share $f_{0,m}$ and $B_R$, gives the \textbf{discrepancy}, the difference of the rows of $x_M$ and $x_H$ of the reduced-ODE right-hand sides in \cref{eq:reduced-ode},
\begin{equation}\label{eq:deviation}
\begin{aligned}
&F^{\true}_{m,(M,H)}(x,u)-F^{\model}_{m,(M,H)}(x,u)\\
&\qquad=\sum_R B_R\bigl(x,Z_S(x,u),u\bigr)\\
&\qquad\qquad\times\bigl(Z^{\true}_{\Phi,R}(x,u)-Z^{\model}_{\Phi,R}(x,u)\bigr).
\end{aligned}
\end{equation}
Here $Z^{\true}_{\Phi,R}$ and $Z^{\model}_{\Phi,R}$ are the outputs of role $R$ in the two models.
The discrepancy therefore appears only in the output differences of \rl{rate}-group roles with differing equations.
Adding to those outputs the correction
\begin{equation}\label{eq:dR}
\begin{aligned}
d_R(x,u):={}&\Phi^{\true}_R\bigl(x,Z_S,Z^{\true}_\Phi,u\bigr)\\
&-\Phi^{\model}_R\bigl(x,Z_S,Z^{\true}_\Phi,u\bigr)
\end{aligned}
\end{equation}
gives a model whose reduced-ODE right-hand side coincides with the true model's, provided that this corrected model satisfies Axiom~A1~(iii).
\cref{inv:3} allows this correction, because $d_R$ is a function of the state variables and inputs alone.
Hence restricting the placement to the \rl{rate} group loses no expressiveness for closing the difference from a true model.

Incremental identification  \citep{brendel2006,kahrs2008,srinivasan2012} answers the remaining question, how correction coefficients are obtained, without solving the ODE.
It first computes the output and arguments of the equation to be corrected from measurements by other equations, called the \textbf{flux-estimation equations} of that equation.
Flux-estimation equations made only of balance-ODE rows and phase-state equations contain no correction and are the same in the true model.
If they determine the output and arguments uniquely, the values that they compute from measurements equal the true model's values and do not change while the correction coefficients are learned.
The coefficient that makes the corrected equation's output match these values at each time, when unique, is called the \textbf{training target}.
Hence learning such a correction is a regression onto training targets without solving the ODE.

\subsection{Solvability ranges to verify after swapping equations}\label{sec:4.swap}
When equations are swapped and corrections relearned, the range to verify again follows from \cref{thm:parts}.
The corollaries below take the two changes in turn, swapping a role equation and relearning a correction, and then show that no correction changes the \rl{equilibrium}-group equations.

\begin{corollary}[Swapping of role equations]\label{cor:swap}
In mode $m$ of an SbC model, let each \rl{equilibrium}- or \rl{rate}-group role $R$ have a solvability range $(V_R,W_R)$, and assume the following (S1)--(S3).
\begin{enumerate}[label=(S\arabic*),ref=(S\arabic*),leftmargin=2.4em,nosep]
\item $V_R=V^x_R\times V^u_R\times\prod_q V_{R,q}$, a product of open sets over $x$, $u$, and the outputs $q$ of other roles that $R$ receives.
\item If $R$ receives an output $q$ of role $R'$, then $\pi_q(W_{R'})\subseteq V_{R,q}$, where $\pi_q$ takes the components of $z_{R'}$ that form $q$.
\item $\mathcal{O}_m$ is the set of points $(x,z,u)$ at which $(x,u)$ satisfies the mode-specific inequalities and $(v_R,z_R)\in V_R\times W_R$ for every $R$.
\end{enumerate}
Then $\proj_{(x,u)}D_m$ consists of the $(x,u)$ that satisfy the mode-specific inequalities and lie in $V^x_R\times V^u_R$ for every $R$, and it therefore does not depend on the role equations.
Hence, if a role equation is swapped for one with the same $V_R$ and the same $\pi_q(W_R)$ for each output $q$ passed to other roles, and $\mathcal{O}_m$ is redefined by (S3) with the new solvability range, $\proj_{(x,u)}D_m$ does not change. Only the swapped equation then needs its solvability range verified again.
When a row of $x_D$ is swapped or the swap changes $\mathcal{O}_m$, the $C^1$ property of $f_{0,m}$, $B_R$, and the right-hand sides of the rows of $x_D$ on $\mathcal{O}_m$ needs verifying as well.
\end{corollary}

\begin{corollary}[Relearning of corrections]\label{cor:relearn}
In mode $m$ of an SbC model satisfying the assumptions of \cref{thm:parts}, let corrections according to \cref{inv:1,inv:3} change the equations $g_R$ of some roles $R$, and assume that each changed $g_R$ keeps its solvability range $(V_R,W_R)$.
Then the corrected model also satisfies the assumptions of \cref{thm:parts}.
Hence, after a correction is relearned, only (V1) and (V2) of each corrected $g_R$ on $V_R\times W_R$ need to be verified again.
\end{corollary}

\begin{corollary}[Phase equilibrium unaffected by corrections]\label{cor:eqfixed}
In mode $m$ of an SbC model, let corrections be made according to \cref{inv:3}.
Then the \rl{equilibrium}-group equations $g_S$, their solvability range, and their diagonal block $\mathcal{J}_S$ do not change.
\end{corollary}
\cref{app:parts} proves the three corollaries.
By \cref{cor:eqfixed}, relearning a correction requires no new verification of the solvability ranges of the bubble-point and phase-split equations.

\cref{cor:swap,cor:relearn} let the solvability ranges be verified on the quantities that a role receives rather than on the states of the assembled model.
The states that the assembled model will pass are unknown until it is integrated, whereas equipment and operation design values set the range of the received quantities in advance.
\Cref{alg:check}, called the \textbf{solvability-range test} below, therefore tests a replaced equation in two steps.
Its first step solves the role equations at points taken from this design range, without integrating the model.
Except at line~1 of \cref{alg:check}, where the solvability range is proven for every value of the corrected coefficient, a pass at these points is evidence for (V2), not a proof over the whole range.
Only an equation that fails the first step goes to the second step, which integrates the assembled model once at the set-point operating condition, called the \textbf{standard operating condition} below, and solves the equation again at the states of the trajectory, with the quantities set by operating conditions varied over their ranges.
The second step thus decides whether operation reaches a state at which the equation has no solution, the only place where computation stops.

The solvability-range test does not verify (V1), which the learner of a correction must therefore provide.
The training data delimit the validity domain of a hybrid model \citep{kahrs2007}.
The learner, such as a polynomial or a tanh network rather than a piecewise-constant decision tree, is chosen to be $C^1$ also outside the training range.
Saturating its output between bounds by tanh or similar also keeps the solvability range and $\mathcal{O}_m$ unchanged after relearning, provided that the role equation has the same solvability range for every fixed value of the correction between these bounds.
\begin{algorithm}[tp]
\caption{Two-step solvability-range test of a replaced \rl{rate}-group equation.}
\label{alg:check}
\small
\begin{algorithmic}[1]
\Require first step: the replaced $g_R(v_R,z_{\Phi,R})=0$ of a \rl{rate}-group role $R$, design bounds $\underline v_R$, $\overline v_R$, $N_{\mathrm{in}}$, $N_{\mathrm{face}}$, $N_{\mathrm{u}}$, $N_{\mathrm{s}}$, $\varepsilon$, and the solvability ranges of the roles $R'$ receiving $z_{\Phi,R}$; second step: the model of Definition~\ref{def:bacc} containing $g_R$, with its input range $\mathcal{U}$ and with $u$ at its set points (standard operating condition)
\Ensure pass or fail
\If{the solvability range of the uncorrected $g_R$ is proven for all values of the corrected coefficient}\Comment{first step; solvable by construction}
  \State \Return pass without sampling
\EndIf
\State $\mathcal{S}\gets{}$ $N_{\mathrm{in}}$ Latin-hypercube points of $[\underline v_R,\overline v_R]$ that satisfy the inequalities of $\mathcal{O}_m$, and up to $N_{\mathrm{face}}$ such points on each face\Comment{population: $v_R$, not operating conditions}
\ForAll{$v_R\in\mathcal{S}$}\Comment{(V2): a solution exists}
  \State solve $g_R(v_R,z_{\Phi,R})=0$ for $z_{\Phi,R}$ by Newton's method, then by least squares
  \If{no solution is found}
    \State go to line~\ref{alg:check-reach}
  \EndIf
\EndFor
\ForAll{$v_R$ among the first $N_{\mathrm{u}}$ points of $\mathcal{S}$}\Comment{(V2): unique and regular}
  \State solve from $N_{\mathrm{s}}$ random starting points
  \If{a start fails or reaches another solution, or $\sigma_{\min}(\partial g_R/\partial z_{\Phi,R})\le\varepsilon$}
    \State go to line~\ref{alg:check-reach}
  \EndIf
\EndFor
\ForAll{roles $R'$ that receive $z_{\Phi,R}$}\Comment{receiving role}
  \If{the componentwise range of the solutions $z_{\Phi,R}$ over $\mathcal{S}$ is not in the solvability range of $R'$}
    \State verify the solvability range of $R'$ again
  \EndIf
\EndFor
\State \Return pass\Comment{Theorem~\ref{thm:parts}}
\State integrate the model once at the standard operating condition; at each reached state $x(t)$, solve $g_R$ for $z_{\Phi,R}$ with $u$ varied over $\mathcal{U}$\label{alg:check-reach}\Comment{second step}
\State \Return fail if this integration, or one at a $u$ without a solution, stops; otherwise pass
\end{algorithmic}
\end{algorithm}

%% file: sec5.tex
\section{Case studies}\label{sec:5}

This section tests whether the guarantees of \cref{sec:4} hold in four situations in which plant staff change the model for changes in operation and production.
The model must keep computing through a phase appearance without re-solving its state, keep the unmeasured component totals when corrections are relearned, let a relearned correction be screened before use without simulating every operating condition, and lose no accuracy when an equilibrium deviation is fixed by swapping the equation rather than by correcting it.
Each situation also yields a design or operating guideline for the staff.
The situations follow a batch in time, during the batch (\cref{sec:5.boil}), after it (\cref{sec:5.bd}), and before the next batch (\cref{sec:5.oxid}), and end with a product changeover (\cref{sec:5.relearn}).

The two case studies treat batch distillation and gas--bubble--liquid semi-batch oxidation.
In both, the measurements come from a virtual plant whose true values are known.
Computations used Python and SciPy, integrating batch distillation with the BDF method and the oxidation with the Radau method.
Both processes can be written with \cref{tab:3}, and every operating step written by the rules had structural index 1.
\cref{tab:roles} lists the equations behind the results of this section by process, role, interfaces of \cref{tab:3} received and provided, and the change made.
Supplementary Section~S13 gives the structural index and numerical rank of each operating step and the allocation of all equations of both case studies.
\begin{table*}[tp]
\centering
\footnotesize
\caption{Equations behind the results of \S\ref{sec:5.boil}--\S\ref{sec:5.relearn}: process (R: batch distillation; O: semi-batch oxidation), role, interfaces of Table~\ref{tab:3} received and provided, and the change made.}
\label{tab:roles}
\setlength{\tabcolsep}{3pt}
\begin{tabularx}{\textwidth}{@{}llll>{\raggedright\arraybackslash}X@{}}
\toprule
\S & Equation & Role & In $\to$ out & Change \\
\midrule
5.1 R & Still phase split, enthalpy \cref{eq:E23,eq:E24} & \rl{mapping} & I11--I13 $\to$ I1 & $\beta$ also outside $[0,1]$ \\
5.1 R & Still vapor flow \cref{eq:E25} & \rl{transport} & I1 $\to$ I9 & --- \\
5.2 R & Stage efficiency \cref{eq:d6-murphree} & \rl{transport} & I1, I2 $\to$ I9 & (A) $\lambda$: allowed \\
5.2 R & Exchange of stage $j$ and $b(j)$ & \rl{transport} & I1 $\to$ I9 & (C) $\kappa$: allowed \\
5.2 R & Stage balance \cref{eq:d6-balance} & \rl{material accumulation} & I9 $\to$ $\dot x_M$ & (B$'$) $\delta$: excluded by (R3) \\
5.3 O & $N$-cell absorption \cref{eq:oxid-cell} & \rl{transport} & I1, I2 $\to$ I9 & M, D: allowed \\
5.4 R & Equilibrium ratios \cref{eq:E3} & \rl{mapping} & I11--I13 $\to$ I2 & Margules swap; factor on $K_i$: excluded by (R3) \\
\bottomrule
\end{tabularx}
\end{table*}

The batch distillation model extends the model in \crefrange{eq:E1}{eq:E9} of Example~1 to a 20-stage column.
The components and the operating pattern follow a literature example \citep{mujtaba2004}, whereas the property values and operating conditions are our assumptions.
\cref{tab:d6-setup} lists the values and the measurement and coefficient-search conditions; \cref{fig:proc-column} shows the equipment, variables, and differences between operating steps.
The still is compartment $j=0$, the stages are $j=1,\dots,N$ numbered from the top, and the drum is $j=N+1$.
The subscript rc denotes the receiver.
Stage $j$ receives liquid from compartment $a(j)$ above ($a(1)=N+1$, otherwise $j-1$) and vapor from $b(j)$ below ($b(N)=0$, otherwise $j+1$).
The equations added to Example~1 and the replaced balance equations are
\begin{align}
&J^{V}_{j}=J\ (j=0,\dots,N),\notag\\
&L_{j}=(1-\varphi_m)\,J\ (j=1,\dots,N), \etag\label{eq:d6-flow}\\
&\xi^{V}_{0,i}=\hat\xi^{V*}_{0,i},\notag\\
&\tilde\xi^{V}_{j,i}=\xi^{V}_{b(j),i}+E_i\bigl(\hat\xi^{V*}_{j,i}-\xi^{V}_{b(j),i}\bigr),\notag\\
&\xi^{V}_{j,i}=\tilde\xi^{V}_{j,i}\Big/\textstyle\sum_k\tilde\xi^{V}_{j,k}\quad(j=1,\dots,N), \etag\label{eq:d6-murphree}\\
&\dot n_{0,i}=L_{N}\,\xi^{L}_{N,i}-J\,\xi^{V}_{0,i},\notag\\
&\dot n_{j,i}=L_{j}\,\xi^{L}_{a(j),i}+J\,\xi^{V}_{b(j),i}\notag\\
&\qquad\quad-L_{j}\,\xi^{L}_{j,i}-J\,\xi^{V}_{j,i}\ (j=1,\dots,N),\notag\\
&\dot n_{N+1,i}=J\,\xi^{V}_{1,i}-J\,\xi^{L}_{N+1,i},\notag\\
&\dot n_{\mathrm{rc},i}=\varphi_m\,J\,\xi^{L}_{N+1,i}\ (\mathrm{DS}\ \text{only}). \etag\label{eq:d6-balance}
\end{align}
\cref{eq:d6-flow} is equimolar overflow, keeping stage liquid holdups constant.
\cref{eq:d6-murphree} sets the still vapor to equilibrium and the stage vapor by the Murphree equation, normalized to sum 1.
$\hat\xi^{V*}_{j,i}$ is the equilibrium vapor composition of \cref{eq:E3} normalized to sum 1, and $E_i$ the Murphree vapor efficiency of component $i$.
At $E_i=1$, the vapor leaving a stage is at equilibrium.
\rl{Mapping} determines the stage temperature as the output of the bubble-point condition (formulation B), and the corrections are added to this formulation.

\begin{table}[tbp]
\centering
\footnotesize
\caption{Simulation conditions of batch distillation (ideal solution with the Antoine equation).}
\label{tab:d6-setup}
\begin{tabularx}{\linewidth}{@{}l>{\raggedright\arraybackslash}X@{}}
\toprule
Components & cyclohexane (1), n-heptane (2), toluene (3) \\
Property constants & Supplementary Section~S17 \\
Stages, pressure & $N=20$, 101.325~kPa \\
Charge (still) & 2.93~kmol; mole fractions 0.407/0.394/0.199 \\
Holdups & stage 0.0009~kmol, drum 0.02~kmol; initially at the charge composition \\
Heat duty $q$ & $8.61\times10^{4}$~kJ/h (boil-up 2.75~kmol/h at the charge) \\
Operating steps & total reflux 0--2.54~h, then distillate withdrawal ($\varphi=0.2$, reflux ratio 4) until component 1 in the still falls to mole fraction 0.01 (6.17~h, data-generating model); inputs constant per step \\
Stage efficiency $E_i$ & 0.6/0.5/0.4 (data-generating model); 1 (reference model) \\
Integration & BDF; tolerance $10^{-8}$ relative, $10^{-11}$~kmol absolute; step $\le0.02$~h \\
Measurements & distillate composition every 0.02~h ($K=309$), noise-free for fitting; refits to 50 noisy sets per noise s.d.\ (0.005, 0.02) and to one set every 0.2~h \\
Validation & reflux ratios 2 and 8 with the coefficients fitted at 4 \\
Search & bounded Brent (SciPy), tolerance $10^{-6}$ on $c$; $\lambda\in[0.2,\,1.2]$, $\omega\in[-3,\,5]\times10^{-3}$, $\kappa\in[0,\,2]$; (B$'$): least squares, finite-difference Jacobian \\
\bottomrule
\end{tabularx}
\end{table}

\begin{figure}[tp]
\centering
\includegraphics[width=\linewidth]{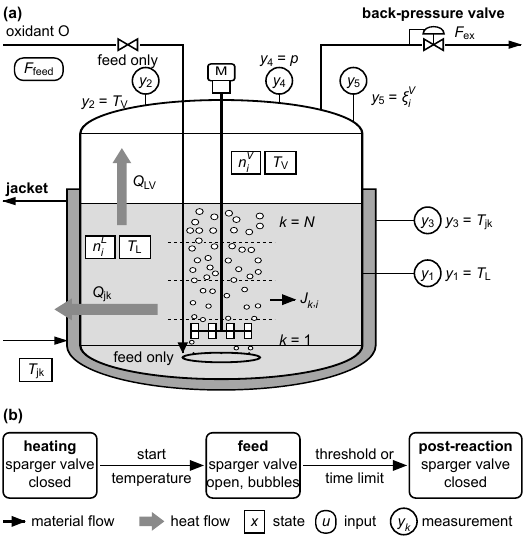}
\caption{Gas--bubble--liquid semi-batch oxidation: (a) equipment and variables in the feed step (symbols as in \cref{eq:oxid-bal,eq:oxid-cell}, and Section~S4); (b) operating steps, switched when the liquid reaches the start temperature and when the oxidant mole fraction in the headspace reaches the threshold or the time limit passes.}
\label{fig:proc-oxidation}
\end{figure}

In the gas--bubble--liquid semi-batch oxidation, oxidant O sparged as bubbles from the vessel bottom oxidizes substrate A in the liquid to product P and by-product B.
This process is shown as a type of real process: species are denoted by symbols, times are normalized (reference given in each figure or table), and parameters are altered values that keep only the orders of magnitude, listed in Supplementary Section~S4.
The operating steps are heating, feed, and post-reaction, with inputs constant within each and bubbles only in the feed step.
The model has three compartments, the liquid, the headspace above it, and the jacket.
Its 11 state variables are the amounts of A, O, P, and B in the liquid and in the headspace and the temperatures of the three compartments.
\cref{fig:proc-oxidation} shows equipment, variables, and step differences. Supplementary Section~S4 gives all equations.
The absorption equations follow the theory of gas--liquid reactions \citep{danckwerts1970} and the bubble-column correlation for the volumetric mass-transfer coefficient \citep{akita1973}.
Jacket and wall heat transfer follows the correlations for aerated vessels \citep{deckwer1980}.
The component conservation laws are
\begin{equation}\etag\label{eq:oxid-bal}
\dot n_i^{L}=R_i+J_i^{L},\qquad \dot n_i^{V}=J_i^{V},\qquad i\in\{\mathrm{A},\mathrm{O},\mathrm{P},\mathrm{B}\}
\end{equation}
$R_i$ is the net production rate of component $i$ by reaction.
$J_i^{L}$ and $J_i^{V}$ are the net flows into the liquid and the headspace, and both are outputs of \rl{transport}.
The absorption equation lies in this role.
It receives the sparged gas flow and composition, the liquid volume and concentrations, the bubble pressure, the Henry coefficients, and the volumetric mass-transfer coefficients.
It outputs the component flows into the liquid and those that the bubbles carry into the headspace.
It divides the liquid height into $N$ cells, treats the bubbles of each cell as one well-mixed gas, and connects the cells upward.
This is the $N$-cell model, and N1 denotes the model with one cell.
For cell $k$ it solves the quasi-steady balance of the bubbles
\begin{equation}\etag\label{eq:oxid-cell}
\begin{gathered}
0=F^{\mathrm{b}}_{k-1,i}-F^{\mathrm{b}}_{k,i}-J_{k,i},\qquad \xi_{k,i}=\frac{F^{\mathrm{b}}_{k,i}}{F^{\mathrm{b}}_k},\\
J_{k,i}=k_La_i\Bigl(\frac{F^{\mathrm{b}}_k}{F_{\mathrm{ref}}}\Bigr)^{\gamma}\frac{V_{\mathrm{L}}}{N}\Bigl(\frac{\xi_{k,i}\,p_{\mathrm{b}}}{K_i}-c_i\Bigr)
\end{gathered}
\end{equation}
Line 1 is the balance and composition of component $i$ of the bubbles in cell $k$. Line 2 gives the flow $J_{k,i}$ of $i$ from bubbles to liquid in cell $k$.
$F^{\mathrm{b}}_{k,i}$ is the component flow of the bubbles leaving cell $k$, with $F^{\mathrm{b}}_{0,i}$ the sparged flow, $F^{\mathrm{b}}_k$ its sum, $p_{\mathrm{b}}$ the bubble pressure, $K_i$ the Henry coefficient, and $V_{\mathrm{L}}/N$ the liquid volume of one cell.
The volumetric mass-transfer coefficient is $k_La_i$, the value at the reference bubble flow $F_{\mathrm{ref}}$, multiplied by the ratio of the bubble flow to $F_{\mathrm{ref}}$ raised to the power $\gamma$.

\subsection{Prediction through phase appearance during the batch}\label{sec:5.boil}
Every batch, the operator runs model predictions alongside operation.
At a switch between operating steps where a phase appears, such as the onset of boiling in the still, the carried-over state lies on the phase boundary.
A general DAE solver re-solves the state there for consistent initial values, and this root finding often fails to converge, stopping the prediction \citep{gopal1998,casella2021}.
This subsection tests whether the SbC formulation removes this root finding.
Without it, the formulation must restart from the carried-over state and integrate from the boundary as smoothly as from inside the two-phase region (\cref{thm:switch}~(a)).

The object is Example~1 with the still charged below its boiling point and heated in a step $\mathrm{HU}$ before total reflux $\mathrm{TR}$, so that boiling begins during the batch.
No vapor leaves the still in $\mathrm{HU}$.
The still balances are therefore $\dot n_i=0$ and $\dot H=Q$, and the temperature is $T=T_{\mathrm{ref}}+H/\sum_i n_i c_{p,i}$.
The step switches to $\mathrm{TR}$ at $t_{\mathrm b}$, when the event indicator $e=\sum_i K_i\xi_i^{L}-1$ reaches 0.
With still liquid and vapor merged into component amounts $n_i$ and total enthalpy $H$, the transition map from $\mathrm{HU}$ to $\mathrm{TR}$ is the identity, placing the carried-over state on the boundary, which Axiom~A2~(iii) allows.
Two-phase operating steps replace \cref{eq:E2,eq:E5} with the phase split in \cref{eq:E23} for vapor fraction $\beta$, total enthalpy in \cref{eq:E24} for temperature, vapor outflow to the column with residence time $\tau_{\mathrm V}$ in \cref{eq:E25}, and still balance in \cref{eq:E26}.
\begin{align}
&0=\sum_i\frac{\bar\xi_i(K_i-1)}{1+\beta(K_i-1)},\quad \bar\xi_i=\frac{n_i}{\sum_j n_j},\notag\\
&\xi_i^{L}=\frac{\bar\xi_i}{1+\beta(K_i-1)},\quad \xi_i^{V}=K_i\,\xi_i^{L}, \etag\label{eq:E23}\\
&0=\sum_i n_i c_{p,i}(T-T_{\mathrm{ref}})+\beta\sum_j n_j\sum_i\xi_i^{V}\Delta H_i-H, \etag\label{eq:E24}\\
&J=\beta\sum_j n_j\big/\tau_{\mathrm V},\qquad J_i^{V}=J\,\xi_i^{V}, \etag\label{eq:E25}\\
&\dot n_i=-J_i^{V}+J_i^{\mathrm{rf}},\notag\\
&\dot H=Q-\sum_i J_i^{V}\bigl(h_i^{L}+\Delta H_i\bigr)+\sum_i J_i^{\mathrm{rf}}h_i^{L}. \etag\label{eq:E26}
\end{align}

We compare two formulations of the still: the SbC formulation, which merges still liquid and vapor and extends the phase split beyond the boundary \citep{whitson1989}, and a formulation whose phase split restricts the vapor fraction to 0--1.
Both restart from the carried-over state as the initial value.
The KPIs are whether restarting required re-solving the state and the number of BDF Newton failures in the 0.05~h after restart.
The SbC formulation passes this test if it restarts without re-solving and has as few Newton failures as starts from interior points of the admissible region.

\cref{tab:boil-run} gives the steps and Newton failures of each start.
The SbC formulation restarted without re-solving from the state carried over at the boiling-onset switch (0.605~h), with 0 Newton failures in the 0.05~h after restart, as in the two starts from the interior.
The post-switch point lay on the boundary, with vapor fraction $2.6\times10^{-15}$.
The extended phase-split equations were nonetheless regularly solvable there, with a Jacobian determinant of 2702.
The vapor fraction then grew at 0.497 per hour, and the state moved into the two-phase region.
The computation with the formulation restricting the vapor fraction to 0--1 stopped at the first step, and continuing required re-solving the state.
Supplementary Section~S12 shows temperature, vapor fraction, and step size over time.
Hence the SbC formulation removes the re-solving at the boiling onset, and the operator obtains the batch prediction to the end without stopping.

\begin{table}[tp]
\centering
\footnotesize
\caption{Solver behavior in the first 0.05~h after each start of the still of Example~1, at the boiling onset and at interior points. In the extended runs, \crefrange{eq:E23}{eq:E26} are defined also outside $0\le\beta\le1$.}
\label{tab:boil-run}
\begin{tabularx}{\linewidth}{@{}>{\raggedright\arraybackslash}Xlcc@{}}
\toprule
Start & Phase split & Steps & Rejected \\
 & & & (Newton / error) \\
\midrule
Boiling onset (on the boundary) & extended & 105 & 0 / 4 \\
$t=0$ (interior) & extended & 38 & 0 / 1 \\
$\mathrm{TR}\to\mathrm{DS}$ (interior) & extended & 60 & 0 / 0 \\
Boiling onset (on the boundary) & $\beta\in[0,1]$ & \multicolumn{2}{c}{stops at the first step} \\
\bottomrule
\end{tabularx}
\end{table}

\subsection{Relearning corrections after the batch}\label{sec:5.bd}

After a batch, the corrections are relearned from its operating data, and the model then decides the product switching times and amounts of the next batch.
Current hybrid models often add the correction to the balance equations as a learner term (parallel hybrid modeling \citep{vonstosch2014}) and choose corrections by their fit to measurements.
Such a correction can shift the component totals in unmeasured compartments while the prediction still fits the measurements, and the product amounts are then misjudged without anyone noticing.
This subsection tests whether SbC corrections, placed on \rl{rate}-group outputs (\cref{sec:3.bacc}), conserve these totals while fitting the distillate composition as closely as corrections added to the balance equations.

The object is the batch distillation of \cref{sec:5}.
In place of a real plant, a true model (\cref{sec:4.corr}) generated the distillate-composition measurements.
It differs from the reference model only in the stage efficiencies $E_i$, which it sets to 0.6, 0.5, and 0.4 by component, and its discrepancy in \cref{eq:deviation} therefore lies only in \rl{transport} outputs.

\begin{figure}[tp]
\centering
\includegraphics[width=\linewidth]{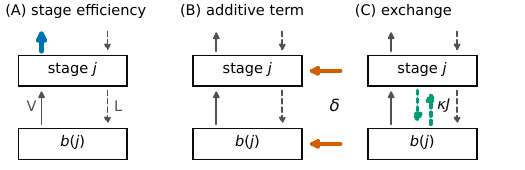}
\caption{Placements of the compared corrections between stage $j$ and the compartment $b(j)$ below it. Thin arrows show the vapor (V, solid, up) and liquid (L, dashed, down) flows of the reference model.}
\label{fig:d6-placement}
\end{figure}

Four corrections are compared, (A) and (C) on the SbC side and (B) and (B$'$) on the parallel side.
\cref{fig:d6-placement} shows what each changes between stage $j$ and compartment $b(j)$ below.
The four corrections are defined as follows.
\begin{enumerate}[leftmargin=3.2em,nosep]
\item[(A)] Stage efficiency. The efficiency in \cref{eq:d6-murphree} is the reference 1 times a factor $\lambda$ common to all components. This factor is a correction on a \rl{rate}-group output.
\item[(B)] Additive term. The term $\delta_{j,i}=\omega\,J\bigl(\xi^{V}_{j,i}-\xi^{L}_{j,i}\bigr)$ is added to the stage component balance of \cref{eq:d6-balance}.
\item[(B$'$)] Additive term with per-stage coefficients. One coefficient for each of the 20 stages multiplies the composition difference between the vapor leaving the stage and that entering from below, and the product is added to the stage component balance. Its 20 coefficients let it fit at least as well as (A).
\item[(C)] Exchange between stages. The amount $e_{j,i}=\kappa\,J\bigl(\xi^{L}_{b(j),i}-\xi^{L}_{j,i}\bigr)$ carried by liquid flowing equally up and down between stage $j$ and compartment $b(j)$ below is added to the balance of $j$ and subtracted from that of $b(j)$. This term can be rewritten as a \rl{transport} output.
\end{enumerate}
(A) and (C) therefore keep the totals, whereas (B) and (B$'$) add terms to the stage balances and shift them.

Only the distillate composition is measured, and the corrected equations have no flux-estimation equations (\cref{sec:4.corr}).
Each correction's coefficients ($\lambda$, $\omega$, the per-stage coefficients, or $\kappa$) were therefore fitted by integrating the corrected model with the initial state, inputs, and switching times of the true model and minimizing the root-mean-square error of distillate composition
\begin{equation}\etag\label{eq:d6-objective}
\mathcal{J}(c)=\Bigl(\frac{1}{3K}\sum_{k=1}^{K}\sum_{i=1}^{3}\bigl(\xi^{L}_{N+1,i}(t_k;c)-\xi^{L,\mathrm{meas}}_{N+1,i}(t_k)\bigr)^2\Bigr)^{1/2}
\end{equation}
where $c$ denotes the correction coefficients and $t_k$ the measurement times.
The KPI is the maximum relative deviation of each unmeasured whole-system component amount from the charge.
The SbC corrections pass this test if they keep the totals exact to rounding error and a parallel form that fits at least as well as (A) shifts them by more than 1\%.

\cref{tab:d6-results} lists, for each correction, the fit $\mathcal{J}$ and the relative deviations of the total amounts and stage holdups.
Supplementary Section~S5 gives all seven parallel forms tried, including (B) and (B$'$), and the time courses.
The total amounts of (A) and (C) deviated only by rounding error, while (B$'$) fitted better than (A) ($\mathcal{J}$ 0.0039 against 0.0046) yet shifted the total amounts by up to 59\%.
Hence the SbC placement of corrections, not their fit, keeps the unmeasured totals correct, and the process engineer plans the next batch with this model.

\begin{table}[tp]
\centering
\footnotesize
\caption{Fit $\mathcal{J}$ and relative deviation of the total amounts and stage holdups for each correction. The deviation of the total amounts is the range over the three components, and that of the stage holdups is divided by 0.0009~kmol.}
\label{tab:d6-results}
\setlength{\tabcolsep}{1.8pt}
\begin{tabular}{@{}llll@{}}
\toprule
 & & \multicolumn{2}{c}{Relative deviation} \\
\cmidrule(lr){3-4}
Correction & $\mathcal{J}$ & Total amounts & Stage holdups \\
\midrule
Reference & 0.0275 & $\le 4\times10^{-15}$ & $2\times10^{-12}$ \\
(A) & 0.0046 & $\le 4\times10^{-15}$ & $2\times10^{-12}$ \\
(B) & 0.0266 & {\bfseries 0.012--0.017} & $4\times10^{-13}$ \\
(B$'$) & 0.0039 & {\bfseries 0.33--0.59} & $2\times10^{-12}$ \\
(C) & 0.0045 & $\le 3\times10^{-15}$ & $1\times10^{-12}$ \\
\bottomrule
\end{tabular}

\end{table}

\subsection{Screening corrections before the next batch}\label{sec:5.oxid}
Before the next batch starts, a relearned correction may be used only if the corrected model computes over the whole operating range.
The usual procedure, called \textbf{pre-use simulation} below, integrates the assembled model at preselected operating conditions and accepts the correction if every integration finishes.
Because its coverage is limited to these conditions, a correction whose model has no solution at another operating condition passes pre-use simulation, and the prediction then stops when operation reaches that condition.
The solvability-range test of \cref{sec:4.swap} instead verifies only the corrected role's equations over the design range of what they receive, and thereby covers the whole operating range without integrating the assembled model.
This subsection tests whether the solvability-range test replaces pre-use simulation: it must detect every integration stop with no false alarm, using fewer integrations.

The object is the gas--bubble--liquid semi-batch oxidation of \cref{sec:5}.
The corrected quantity is the oxidant absorption from bubbles into the liquid, computed by six $N$-cell models in \cref{eq:oxid-cell} (N1, N2, N3, N5, N10, and N20).
The corrections take the two forms that rule (R3) allows: M multiplies the absorption by a positive value, and D adds a value $d$ to the absorption of each cell.
Each form was learned from virtual-plant data in six settings, giving 12 corrections, M1--M6 and D1--D6 (Supplementary Section~S16).
Their 72 combinations with the six $N$-cell models are called \textbf{model configurations}, and D1N10, for example, denotes D1 in N10.
An operating condition is a pair of the oxidant sparging flow rate (set point \textpm10\%) and the stirring speed, which the model takes as a factor of 0.2--1.1 on $k_La_i$.

Three procedures detect, for every model configuration, an integration stop anywhere in the operating range.
P1 applies the solvability-range test (\cref{alg:check}) to the corrected \cref{eq:oxid-cell}.
P2 and P3 are pre-use simulation.
P2 integrates only at the standard operating condition, 72 integrations in all, and P3 also integrates at up to six lower factors, 384 in all (Supplementary Section~S14).
Detections are judged by integration at 20 \textbf{evaluation operating conditions} drawn at random from the range.
A \textbf{missed detection} is detecting no stop although an evaluation integration stops, and a \textbf{false alarm} is detecting a stop although none does.
The effort is the number of integrations used for detection.

\begin{figure}[tp]
\centering
\includegraphics[width=\linewidth]{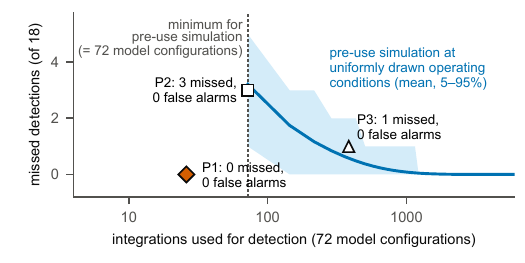}
\caption{Missed detections against the integrations used for detection. Markers show P1--P3, each labeled with its number of false alarms. The line and the band show the mean and the 5--95\% range for pre-use simulation at operating conditions drawn uniformly from the operating range.}
\label{fig:oxid-bands}
\end{figure}

\cref{fig:oxid-bands} plots the missed detections against the integrations used for detection, with the number of false alarms beside each procedure and a curve for pre-use simulation at uniformly drawn operating conditions.
P1 had no missed detections and no false alarms and used 26 integrations.
Of the 18 stopping model configurations, P2 missed three with 72 integrations and P3 one with 384.
Pre-use simulation at uniformly drawn conditions needs 936 integrations to miss none with a probability of 90\%.
P1 passed all 36 configurations of form M without sampling (Supplementary Section~S4.3).
Its second step passed the five configurations that its first step failed but that stop nowhere in the range (Supplementary Section~S14).

\begin{figure}[tp]
\centering
\includegraphics[width=\linewidth]{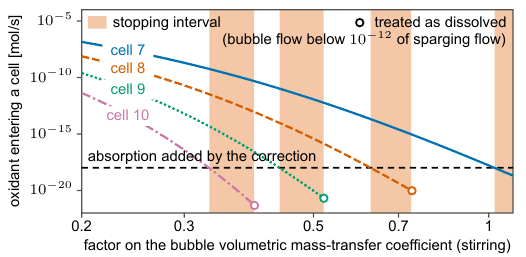}
\caption{Integration stops of D1N10 at the start of feeding at the set-point sparging flow rate. The lines show the oxidant entering cells 7--10 against the stirring factor, and the dashed line shows the absorption $d$ that the correction adds to each cell. The integration stops in the shaded intervals, where the oxidant entering a cell lies below $d$, and finishes beyond the open circles, where the bubbles entering the cell are treated as dissolved.}
\label{fig:oxid-mech}
\end{figure}

Pre-use simulation misses these stops because D1, D2, and D5 add an almost zero $d$ ($1.0\times10^{-18}$~mol/s for D1N10).
They were learned at the standard operating condition, where both the virtual plant and the reference model dissolve more than 99.7\% of the oxidant.
A cell balance then has no solution only when the oxidant entering the cell falls below $d$, just before the bubbles entering it dissolve completely.
The model therefore stops only in a narrow interval of the stirring factor for each cell, shaded in \cref{fig:oxid-mech} for D1N10.
Pre-use simulation detects the stop only if one of its preselected conditions falls in such an interval.
The solvability-range test, by contrast, chooses no operating conditions.
Its first step solves the corrected cell balances over the design range of their inputs.
Its second step varies the flow rate and the factor over their whole ranges at the start of feeding, where these stops occur.

Hence the solvability-range test, which covers the whole operating range, replaces pre-use simulation in deciding whether to use a relearned correction, and corrections written in the multiplicative form need neither sampling nor integration.

\subsection{Swapping equations at a product changeover}\label{sec:5.relearn}
At a changeover to a new product grade, the corrections are relearned from that grade's operating data.
If the reference model's vapor--liquid equilibrium deviates from reality, the distillate composition is mispredicted and the product switching time misjudged.
Current hybrid models often fix this deviation by multiplying the equilibrium ratios by a learner correction, which no thermodynamic relation such as the Gibbs--Duhem equation constrains, unlike Gibbs--Duhem-informed learned activity-coefficient models \citep{rittig2023}.
The SbC architecture instead swaps the equilibrium equation for another thermodynamic equation and fits its coefficients (\cref{cor:swap}).
This subsection tests whether the swap keeps the equilibrium thermodynamically consistent while predicting the distillate composition, on the operations used for training, as accurately as the learner correction.

The measurements of the batch distillation come from a virtual column with the stage efficiencies of \cref{sec:5.bd} and a Wilson equilibrium with literature coefficients \citep{nagata1973}.
On the SbC side, models 2 and 3 of \cref{tab:relearn} swap the equilibrium equation for the three-suffix Margules activity-coefficient equation and fit its coefficients.
On the other side, models 4 and 5 multiply the equilibrium ratios of components 1 and 3 by a learner correction $\exp g_i(\xi^{L},T)$, where $g_i$ is linear in liquid composition and temperature.
Both sides also fit the stage-efficiency correction ratio.

As in \cref{sec:5.bd}, the coefficients minimize $\mathcal{J}$ of \cref{eq:d6-objective} on the training batches.
These batches are at reflux ratio 4 for models 2 and 4 and at reflux ratios 2, 4, and 8 for models 3 and 5, as in operation that mixes reflux ratios \citep{diwekar2011,lopes2010}.
The same $\mathcal{J}$ measures accuracy at reflux ratios 2, 4, and 8 and, for models 2 and 4, in situations absent from training: three other charge compositions and a column pressure of 60~kPa.
The Gibbs--Duhem residual over the composition simplex measures consistency.
Two values of $\mathcal{J}$ within 0.005 of each other count as a tie, because a composition error of 0.005 shifts the product switching time by at most one measurement interval of 0.02~h (Supplementary Section~S6).
The swap passes this test if model 3 ties with model 5 at every reflux ratio.

\cref{tab:relearn} gives $\mathcal{J}$ by model and reflux ratio.
The swap trained at all three ratios (model 3) tied with the learner correction (model 5) at every ratio, with a $\mathcal{J}$ 2.4--3.2 times as large but only 0.0013--0.0021 above it.
Trained at reflux ratio 4 alone, the swap (model 2) lost to the learner correction (model 4) at reflux ratio 2.
The learner correction left a Gibbs--Duhem residual of up to 1.2, whereas the swapped Margules equation satisfies the Gibbs--Duhem equation identically.
The refitted equilibrium equations also passed the verification that \cref{cor:swap} requires: their bubble-point equations increased with temperature and had one root at all 231 composition grid points.
\cref{tab:extrap} gives $\mathcal{J}$ of models 2 and 4 in situations absent from training.
Model 2 lost with the heavy-rich charge but won at the changed pressure, as did model 3 against model 5.
Hence the swap keeps the equilibrium thermodynamically consistent while predicting the distillate composition as accurately as a learner correction, provided that the process engineer fits its coefficients on batches spanning the operated reflux ratios and charge compositions.

\begin{table}[tp]
\centering
\footnotesize
\caption{Distillate-composition error $\mathcal{J}$ of the reference model and of the relearned models, which all also fit the stage efficiency. Coef.: number of fitted coefficients.}
\label{tab:relearn}
\setlength{\tabcolsep}{2pt}
\begin{tabularx}{\linewidth}{@{}c>{\raggedright\arraybackslash}Xccccc@{}}
\toprule
 & & & & \multicolumn{3}{c}{Reflux ratio} \\
\cmidrule(lr){5-7}
No. & Model & Coef. & Fitted at & 4 & 2 & 8 \\
\midrule
1 & Reference & 0 & --- & 0.0486 & 0.0305 & 0.0494 \\
2 & SbC, Margules & 9 & 4 & 0.0006 & 0.0093 & 0.0043 \\
3 & SbC, Margules & 9 & 2, 4, 8 & 0.0022 & 0.0032 & 0.0029 \\
4 & Unrestricted, $K_i$ factor & 9 & 4 & 0.0004 & 0.0027 & 0.0032 \\
5 & Unrestricted, $K_i$ factor & 9 & 2, 4, 8 & 0.0009 & 0.0011 & 0.0009 \\
\bottomrule
\end{tabularx}
\end{table}

\begin{table}[tp]
\centering
\footnotesize
\caption{Distillate-composition error $\mathcal{J}$ of models 2 (SbC) and 4 (unrestricted) of Table~\ref{tab:relearn} in situations absent from the training batches.}
\label{tab:extrap}
\setlength{\tabcolsep}{3pt}
\begin{tabularx}{\linewidth}{@{}>{\raggedright\arraybackslash}Xcc@{}}
\toprule
Situation & Model 2 & Model 4 \\
\midrule
Heavy-rich charge (0.15/0.25/0.60) & 0.114 & \textbf{0.016} \\
Light-rich charge (0.70/0.20/0.10) & 0.0006 & 0.0007 \\
Middle-rich charge (0.20/0.60/0.20) & 0.0049 & 0.0039 \\
Column pressure 60~kPa, training charge & \textbf{0.0013} & 0.077 \\
\bottomrule
\end{tabularx}
\end{table}

%% file: sec7.tex
\section{Conclusions}\label{sec:7}

This paper addresses operational models of multi-mode batch and semi-batch processes divided into finitely many well-mixed compartments (stages included) whose balances are closed with equilibria and overall transport coefficients.
For these models, we proposed the SbC architecture, a reference architecture on top of existing modeling languages that assigns each equation to one of seven roles and fixes how roles depend on one another, which roles hold the conservation laws, and where corrections act.
Under stated assumptions, we proved three guarantees, each confirmed in the case studies:
\begin{itemize}[leftmargin=2.4em]
\item \textbf{Solvability by construction}
Solvability composes from roles to models.
Once every role's equations are verified over their solvability ranges, every assembled model is index 1 in each operating step with a unique solution within those ranges.
Merging the phases in equilibrium let the batch-distillation model run through the onset of boiling without consistent initialization, where general-purpose DAE solvers often fail.
\item \textbf{Conservation under any correction}
Because corrections act only on \rl{rate}-group outputs, no correction can alter the phase-equilibrium calculation or violate a balance.
Fitted only to distillate measurements, corrections conserved the unmeasured totals to rounding error, whereas one added to the balance equations fitted better but shifted them by up to 59\%.
\item \textbf{Verification confined to the change}
Swapping a constitutive equation or relearning a correction requires verifying only the changed equation over its solvability range, with no whole-model analysis.
In a semi-batch oxidation, this verification found, without integrating the model, every relearned correction that would stop the computation in operation, including those missed by simulations at selected conditions.
An equilibrium equation swapped and refitted over the operating range matched the accuracy of a learner correction on the equilibrium ratios while remaining thermodynamically consistent.
\end{itemize}

When building a model, the engineer assigns each equation to its role and verifies each role's solvability range once.
For models generated from ontology-based plant descriptions \citep{preisig2021}, the architecture also fixes each equation's place and dependencies and supplies the role-by-role verification needed after assembly.
Without changing the roles, the rules extend by rewriting equations in other admissible forms or by adding interfaces for new kinds of dependency to the table.
Both theorems, and the known results applied with them, remain valid as long as the extended table satisfies (C1)--(C3).

In operation, digital-twin models are then updated batch after batch without whole-model analysis.
Within a batch, merging the phases in equilibrium keeps predictions running through switches where a phase appears.
After each batch, the corrections are relearned from its measurements by regression or trajectory fitting before the next batch's product amounts are planned with the updated model.
History variables such as fouling factors and catalyst activity carry their end-of-batch estimates into the next batch, provided its initial state lies in the admissible region.
Before the next batch, the engineer adopts a relearned correction once the corrected equation passes the solvability-range test, which integrates the model only for an equation that fails the first step.
At a grade changeover, the engineer swaps and refits an equilibrium or rate equation and verifies only that equation.
The corrections thus capture what all batches share and the state what varies between them, while the updated model can feed real-time optimization or run-to-run control \citep{bonvin2006,chachuat2009}.

Hence, layered on existing tools, the SbC architecture lets hybrid models of batch processes be reconfigured rather than rebuilt and kept in service from construction through operation, provided that corrections are learned by regression or fitting and that changes of product grade or equipment can be expressed without changing the roles, the interface table, or the rules.

%% file: appendix_a.tex
\section{Proofs of the theorems}\label{app:A}
\setcounter{equation}{0}
\renewcommand{\theequation}{A.\arabic{equation}}

\subsection{Known results used in the main text and the proofs}\label{app:known}

\paragraph{Implicit function theorem}
If $g(x,z,u)$ is $C^1$ on an open set, vanishes at $(x_0,z_0,u_0)$ and has nonsingular $\partial g/\partial z$ there, then there exist neighborhoods $N$ of $(x_0,u_0)$ and $N'$ of $z_0$ and a $C^1$ map $Z\colon N\to N'$ such that $g(x,z,u)=0$ and $z=Z(x,u)$ are equivalent in $N\times N'$ \citep{krantz2013}.

\paragraph{Local existence and uniqueness of solutions, and extension of maximal solutions}
Assume that $F(t,x)$, on an open set $\Omega$ in $(t,x)$ space, is continuous in $t$ and locally uniformly Lipschitz in $x$.
Then from every $(t_0,x_0)\in\Omega$ a solution of $\dot x=F(t,x)$ exists uniquely on a right neighborhood of $t_0$ and extends uniquely to a maximal interval $[t_0,t^{+})$ \citep[Ch.~3]{khalil2002}.
If $t^{+}$ is before the right end of the interval on which $F$ is continuous, then for every bounded closed set contained in $\Omega$, $(t,x(t))$ lies outside it from some time until $t^{+}$.
If the left limit at the right end of the interval lies in $\Omega$, then the solution can be continued with that value as the initial value.
This paper applies these results to $F(t,x)=F_m(x,u(t))$ on each subinterval on which $u$ is continuous. At each discontinuity of $u$, the solution on the next subinterval starts from the value at the end of the previous one if that value lies in the domain of the next subinterval.
The joined solution is continuous and has one-sided limits of its derivative at the discontinuities of $u$, and is $C^1$ at other times.

\paragraph{Solutions of a mode}
A solution of mode $m$ is a pair of a continuous $x$ and a piecewise continuous $z$ on an interval that, except at finitely many times, lies in the admissible region $D_m$ and satisfies \cref{eq:dae-a}.
Uniqueness of solutions means that any two solutions have the same state variables and the same algebraic variables except at finitely many times.

\paragraph{Properties of semi-explicit index-1 DAEs}
The \textbf{differentiation index} is the minimum number of differentiations of $0=g$ in $t$ needed to determine $\dot z$ \citep[Ch.~2]{brenan1996}.
If $\partial g/\partial z$ is nonsingular, one differentiation determines $\dot z$, and the index is therefore 1 (semi-explicit index 1).
If $\partial g/\partial z$ is singular at every point, one differentiation does not suffice, and the index is at least 2 or undefined.
In each mode of a multi-mode DAE model satisfying Axioms A1 and A2, the three known results of \cref{sec:4.index1} hold, namely the map $Z_m$ with the reduced ODE in \cref{eq:reduced-ode}, the consistency of every point of the projection as an initial value, and the maximal solution.
The first holds because the local $Z$ of the implicit function theorem joins, by Axiom~A1~(iii), into one $C^1$ map on all of $\proj_{(x,u)}D_m$.
The projection $\proj_{(x,u)}D_m$ is open because the theorem's neighborhoods and $\mathcal{O}_m$ are open, and $F_m$, being $C^1$, is locally Lipschitz in $x$.
The second holds because a solution of $\dot x=F_m(x,u(t))$ from $x_0$ together with $z=Z_m(x,u)$ solves the mode.
The third follows from the local existence, uniqueness and extension results above.
The algebraic variables $z=Z_m(x,u)$ are continuous except at the discontinuities of $u$.

\paragraph{Determinant of a block triangular matrix}
If the rows and columns of a matrix are permuted into block lower triangular form with square diagonal blocks, its determinant is $\pm1$ times the product of the determinants of the diagonal blocks.

\subsection{Definitions used in the proofs}\label{app:defs}

Terms that the main text defines in words have the precise meanings given in this subsection.

\begin{definition}[Volume--class assignment]\label{def:units}
A \textbf{volume--class assignment} of the state variables $x=(x_1,\dots,x_{n_x})$ of mode $m$ is a triple of a finite set $\Pi_m$, a surjection $\unit_m\colon\{1,\dots,n_x\}\to\Pi_m$, and a map $\kind_m$ that assigns to each index $a$ one of the following \textbf{quantity classes}, such that (u1) and (u2) below hold.
The quantity classes are labels, one for the amount of each component $i$ ($i=1,\dots,n_c$), one each for energy and temperature, and one for each distribution or history variable.
\begin{enumerate}[label=(u\arabic*),leftmargin=2.4em,nosep]
\item The map that sends index $a$ to $(\unit_m(a),\kind_m(a))$ is injective.
\item No balance volume has both a coordinate of quantity class energy and one of quantity class temperature.
\end{enumerate}
An element of $\Pi_m$ is called a \textbf{balance volume}.
An entry of the state variables whose quantity class is the amount of a component or energy is called a \textbf{conserved coordinate}, and every other entry a \textbf{non-conserved coordinate}.
The coordinates whose quantity class is the amount of a component form the vector $x_M$, those whose quantity class is energy or temperature form $x_H$, and those whose quantity class is a distribution or history variable form $x_D$.
\end{definition}

\begin{definition}[Explicit and implicit sets]\label{def:explicit-set}
The algebraic equations in \cref{eq:dae-b} are written entrywise as $g_m=(g_{m,1},\dots,g_{m,n_z})$ and the algebraic variables as $z=(z_1,\dots,z_{n_z})$.
Let $\mathcal{K}\subseteq\{1,\dots,n_z\}$ be a set of equation indices and $\mathcal{Z}\subseteq\{1,\dots,n_z\}$ a set of variable indices with the same number $n$ of elements.
The pair $(\mathcal{K},\mathcal{Z})$ is \textbf{explicit} if there exist bijections $\pi\colon\{1,\dots,n\}\to\mathcal{K}$ and $\pi'\colon\{1,\dots,n\}\to\mathcal{Z}$ such that, for every $i=1,\dots,n$, the function $z_{\pi'(i)}-g_{m,\pi(i)}(x,z,u)$ does not have $z_{\pi'(i)},z_{\pi'(i+1)},\dots,z_{\pi'(n)}$ as arguments.
A pair that is not explicit is called \textbf{implicit}.
\end{definition}

For an explicit pair, $\partial g_{m,\pi(i)}/\partial z_{\pi'(i)}$ is identically 1 and, if $i'>i$, $\partial g_{m,\pi(i)}/\partial z_{\pi'(i')}$ is identically 0.
Hence $(\partial g_{m,k}/\partial z_j)_{k\in\mathcal{K},\,j\in\mathcal{Z}}$ is, up to row and column permutations ($\pi$, $\pi'$), a lower triangular matrix with unit diagonal, and its determinant is $\pm1$.

\begin{definition}[Set in equilibrium and phase-split map]\label{def:merge-word}
Consider a set $\Pi_{\mathrm{gr}}$ of balance volumes of mode $m$ that has no coordinate of quantity class temperature and whose non-conserved coordinates have mutually distinct quantity classes.
Let $x_{\mathrm{gr}}$ be the vector of the conserved coordinates among the state variables of $\Pi_{\mathrm{gr}}$.
Let the summing map $\tot$ be the linear map that sums the coordinates of $x_{\mathrm{gr}}$ for each quantity class, and let $x_{\mathrm{tot}}:=\tot(x_{\mathrm{gr}})$.
The set $\Pi_{\mathrm{gr}}$ must satisfy $\dim x_{\mathrm{tot}}<\dim x_{\mathrm{gr}}$, that is, it must have at least two conserved coordinates of the same quantity class.
Such a set $\Pi_{\mathrm{gr}}$ is \textbf{in equilibrium} if there exist a part $z_{\mathrm{gr}}$ of the algebraic variables and $\dim z_{\mathrm{gr}}+\dim x_{\mathrm{gr}}-\dim x_{\mathrm{tot}}$ algebraic equations $g_{\mathrm{gr}}$ whose only arguments are $(x_{\mathrm{gr}},z_{\mathrm{gr}},u)$.
A \textbf{phase-split map} $\Split$ is a $C^1$ map on some open set of $(x_{\mathrm{tot}},u)$ that, at each point of that set, gives the unique solution of the system $\tot(x_{\mathrm{gr}})=x_{\mathrm{tot}}$, $g_{\mathrm{gr}}=0$ for which $(x_{\mathrm{gr}},z_{\mathrm{gr}},u)$ lies in $\mathcal{W}_m$, and is such that the Jacobian of this system with respect to $(x_{\mathrm{gr}},z_{\mathrm{gr}})$ is nonsingular at that solution.
Here $\mathcal{W}_m$ is the projection of $\mathcal{O}_m$ onto the coordinates $(x_{\mathrm{gr}},z_{\mathrm{gr}},u)$, and it is open since it is the projection of an open set.
For $\Pi_{\mathrm{gr}}$ that is in equilibrium and has a phase-split map, an \textbf{interphase flux} $J_{\mathrm{gr}}$ is a vector of algebraic variables that appear only in the right-hand side $f_{\mathrm{gr}}$ of the state equations of $x_{\mathrm{gr}}$ and enter it as $f_{\mathrm{gr}}=f_{\mathrm{gr}}^{0}+B_{\mathrm{gr}}J_{\mathrm{gr}}$, where $f_{\mathrm{gr}}^{0}$ does not depend on $J_{\mathrm{gr}}$ and $B_{\mathrm{gr}}$ is an injective constant matrix with $\dim x_{\mathrm{gr}}-\dim x_{\mathrm{tot}}$ columns satisfying $\tot\circ B_{\mathrm{gr}}=0$.
Further, $\mathcal{O}_m$ must not restrict the values of $J_{\mathrm{gr}}$, that is, when the other coordinates are fixed, it must contain every value of the coordinates of $J_{\mathrm{gr}}$.
\end{definition}

The identity $\tot\circ B_{\mathrm{gr}}=0$ says that the interphase flux does not change the totals.

The uniqueness is restricted to $\mathcal{W}_m$ because phase-equilibrium equations have nonphysical solutions.
For example, two-phase equilibrium written as equal-fugacity equations with one equation of state for both phases always has a trivial solution with identical phase compositions.
The rule of \cref{sec:2.3} for Axiom~A1~(iii) requires $\mathcal{O}_m$ to exclude such nonphysical roots. Including in $\mathcal{O}_m$ the inequality that the phase compositions differ excludes this one.

\begin{definition}[Merging]\label{def:merge}
Consider $\Pi_{\mathrm{gr}}$ that is in equilibrium and has a phase-split map and interphase fluxes (\cref{def:merge-word}).
As in \cref{sec:2.2.merge}, the state variables, algebraic variables, and algebraic equations of the original model are split into $(x_{\mathrm{gr}},x_{\mathrm{r}})$, $(z_{\mathrm{gr}},J_{\mathrm{gr}},z_{\mathrm{r}})$, and $(g_{\mathrm{gr}},g_{\mathrm{r}})$.
\textbf{Merging} $\Pi_{\mathrm{gr}}$ rewrites the original model into the \textbf{merged model} defined by (a)--(d) below.
\begin{enumerate}[label=(\alph*),ref=(\alph*),leftmargin=2.4em,nosep]
\item The state variables are $x'=(x_{\mathrm{tot}},x_{\mathrm{r}})$, and the algebraic variables are $z'=(x_{\mathrm{gr}},z_{\mathrm{gr}},z_{\mathrm{r}})$. The set of balance volumes is obtained by replacing $\Pi_{\mathrm{gr}}$ with one balance volume, called the \textbf{merged balance volume}. Each entry of $x_{\mathrm{tot}}$ belongs to the merged balance volume, and its quantity class is that of the coordinates summed into it. The entries of $x_{\mathrm{r}}$ that belonged to $\Pi_{\mathrm{gr}}$ (distribution and history variables) belong to the merged balance volume and keep their quantity classes.
\item The state equations are $\dot x_{\mathrm{tot}}=\tot(f_{\mathrm{gr}})$ and the original rows of $x_{\mathrm{r}}$. Here $f_{\mathrm{gr}}$ is the right-hand side of the state equations of $x_{\mathrm{gr}}$. Since interphase fluxes do not change the totals, $\tot(f_{\mathrm{gr}})$ is independent of $J_{\mathrm{gr}}$.
\item The algebraic equations are the \textbf{total equations} $\tot(x_{\mathrm{gr}})-x_{\mathrm{tot}}=0$, the equilibrium conditions $g_{\mathrm{gr}}$, and the remaining equations $g_{\mathrm{r}}$.
\item The open set is
\begin{multline*}
\mathcal{O}'_m:=\bigl\{(x',z',u):\ (x_{\mathrm{tot}},u)\in\operatorname{dom}\Split,\\
((x_{\mathrm{gr}},x_{\mathrm{r}}),(z_{\mathrm{gr}},J_{\mathrm{gr}},z_{\mathrm{r}}),u)\in\mathcal{O}_m\\
\text{(for every value of $J_{\mathrm{gr}}$)}\bigr\}
\end{multline*}
where $\operatorname{dom}\Split$ is the domain of the phase-split map.
\end{enumerate}
\end{definition}

The set $\mathcal{O}'_m$ of \cref{def:merge}~(d) is open, because $\mathcal{O}_m$ is open and does not restrict the values of $J_{\mathrm{gr}}$ and $\operatorname{dom}\Split$ is open.

\begin{definition}[Transition map]\label{def:transition}
A \textbf{destination map} at a switching time $t_k$ is a map $\zeta_k\colon\Pi_m\to\Pi_{m'}$ from the set of balance volumes of the old mode $m:=m_{k-1}$ to the set of balance volumes of the new mode $m':=m_k$ that satisfies (t1)--(t3) below.
\begin{enumerate}[label=(t\arabic*),leftmargin=2.4em,nosep]
\item For each conserved coordinate $a$ of the old mode, there exists an index $b$ of the new mode such that $\unit_{m'}(b)=\zeta_k(\unit_m(a))$ and $\kind_{m'}(b)=\kind_m(a)$.
\item If the preimage $\zeta_k^{-1}(\nu')$ of $\nu'\in\Pi_{m'}$ has at least two elements, then no non-conserved coordinate belongs to $\nu'$ or to any element of $\zeta_k^{-1}(\nu')$.
\item If $\zeta_k^{-1}(\nu')=\{\nu\}$, then $\nu'$ has a coordinate of quantity class temperature if and only if $\nu$ has one.
\end{enumerate}
The transition map $\mathcal{T}_k\colon\Real^{n_x(m)}\to\Real^{n_x(m')}$ determined by $\zeta_k$ is defined as follows for each index $b$ of the new mode, with $\nu':=\unit_{m'}(b)$ and $s:=\kind_{m'}(b)$.
If $s$ is the amount of a component or energy, let
\begin{equation}\label{eq:transition-map}
(\mathcal{T}_k x)_b:=\sum_{a:\ \zeta_k(\unit_m(a))=\nu',\ \kind_m(a)=s} x_a
\end{equation}
with the sum taken as 0 if there is no such $a$.
If $s$ is any other quantity class, then $\nu'$ has a non-conserved coordinate, and therefore by (t2) $\zeta_k^{-1}(\nu')$ has at most one element.
If $\zeta_k^{-1}(\nu')=\{\nu\}$ and there exists an $a$ such that $\unit_m(a)=\nu$ and $\kind_m(a)=s$, let $(\mathcal{T}_k x)_b:=x_a$, and otherwise let it be 0.
\end{definition}

This definition gives the transition map two properties.
The first is that, for each quantity class $s$ that is the amount of a component or energy,
\begin{equation}\label{eq:transition-sum}
\sum_{b:\ \kind_{m'}(b)=s}(\mathcal{T}_k x)_b=\sum_{a:\ \kind_m(a)=s}x_a
\end{equation}
holds, because the destination index of each $x_a$ exists by \cref{def:transition}~(t1) and is unique by \cref{def:units}~(u1), and each $x_a$ therefore appears exactly once in the left-hand sum.
The second is that $\mathcal{T}_k$ is linear with matrix entries 0 or 1, since by \cref{eq:transition-map} and the rules after it each entry of the new state is a sum of old entries, one old entry, or 0.
Hence, given a destination map satisfying \cref{def:transition}~(t1)--(t3) and \cref{def:units}~(u1), the post-switch state follows from additions and copies alone, without solving equations.

\begin{definition}[Connectable transition]\label{def:connectable}
Let the new mode be $m:=m_k$ and the post-switch point be $(x_k,u_k):=(\mathcal{T}_k\,x(t_k^{-}),\,u(t_k^{+}))$.
The post-switch point is said to lie on the boundary if $(x_k,u_k)\notin\proj_{(x,u)}D_m$.
A \textbf{connectable transition} is a transition at a switching time $t_k$ such that the post-switch point satisfies (a) below and, if it lies on the boundary, further satisfies (b0)--(b2).
The closure of $D_m$ is written $\overline{D}_m$.
\begin{itemize}[nosep]
\item[(a)] Membership in the closure. $(x_k,u_k)\in\proj_{(x,u)}\overline{D}_{m}$.\hfill\refstepcounter{equation}(\theequation)\label{eq:admissible}
\item[(b0)] Representation of the boundary. $u$ is $C^1$ on some interval $[t_k,t_{\mathrm{b}})$ to the right of $t_k$. There exist a neighborhood $N$ of $(x_k,u_k)$ and a $C^1$ function $\chi$ on $N$ such that $\proj_{(x,u)}D_m\cap N=\{(x,u)\in N:\chi(x,u)>0\}$ and $\chi(x_k,u_k)=0$.
\item[(b1)] Extension. There exist $C^1$ functions $\tilde f$, $\tilde g$ on an open set $\tilde{\mathcal{O}}_m$ containing $\mathcal{O}_m$ that coincide with $f_m$, $g_m$ on $\mathcal{O}_m$. Further, there exists a $C^1$ map $\tilde Z\colon N\to\Real^{n_z}$ such that, at each point of $N$, $(x,\tilde Z(x,u),u)\in\tilde{\mathcal{O}}_m$ and $\tilde g(x,\tilde Z(x,u),u)=0$, and $\partial\tilde g/\partial z$ is nonsingular there. If $\chi(x,u)>0$, then $(x,\tilde Z(x,u),u)\in D_m$.
\item[(b2)] Inward motion. With $\tilde F(x,u):=\tilde f(x,\tilde Z(x,u),u)$, $\partial_x\chi(x_k,u_k)\,\tilde F(x_k,u_k)+\partial_u\chi(x_k,u_k)\,\dot u(t_k^{+})>0$.
\end{itemize}
A mode sequence whose transitions are connectable at every switching time is called a \textbf{connectable mode sequence}.
\end{definition}

\cref{def:connectable}~(a)--(b2) formalize the meaning of Axiom~A2~(iii), that the equations extend smoothly beyond the boundary and the state moves inward. The last condition of \cref{def:connectable}~(b1) requires the extended solution to coincide with the original physical solution inside the admissible region.

\begin{definition}[Column rule]\label{def:columns}
For mode $m$ of an SbC model, the rows of the closure-affine form in \cref{eq:linear-form} are indexed, by the volume--class assignment of \cref{def:units}, as the row $(\nu,i)$ of the amount of component $i$ in balance volume $\nu$ and the row $(\nu,E)$ of the energy or temperature of $\nu$.
Each temperature row is taken multiplied by the heat capacity $\mathcal{C}_\nu>0$ of $\nu$.
Each output $w$ of \rl{transport} and \rl{heat transfer} is given the origin and the destination of its flow, and each output $w$ of \rl{conversion} the balance volume in which it occurs.
The origin and the destination must differ, and each must be a balance volume, the outside of the system, or a compartment whose conserved quantities are not state variables.
After the equations that sum flows and the equations that give the component-wise sources from reaction rates by stoichiometric coefficients are substituted into \cref{eq:linear-form}, the column multiplying output $w$ is written $b^w$. The matrix $B_R$ satisfies the \textbf{column rule} if, for every output $w$, $b^w$ satisfies the one of (w1)--(w3) below for the role that gives $w$.
\begin{enumerate}[label=(w\arabic*),leftmargin=2.4em,nosep]
\item Outputs of \rl{transport} and \rl{heat transfer}. $b^w$ has entries only in the rows of those of the origin and the destination that are balance volumes. If both are balance volumes $\nu\neq\nu'$, then $b^w_{\nu,i}+b^w_{\nu',i}=0$ for all $i$, and also $b^w_{\nu,E}+b^w_{\nu',E}=0$ if $b^w$ has no entries in the component rows.
\item Outputs of \rl{conversion}. $b^w$ has entries only in the rows of its balance volume $\nu$, and $\sum_i a_{e,i}\,b^w_{\nu,i}=0$ for every element $e$, where $a_{e,i}$ is the number of atoms of element $e$ in a molecule of component $i$.
\item Outputs of \rl{characterization}. $b^w=0$.
\end{enumerate}
\end{definition}

\subsection{Proofs of Theorem 1 and its corollaries}\label{app:parts}
\begin{proof}[Proof of \cref{thm:parts}]
The proof uses the block lower triangular form given by the order of roles and derives nonsingularity and uniqueness in turn from the solvability ranges of the individual roles.
\emph{Axiom~A1~(i).} The function $g_m$ collects the algebraic equations of the roles. At the points of $\mathcal{O}_m$ the arguments of each role lie in its solvability range, and $g_m$ is therefore $C^1$ by \cref{def:range}~(V1).
By the closure-affine form in \cref{eq:linear-form}, the $x_{(M,H)}$ rows of $f_m$ are written with $f_{0,m}$, $B_R$ and the outputs of the \rl{rate} group. These rows and the $x_D$ rows are $C^1$ by assumption.
\emph{Axiom~A1~(ii).} By \cref{sec:3.3.roleorder}, when the algebraic equations and the algebraic variables are ordered by the order of roles, $\partial g_m/\partial z$ is block lower triangular on $\mathcal{O}_m$, and its diagonal blocks are the diagonal blocks of the roles.
At the points of $D_m$, the equations of each role are satisfied and its arguments lie in its solvability range, and therefore each diagonal block is nonsingular by \cref{def:range}~(V2).
Hence, by the determinant of a block triangular matrix in \cref{app:known}, $\partial g_m/\partial z$ is nonsingular.
\emph{Axiom~A1~(iii).} Assume that $(x,z,u)$ and $(x,z',u)$ lie in $D_m$.
By \cref{tc:1}, the only quantities that the \rl{equilibrium} group receives are $(x,u)$, and therefore by \cref{def:range}~(V2) its outputs are equal.
Following the \rl{rate}-group roles along the direction of \cref{tc:2}, the quantities that each role receives consist of the outputs of the preceding roles and $(x,u)$ and are already equal, and therefore by \cref{def:range}~(V2) its outputs are also equal.
Hence $z=z'$.
By Axiom~A1~(ii) and the properties of semi-explicit index-1 DAEs in \cref{app:known}, the index is 1.
\end{proof}

\begin{proof}[Proof of \cref{cor:swap}]
The proof constructs a point of the admissible region by substitution in role order and writes out the conditions that its $(x,u)$ satisfies.
Assume that $(x,u)$ satisfies the mode-specific inequalities and lies in $V^x_R\times V^u_R$ for every $R$.
Since the only quantities that the \rl{equilibrium} group receives are $(x,u)$, by \cref{def:range}~(V2) its outputs are determined uniquely within the solvability range.
Following the \rl{rate}-group roles along the direction of \cref{tc:2}, the outputs $q$ of other roles that each role $R$ receives lie in $V_{R,q}$ by \cref{cor:swap}~(S2). The quantities that $R$ receives therefore lie in its solvability range, and \cref{def:range}~(V2) determines the outputs of $R$ within that range.
Hence the point thus constructed lies in $D_m$, and $(x,u)\in\proj_{(x,u)}D_m$.
Conversely, the points of $\proj_{(x,u)}D_m$ satisfy this condition by \cref{cor:swap}~(S3).
This condition involves only $V^x_R$, $V^u_R$, and the mode-specific inequalities. A swap that keeps $V_R$ and each $\pi_q(W_R)$ keeps \cref{cor:swap}~(S1) and (S2), and (S3) holds once $\mathcal{O}_m$ is redefined with the new solvability range. The swap therefore leaves $\proj_{(x,u)}D_m$ unchanged, and the swapped model also satisfies the assumptions of \cref{thm:parts} if $f_{0,m}$, $B_R$, and the right-hand sides of the rows of $x_D$ are $C^1$ on the new $\mathcal{O}_m$.
\end{proof}

\begin{proof}[Proof of \cref{cor:relearn,cor:eqfixed}]
A correction following \cref{inv:1,inv:3} only changes the role equations and changes neither the quantities that the role receives, nor the equations of the other roles, nor $\mathcal{O}_m$, and therefore \cref{cor:relearn} follows from \cref{thm:parts}.
By \cref{tc:1} the \rl{equilibrium} group does not receive outputs of the \rl{rate} group, and by \cref{inv:3} corrections are placed only on outputs of the \rl{rate} group, and therefore \cref{cor:eqfixed} follows.
\end{proof}

\subsection{Proof of Lemma 1}\label{app:merge}
\begin{proof}[Proof of \cref{thm:merge}]
The proof matches the solutions of the two models one to one and then shows that the merged model inherits Axiom~A1.
We use the notation of \cref{def:merge}, and the fact that, by the definition of the interphase flux in \cref{def:merge-word}, $J_{\mathrm{gr}}$ appears only in the term $B_{\mathrm{gr}}J_{\mathrm{gr}}$ of $f_{\mathrm{gr}}$.
The volume--class assignment of the merged model satisfies \cref{def:units}~(u1), since by \cref{def:merge-word} the quantity classes of the moved coordinates are mutually distinct and also distinct from the quantity classes of conserved quantities.

\emph{Correspondence of solutions}.
At each time of a solution of the original model, $(x_{\mathrm{gr}},z_{\mathrm{gr}},u)\in\mathcal{W}_m$, $\tot(x_{\mathrm{gr}})=x_{\mathrm{tot}}$ and $g_{\mathrm{gr}}=0$, and therefore by the uniqueness of the solution given by the phase-split map, $(x_{\mathrm{gr}},z_{\mathrm{gr}})=\Split(x_{\mathrm{tot}},u)$.
Since $\tot\circ B_{\mathrm{gr}}=0$, $\dot x_{\mathrm{tot}}=\tot(f_{\mathrm{gr}}^{0})$. The remaining equations do not contain $J_{\mathrm{gr}}$ either, and the tuple with $J_{\mathrm{gr}}$ removed is therefore a solution of the merged model.
Conversely, in such a solution of the merged model, $f_m$ is continuous by Axiom~A1~(i), and $\dot x_{\mathrm{tot}}=\tot(f_{\mathrm{gr}}^{0})$ is therefore continuous on intervals where $u$ is $C^1$. On these intervals $\Split(x_{\mathrm{tot}},u)$ is $C^1$ in $t$, and $\tot(\dot x_{\mathrm{gr}}-f_{\mathrm{gr}}^{0})=0$.
Since $B_{\mathrm{gr}}$ is injective and its image coincides with the kernel of $\tot$ (of dimension $\dim x_{\mathrm{gr}}-\dim x_{\mathrm{tot}}$), there exists exactly one $J_{\mathrm{gr}}$ that satisfies $B_{\mathrm{gr}}J_{\mathrm{gr}}=\dot x_{\mathrm{gr}}-f_{\mathrm{gr}}^{0}$, and it is continuous because the right-hand side is.
Since $\mathcal{O}_m$ does not restrict the values of $J_{\mathrm{gr}}$, the tuple with it added is a solution of the original model.

\emph{Inheritance of A1}.
The equations of the merged model are sums and compositions of the original $f_m$, $g_m$ and the linear map $\tot$, and therefore Axiom~A1~(i) holds by \cref{thm:merge}~(b1).
When the algebraic equations are ordered as (total equations, $g_{\mathrm{gr}}$, $g_{\mathrm{r}}$) and the algebraic variables as $(x_{\mathrm{gr}},z_{\mathrm{gr}},z_{\mathrm{r}})$, the Jacobian is 2-by-2 block lower triangular.
The upper-left block is nonsingular by the nonsingularity of the Jacobian of the phase-split map, and the lower-right block $\partial g_{\mathrm{r}}/\partial z_{\mathrm{r}}$ is nonsingular on the admissible region of the merged model by \cref{thm:merge}~(b2), and therefore Axiom~A1~(ii) holds.
At the points of $\mathcal{O}'_m$, $(x_{\mathrm{tot}},u)$ lies in the domain of the phase-split map, and therefore the only $(x_{\mathrm{gr}},z_{\mathrm{gr}})$ that satisfies the total equations and $g_{\mathrm{gr}}$ is $\Split(x_{\mathrm{tot}},u)$.
Given this, there is also at most one $z_{\mathrm{r}}$ at each point by \cref{thm:merge}~(b3), and therefore Axiom~A1~(iii) holds.
\end{proof}

\subsection{Proof of Theorem 2 and state-event switching times}\label{app:switch}
\begin{proof}[Proof of \cref{thm:switch}]
The proof shows \cref{thm:switch}~(a) by treating separately a post-switch point in the interior of the admissible region and one on its boundary. It shows \cref{thm:switch}~(b) by extending the solution of each mode up to the next switching time and passing it to the next mode through \cref{thm:switch}~(a).
\emph{\cref{thm:switch}~(a) State transfer at switching}.
By the premise, the left limit $x(t_k^-)$ exists, and therefore we define $x(t_k^+)=\mathcal{T}_k\,x(t_k^-)$ with $\mathcal{T}_k$ of \cref{def:transition}.
By Axiom~A2~(iii), the transition is connectable, and $(x(t_k^+),u(t_k^+))\in\proj_{(x,u)}\overline{D}_{m_k}$ holds (\cref{eq:admissible}).
Since the closure is the union of the interior and the boundary, we consider two cases.
\emph{First case (interior).} The post-switch point satisfies $(x(t_k^+),u(t_k^+))\in\proj_{(x,u)}D_{m_k}$.
By the second and the first of the properties of semi-explicit index-1 DAEs in \cref{app:known}, applied to the new mode, $x(t_k^+)$ is a consistent initial value of $m_k$, and $z(t_k^+)=Z_{m_k}(x(t_k^+),u(t_k^+))$ is uniquely determined.
By the third, a solution exists uniquely from there.
\emph{Second case (on the boundary).} \cref{def:connectable}~(b0)--(b2) hold.
Let $m:=m_k$, and let $N$, $\chi$, $\tilde Z$, and $\tilde F$ be as in \cref{def:connectable}.
We define $z(t_k^+):=\tilde Z(x(t_k^+),u(t_k^+))$ with the extension $\tilde Z$ of \cref{def:connectable}~(b1).
Since $\tilde f$ and $\tilde Z$ are $C^1$, $\tilde F$ is $C^1$ on $N$.
In the case on the boundary, we set $(x_k,u_k):=(x(t_k^+),u(t_k^+))$ and show the following two properties for some $\delta>0$.
First, the solution $x(t)$ of the extended ODE $\dot x=\tilde F(x,u(t))$, $x(t_k)=x_k$ exists uniquely on $[t_k,t_k+\delta)$, and $(x(t),\tilde Z(x(t),u(t)),u(t))\in D_m$ for $t\in(t_k,t_k+\delta)$.
On that interval, $(x(t),\tilde Z(x(t),u(t)))$ is a solution of the DAE in \cref{eq:dae-a,eq:dae-b} of mode $m$.
Second, if a solution $(\hat x,\hat z)$ of the DAE of mode $m$ satisfies $(\hat x(t),\hat z(t),u(t))\in D_m$ for $t\in(t_k,t_k+\delta')$ for some $\delta'>0$ and $\hat x(t)\to x_k$ as $t\to t_k^{+}$, then $\hat x=x$ and $\hat z=\tilde Z(x,u)$ immediately after $t_k$.
These two properties imply that a solution starting from $x_k$ exists uniquely on an interval to the right of $t_k$ and enters the interior of the admissible region immediately.

\emph{Second case, Step 1 (existence and uniqueness of the solution)}.
The input $u$ is $C^1$ on $[t_k,t_{\mathrm{b}})$ (\cref{def:connectable}~(b0)).
We extend $u$ to the left of $t_k$ as a $C^1$ function (e.g., $u(t_k^+)+(t-t_k)\,\dot u(t_k^+)$).
The right-hand side $\tilde F(x,u(t))$ is continuous in $t$ and locally Lipschitz in $x$ on the open set of $(t,x)$ that satisfy $(x,u(t))\in N$.
By the theorem of local existence and uniqueness of solutions, a solution that satisfies $x(t_k)=x_k$ exists uniquely in a neighborhood of $t_k$.
Its part for $t\ge t_k$ is independent of the extension to the left.

\emph{Second case, Step 2 (entry into the interior)}.
Let $\chi_k(t):=\chi(x(t),u(t))$.
Since $\chi$, $x$, $u$ are all $C^1$, $\chi_k$ is $C^1$ to the right of $t_k$.
We have $\chi_k(t_k)=\chi(x_k,u_k)=0$, and its right derivative is
\begin{equation}\label{eq:chi-deriv}
\dot\chi_k(t_k^+)=\partial_x\chi(x_k,u_k)\,\tilde F(x_k,u_k)+\partial_u\chi(x_k,u_k)\,\dot u(t_k^+)
\end{equation}
By \cref{def:connectable}~(b2), the right-hand side of \cref{eq:chi-deriv} is positive.
By the definition of the derivative, there exists $\delta_1>0$ such that $\chi_k(t)>0$ for $t\in(t_k,t_k+\delta_1)$.
Since the solution and the input are continuous, there exists $\delta_2>0$ such that $(x(t),u(t))\in N$ for $t\in[t_k,t_k+\delta_2)$.
With $\delta:=\min(\delta_1,\delta_2)$, we have $(x(t),u(t))\in N\cap\{\chi>0\}=N\cap\proj_{(x,u)}D_m$ for $t\in(t_k,t_k+\delta)$.
Then, by \cref{def:connectable}~(b1), $(x(t),\tilde Z(x(t),u(t)),u(t))\in D_m$.
Since $\tilde f=f_m$ and $\tilde g=g_m$ on $D_m\subset\mathcal{O}_m$, $(x(t),\tilde Z(x(t),u(t)))$ satisfies \cref{eq:dae-a,eq:dae-b}.

\emph{Second case, Step 3 (uniqueness of the solution of the DAE)}.
Let $(\hat x,\hat z)$ be a solution as in the uniqueness property above.
As $t\to t_k^{+}$, $\hat x(t)\to x_k$, and since $u$ is continuous to the right of $t_k$ by \cref{def:connectable}~(b0), $u(t)\to u_k$.
Hence, for some $\delta''\in(0,\min(\delta,\delta')]$, $(\hat x(t),u(t))\in N$ for $t\in(t_k,t_k+\delta'')$.
At those times $(\hat x(t),\hat z(t),u(t))\in D_m$, and therefore $(\hat x(t),u(t))\in N\cap\proj_{(x,u)}D_m$, and by \cref{def:connectable}~(b1), $(\hat x(t),\tilde Z(\hat x(t),u(t)),u(t))\in D_m$.
Since, by Axiom~A1~(iii), there is exactly one value of the algebraic variables for $(\hat x(t),u(t))$ in $D_m$, we have $\hat z(t)=\tilde Z(\hat x(t),u(t))$.
Hence $\dot{\hat x}=f_m(\hat x,\hat z,u)=\tilde F(\hat x,u(t))$.
With $\hat x(t_k):=x_k$, $\hat x$ is continuous on $[t_k,t_k+\delta'')$.
Since $\tilde F(\hat x(t),u(t))\to\tilde F(x_k,u_k)$ as $t\to t_k^{+}$, $\hat x$ has a right derivative at $t_k$ and is a solution of the same initial value problem as in Step 1.
By the uniqueness in Step 1, $\hat x=x$, and therefore $\hat z=\tilde Z(x,u)$.
From then on, the extension of maximal solutions in \cref{app:known} can be used from interior points.
In either case, the root finding that solves the algebraic equations in \cref{eq:dae-b} for $x$ (consistent initialization in general DAEs) is not needed.

\emph{\cref{thm:switch}~(b) Solution over the whole interval}.
By \cref{thm:switch}~(W1) and the second and third properties of semi-explicit index-1 DAEs in \cref{app:known}, a solution of mode $m_0$ starts uniquely from time 0.
Assume that the solution of mode $m_k$ ends at a time $t^{*}$ before the switching time $t_{k+1}$.
Since the input has finitely many discontinuities (Axiom~A2~(i)), $u$ is continuous on some interval just before $t^{*}$ and has a left limit at $t^{*}$.
Consider the ODE in which $u$ on that interval is extended continuously beyond $t^{*}$ by its left-limit value; its solution coincides with the original solution before $t^{*}$.
If the solution of the extended ODE ends at $t^{*}$, it leaves every bounded closed set in the domain of the extended equation. Since the solution remains bounded by \cref{thm:switch}~(W2), the distance between $(x(t),u(t))$ and the boundary of $\proj_{(x,u)}D_{m_k}$ converges to 0 as $t\to t^{*-}$.
By Axiom~A2~(ii), the mode is switched no later than the time at which the trajectory approaches the boundary of the admissible region. Hence $t_{k+1}\le t^{*}$, which contradicts the assumption.
If the solution of the extended ODE continues beyond $t^{*}$, the left limit $x(t^{*-})$ exists and $(x(t^{*-}),u(t^{*-}))$ lies in $\proj_{(x,u)}D_{m_k}$.
Then the original solution ends at $t^{*}$ only if $t^{*}$ is a discontinuity of the input and $(x(t^{*}),u(t^{*+}))$ does not lie in $\proj_{(x,u)}D_{m_k}$, which contradicts \cref{thm:switch}~(W3).
Hence the solution continues up to $t_{k+1}$.
At the switching time, by \cref{thm:switch}~(W4) the left limit $x(t_{k+1}^-)$ exists and by Axiom~A2~(iii) the transition is connectable, and therefore by \cref{thm:switch}~(a) a solution of the new mode starts from the transferred state.
If the solution starts on the boundary, it enters the interior of the admissible region immediately.
Repeating the above argument for the new mode from that point extends the solution to the next switching time.
In the last mode $m_N$, if the solution ended at some $t^{*}\le t_f$, the distance to the boundary would converge to 0 as above, contradicting \cref{thm:switch}~(W5). Hence the solution extends beyond $t_f$, and $x(t_f)$ is determined.
Since there are finitely many switches (\cref{def:model}~(c)), this repetition covers $[0,t_f]$ in finitely many steps, and a solution $(x,z)$ exists uniquely on the whole interval.
\end{proof}

Suppose that only the order of operating steps $(m_0,\dots,m_N)$ is given.
The switching time $t_k$ is then taken as the earlier of two times: the time at which the event-indicator component for that switch, evaluated at $z=Z_{m_{k-1}}(x,u)$, first reaches its threshold, and the time at which $(x,u)$ approaches the boundary of $\proj_{(x,u)}D_{m_{k-1}}$.
Such times are called \textbf{state-event switching times} \citep{park1996}.
Assume that Axioms A1 and A2~(i) hold, that $t_{k-1}<t_k<t_f$ for each $k$, that the solution of $m_N$ avoids the boundary up to $t_f$, that the transition at each switching time is connectable, and that the other premises of \cref{thm:switch}~(b) hold.
Then these times are uniquely determined, the model satisfies Axiom~A2 with this mode sequence, and \cref{thm:switch}~(b) applies.

\begin{proof}[Proof of the claim on state-event switching times]
The proof fixes the switching times one by one from the first and reduces the claim to \cref{thm:switch}~(b).
By the premise $(x(0),u(0^{+}))\in\proj_{(x,u)}D_{m_0}$, a solution of mode $m_0$ starts uniquely from time 0.
Assume that a solution of mode $m_{k-1}$ has started uniquely from $t_{k-1}$.
The infimum of the times at which the component of the event indicator defined for that switch reaches its threshold and the time at which $(x,u)$ approaches the boundary are determined by this solution alone, and therefore $t_k$ is determined uniquely.
As in the proof of \cref{thm:switch}~(b), under the premises on boundedness and on the discontinuities of the input, this solution extends up to the time at which it approaches the boundary, and hence up to $t_k$.
If $t_k$ is before the time of approaching the boundary, $t_k$ lies inside the interval of the maximal solution, and the left limit $x(t_k^-)=x(t_k)$ exists.
If it equals the time of approaching the boundary, the left limit exists by \cref{thm:switch}~(W4).
By \cref{thm:switch}~(W4) at $t_k$ and the connectability of the transition, a solution of $m_k$ starts uniquely from $\mathcal{T}_k x(t_k^-)$.
Repeating this up to $k=N$, the solution of the last mode extends to $t_f$ without approaching the boundary, by the premise.
In the mode sequence determined in this way, each switching time is, by definition, the earlier of the event time and the time at which the solution of the current mode approaches the boundary. The next switching time is therefore at most that time, and Axiom~A2~(ii) holds. Axiom~A2~(i) and (iii) are premises.
Hence the model satisfies Axiom~A2 with this mode sequence, and by \cref{thm:switch}~(b) a solution exists uniquely on the whole of $[0,t_f]$.
\end{proof}

In the merged model (\cref{thm:merge}), phase-vanishing points join the admissible region's boundary, and therefore by the rule of \cref{sec:2.3} the event indicator includes the vapor fraction from the phase split.
Hence, with the post-vanishing steps placed in the step order and under the same premises, the merged model also satisfies Axiom A2 with state-event switching times.

\subsection{Proof of balance preservation under corrections}\label{app:balance}
For one mode $m$ of an SbC model with corrections following \cref{inv:3}, we show the following at each point of its admissible region.
\begin{itemize}[nosep]
\item The rate of change of the system-wide amount of component $i$, the sum of the rows of component $i$ over all balance volumes, equals the flows of component $i$ with the outside of the system or with compartments whose conserved quantities are not state variables, plus the production of component $i$ by reactions.
\item The rate of change of the amount of each element equals its flows with the outside of the system or with such compartments.
\item The sum of the energy rows, with temperature rows multiplied by the heat capacity, equals the exchange with the outside of the system or with such compartments, plus the corrected reaction rates and material fluxes multiplied by the entries of $b^w$ in the energy rows, namely heats of reaction, latent heats, and heats of solution.
\item The quasi-steady balances hold.
\end{itemize}
\begin{proof}
The proof writes the rate of change of each amount in the whole system as a sum of rows, splits the terms by the column rule of \cref{def:columns}, and shows that the corrections touch neither that rule nor the equations.
The equations that sum flows and those that give the component-wise sources are substituted beforehand.
For component $i$, summing the rows $(\nu,i)$ over all balance volumes gives, by the closure-affine form in \cref{eq:linear-form}, the sum of the rows $(\nu,i)$ of $f_{0,m}$ plus the sum over the \rl{rate}-group outputs $w$ of $w$ multiplied by $\sum_\nu b^w_{\nu,i}$.
The term $f_{0,m}$ collects the flows across the system boundary given by the inputs (\cref{sec:2.2.linear}).
By \cref{def:columns}~(w1), a column of a flow whose origin and destination are both balance volumes has $\sum_\nu b^w_{\nu,i}=0$ and does not contribute. The other columns of (w1) give the flows of component $i$ with the outside of the system or with compartments whose conserved quantities are not state variables, the columns of (w2) give the production of component $i$ by reactions, and the columns of (w3) are zero.
For each element $e$, multiplying the rows $(\nu,i)$ by $a_{e,i}$ and summing, the columns of (w2) do not contribute.
The corrections of \cref{inv:3} change only the values of the \rl{rate}-group outputs. They change neither $f_{0,m}$ nor $b^w$, and by \cref{inv:1} they do not enter the quasi-steady balances or the equations that sum flows.
Hence the equalities above and the quasi-steady balances follow from the equations of the corrected model and hold at each point of its admissible region.
The same argument applies to the sum of the rows $(\nu,E)$, where the columns of (w1) whose origin and destination are both balance volumes and that have no entries in the component rows do not contribute.
For the columns of (w1) whose origin and destination are both balance volumes and that have entries in the component rows, $b^w_{\nu,E}+b^w_{\nu',E}$ gives the latent heats and heats of solution, and the entries of the columns of (w2) in the rows $(\nu,E)$ give the heats of reaction.
These terms are the corrected output values multiplied by entries of $b^w$ and therefore match the corrected rates.
\end{proof}